\documentclass[manuscript,screen]{acmart}

\usepackage{array}
\usepackage{multirow}
\usepackage{tabularx}
\usepackage{longtable}
\usepackage{makecell}
\usepackage{graphicx}
\usepackage{pifont}
\usepackage{xcolor}
\usepackage{colortbl}
\usepackage{pgfplots}
\pgfplotsset{compat=1.18}

\usepackage{geometry}

\definecolor{statTeal}{HTML}{1B7F86}
\definecolor{statAmber}{HTML}{D47A24}
\definecolor{statSage}{HTML}{4E9A74}
\definecolor{statLavender}{HTML}{7A70A8}
\definecolor{statCoral}{HTML}{C95B4C}
\definecolor{statTaupe}{HTML}{8C7466}
\definecolor{statSlate}{HTML}{7A8B99}

\newcommand{\cmark}{\ding{51}}
\newcommand{\rowsep}{\arrayrulecolor{black!22}\specialrule{0.25pt}{0pt}{0pt}\arrayrulecolor{black}}
\newcommand{\subrowsep}{\arrayrulecolor{black!22}\cmidrule[0.25pt](l){2-5}\arrayrulecolor{black}}
\newcolumntype{L}[1]{>{\raggedright\arraybackslash}p{#1}}
\newcolumntype{C}[1]{>{\centering\arraybackslash}p{#1}}
\newcolumntype{R}[1]{>{\raggedleft\arraybackslash}p{#1}}
\newcolumntype{Y}{>{\raggedright\arraybackslash}X}
\renewcommand{\arraystretch}{1.00}
\acmJournal{CSUR}
\acmVolume{1}
\acmNumber{1}
\acmArticle{1}
\acmMonth{11}
\acmYear{2026}
\setcopyright{acmlicensed}
\copyrightyear{2026}
\acmDOI{10.1145/nnnnnnn.nnnnnnn}

\begin{document}

\title[Automated Regulatory Compliance Verification for Software and AI Systems]{Automated Regulatory Compliance Verification for Software and AI Systems:\\A Reference Architecture, Taxonomy, and Systematic Literature Review}

\author{Filippo Scaramuzza}
\orcid{https://orcid.org/0009-0007-9289-3182}
\email{f.scaramuzza@tue.nl}
\affiliation{%
  \institution{Tilburg University, Eindhoven University of Technology and Jheronimus Academy of Data Science}
  \city{Eindhoven}
  \country{Netherlands}
}

\author{Damian Andrew Tamburri}
\orcid{https://orcid.org/0000-0003-1230-8961}
\email{datamburri@unisannio.it}
\affiliation{%
  \institution{Jheronimus Academy of Data Science and NXP Semiconductors}
  \city{'s-Hertogenbosch}
  \state{North Brabant}
  \country{Netherlands}
}
\affiliation{%
  \institution{University of Sannio}
  \city{Benevento}
  \country{Italy}
}

\renewcommand{\shortauthors}{Scaramuzza and Tamburri}

\begin{abstract}
Under the GDPR, the EU AI Act, and industry safety standards, manual auditing cannot keep up with modern software and AI systems. We systematically review 185 studies (2006--2026) on automated regulatory compliance verification to establish conceptual foundations, a reference architecture, adoption drivers and barriers, and a taxonomy of verification mechanisms, representative tools, and evaluation practices. Across two decades of research, we observe strong recent momentum driven by privacy, AI regulation, and LLMs alongside steady formal verification, yet a wide gap still separates academic prototypes from industrial deployment, highlighting open technical and governance challenges.
\end{abstract}



\maketitle

\section{Introduction}
\label{sec:introduction}

Software-intensive and AI-enabled systems are now deeply embedded in regulated domains such as healthcare, finance, aviation, automotive engineering, cloud computing, and public administration~\cite{A004,A019,A022,A030,A034,A149}. While these architectures deliver operational agility and scale, their growing complexity makes verifiable regulatory compliance increasingly difficult to sustain. Under regulatory regimes such as the General Data Protection Regulation (GDPR)~\cite{eu2016gdpr}, the European Union Artificial Intelligence Act (EU AI Act)~\cite{eu2024aiact}, and safety standards including DO-178C and ISO~26262, non-compliance can result in heavy administrative fines, loss of certification, and serious safety or fundamental-rights failures~\cite{A002,A004,A029,A122}. Because legal texts are lengthy, context-dependent, and frequently amended, traditional manual compliance auditing is slow, costly, and prone to error~\cite{A001,A006,A066,cunha2021automated}. As Marino and Lane~\cite{marino2026computational} similarly argue for modern AI regulation, complex systems cannot sustain regulatory adherence at speed and scale through analogue methods alone, making automated compliance mechanisms essential.

Automated regulatory compliance verification directly addresses this need. Rather than relying exclusively on periodic manual inspection, computational mechanisms---ranging from formal logic, model checking, and semantic ontologies to natural language processing (NLP), process mining, program analysis, cryptography, and large language models (LLMs)---evaluate whether software artifacts, processes, policies, or runtime executions adhere to applicable normative criteria~\cite{A001,A002,A030,A042,A094,A131}. Early research in this area focused primarily on formalizing control objectives and temporal constraints for business process models at design time~\cite{A017,A031,A042,A066}. Over the past decade, the field has broadened to cover privacy-policy and data-processing agreement (DPA) checking~\cite{A001,A006,A029,A106}, mobile and Internet of Things (IoT) behavioral verification~\cite{A019,A059,A094,A103}, safety-critical certification curation~\cite{A004,A022,A049,A122}, cryptographic ledger auditing~\cite{A111,A117,A157}, and continuous compliance-as-code workflows~\cite{A120,A131,A181}.

Despite this steady growth across software engineering, requirements engineering, formal methods, business process management, information security, and artificial intelligence and law, existing knowledge remains fragmented across disciplinary communities. Prior secondary studies have concentrated on narrower subdomains, such as software development processes~\cite{A002}, business process compliance~\cite{hashmi2018are,fellmann2014state}, or pre-2020 Industry~4.0 rule checking~\cite{cunha2021automated}. As a result, no comprehensive survey synthesizes definitions, core functionalities, a reference architecture, quality requirements, verification mechanisms, and explicit applicability boundaries across software and AI systems. To address this gap, we conducted a Systematic Literature Review (SLR)~\cite{kitchenham2007guidelines} following the multivocal review framework of Garousi et al.~\cite{garousi2019guidelines} for the inclusion of grey literature. After a screening phase, we decided to not include the latter as the remaining sources were not considered enough for a meaningful contribution to the body of knowledge that we were building. We therefore systematically analyzed 185 academic studies (2006--2026) through qualitative coding and thematic synthesis to build a reference architecture and a taxonomy of verification mechanisms.

The remainder of this paper is organized as follows. In Section~\ref{sec:background} we review related surveys, compare compliance automation with manual auditing and software testing, and summarize our contributions. In Section~\ref{sec:methodology} we present our review protocol and synthesis method. In Sections~\ref{sec:rq1}--\ref{sec:rq4} we report our findings across RQ1 (foundations and reference architecture), RQ2 (drivers, adoption barriers, and benefits), RQ3 (mechanism taxonomy, tools, practices, evaluation, applicability, and evidence), and RQ4 (state of the field). Finally, in Section~\ref{sec:discussion} we discuss implications, open issues, and threats to validity, and in Section~\ref{sec:conclusion} we conclude with future directions.

\section{Background and Motivation}
\label{sec:background}

In this section we motivate our review by examining the scope of related surveys (Section~\ref{sec:related-work}), clarifying how automated regulatory compliance verification complements manual auditing and conventional software testing (Section~\ref{sec:vs-traditional}), and summarizing our main contributions (Section~\ref{sec:contribution}).

\subsection{Related Work and Survey Gap}
\label{sec:related-work}

Existing secondary studies cover regulatory compliance largely within isolated subfields. Early reviews surveyed legal requirements engineering~\cite{otto2007addressing} and formalisms for business process compliance~\cite{fellmann2014state,hashmi2018are}, and monitoring~\cite{A033}. While foundational for deontic and temporal workflow checking, these studies focused on enterprise process models and do not cover later work on other recent developments such as software processes and source-code auditing or automated privacy-policy and DPA compliance checking, just to name a few.

More recently, Cunha et al.~\cite{cunha2021automated} reviewed 38 journal articles published before 2019, on automated compliance checking in Industry~4.0 (drawn largely from building information modeling), thus missing post-2019 GDPR NLP pipelines, policy-to-code analysis, and generative AI. Closest to software engineering, Castellanos Ardila et al.~\cite{A002} reviewed 41 studies strictly on \emph{software development process} compliance (SPEM~2.0, UML, ontologies), thus not including other aspects such as runtime software systems compliance. On similar trends, Abualhaija et al.~\cite{A144} surveyed legal requirements analysis from an NLP perspective and Alanoca et al.~\cite{A185} mapped AI governance taxonomies, yet neither of the two synthesizes end-to-end verification architectures, quality metrics, adoption practices, or applicability boundaries. Our review closes this gap across 185 primary studies (2006--2026) spanning symbolic, model-driven, process-mining, program-analysis, cryptographic, and AI-enabled paradigms.

\subsection{Automated Compliance Verification vs.\ Manual Auditing and Software Testing}
\label{sec:vs-traditional}

To verify regulatory compliance, organizations have traditionally relied on two separate methods: \textit{manual compliance auditing} and \textit{conventional software testing}~\cite{A002,A004,A006,A066} (compared in Table~\ref{tab:comparison-traditional}).

\textit{Manual compliance auditing} involves experts periodically reviewing regulations, contracts, policies, and sampled records against qualitative checklists to issue conformity judgments~\cite{A002,A006,A066}. It supports nuanced legal interpretation and proportionality~\cite{A148}, but because audits are episodic and retrospective, violations often surface only after release. Manual review is also slow, costly, inconsistent, and unable to scale with rapid releases, large document sets, or high-volume logs~\cite{A001,A006,A033,A120}.

\textit{Conventional software testing} checks code, builds, and tests against technical specifications and performance targets before deployment~\cite{A004,A049,A112}. Although repeatable and effective for catching defects, test suites do not natively express legal modalities (obligations, permissions, prohibitions, exceptions, and compensations) or produce externally admissible audit evidence~\cite{A031,A039,A070,A136}.

\textit{Automated regulatory compliance verification} bridges both methods without necessarily replacing them~\cite{A001,A006,A049}. By converting compliance criteria into structured rules, ontologies, or policy clauses, it automatically checks models, policies, code, CI/CD pipelines, and runtime logs~\cite{A003,A022,A094,A181}. It thus resolves both the scalability limits of manual audits and the legal expressiveness gap of testing, catching violations early with repeatable audit trails while keeping testing for technical correctness and experts for legal sign-off.

\begin{table}[t]
\centering
\caption{Comparison Between Manual Compliance Auditing, Conventional Software Testing, and Automated Regulatory Compliance Verification}
\label{tab:comparison-traditional}
\scriptsize
\setlength{\tabcolsep}{4pt}
\begin{tabularx}{\textwidth}{@{}L{1.9cm} Y Y Y L{1.85cm}@{}}
\toprule
\textbf{Dimension} & \textbf{Manual Compliance Auditing} & \textbf{Conventional Software Testing} & \textbf{Automated Compliance Verification} & \textbf{Articles Referenced} \\
\midrule
Applicable Criteria & Natural-language regulations, contracts, and qualitative audit checklists. & Engineering requirements, functional specs, and performance budgets. & Formalized rules, ontologies, policy clauses, and standards-derived compliance criteria. & \cite{A002,A031,A039,A066,A136,A144} \\
\rowsep
Primary Objective & Issue legal conformity or certification judgments via expert inspection. & Verify technical correctness under expected inputs and constraints. & Detect violations, missing clauses, and policy-to-code mismatches with traceable evidence. & \cite{A001,A006,A017,A033,A094,A122} \\
\rowsep
Timing and Targets & Episodic, retrospective review of documents and sampled records. & Pre-deployment tests on source code, builds, and testbeds. & Design-time models, policy prose, code, CI/CD pipelines, and live event traces. & \cite{A004,A030,A042,A089,A141,A181} \\
\rowsep
Oversight and Auditability & Fully human-driven; contextual discretion but costly and inconsistent. & Automated execution; limited legal traceability or admissibility. & Human-in-the-loop checking pairing repeatable verdicts, explanations, and audit trails. & \cite{A001,A006,A022,A049,A120,A180} \\
\bottomrule
\end{tabularx}
\end{table}

\subsection{Research Contribution and Novelty}
\label{sec:contribution}

In this work, we make four contributions: (1) a working definition, a lifecycle model, a reference architecture, and a quality baseline (RQ1); (2) a classification of automation drivers and adoption barriers alongside organizational benefits (RQ2); (3) a taxonomy of 42 mechanisms compared across twelve tools alongside practices, evaluations, preconditions, limitations, maturity indicators, and mechanism inputs, outputs, and compliance evidence (RQ3); and (4) an empirical analysis of research types, publication trends, leading clusters, regulatory domains, and research--practice gaps (RQ4).
\section{Research Methodology}
\label{sec:methodology}

\begin{figure}[t]
\centering
\includegraphics[width=0.74\textwidth]{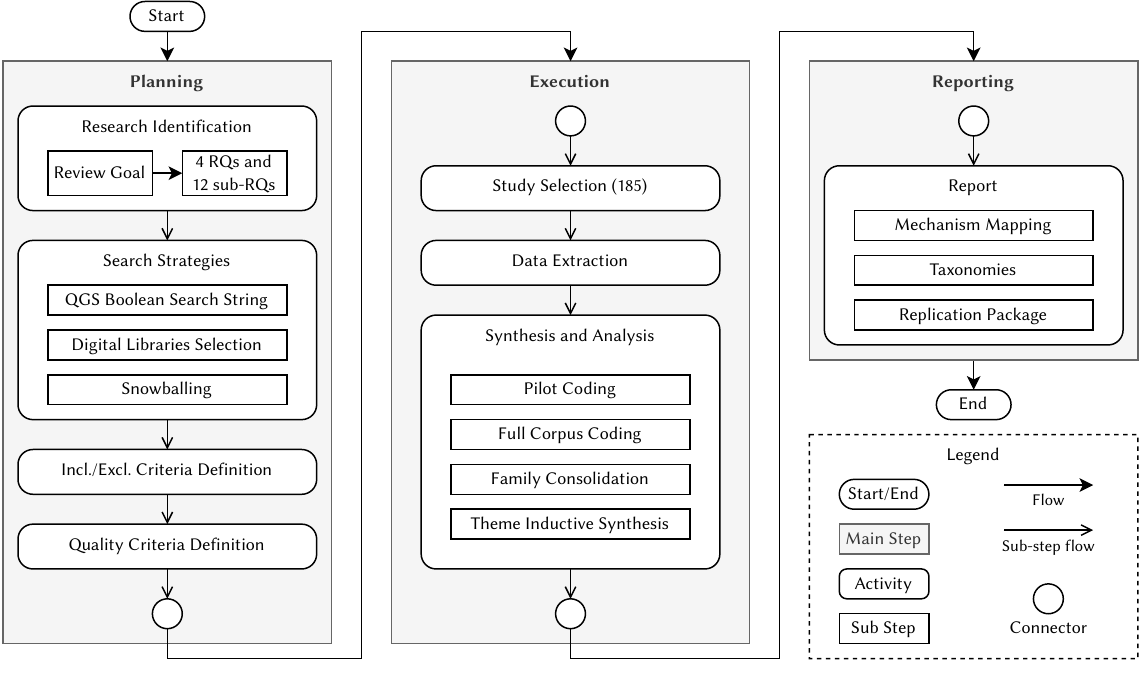}
\caption{Overview of the Systematic Review and Qualitative Synthesis Process (adapted from~\cite{islam2019multivocal,owotogbe2025chaos}).}
\label{fig:process-overview}
\end{figure}

To systematically collect, screen, and synthesize the literature on automated regulatory compliance verification, we followed the systematic review guidelines of Kitchenham and Charters~\cite{kitchenham2007guidelines}, complemented by the multivocal review framework of Garousi et al.~\cite{garousi2019guidelines} and the reporting structure of prior ACM Computing Surveys reviews~\cite{owotogbe2025chaos,butijn2020blockchains,islam2019multivocal}. As illustrated in Figure~\ref{fig:process-overview}, our review proceeded across three main phases: planning and protocol design, multi-track study selection with qualitative coding, and thematic synthesis and reporting.

\subsection{Research Identification}
\label{sec:research-id}

Our literature search and synthesis were guided by four overarching research questions summarized in Table~\ref{tab:rqs}. The first three questions examine the conceptual foundations, automation drivers and adoption barriers, and technical solution space of compliance automation, while the fourth characterizes the current state of the research field. Twelve sub-questions (RQ1.1--RQ1.4, RQ2, and RQ3.1--RQ3.7) guided our qualitative coding across 15 analytical families. We addressed RQ4.1--RQ4.3 through corpus-level bibliometric and research-type analysis.

\begin{table}[t]
\centering
\caption{Research Questions and Analytical Motivation}
\label{tab:rqs}
\scriptsize
\setlength{\tabcolsep}{4pt}
\begin{tabularx}{\textwidth}{@{}L{8.3cm} Y@{}}
\toprule
\textbf{Research Questions} & \textbf{Motivation} \\
\midrule
RQ1. \textit{What are compliance-automation mechanisms for software systems, and what core elements define them?} Definitions (RQ1.1), functionalities (RQ1.2), architectural components (RQ1.3), and quality requirements (RQ1.4). & Establishes a shared definition, lifecycle model, reference architecture, and measurable quality baseline. \\
\rowsep
RQ2. \textit{What drivers motivate and what barriers hinder automated compliance verification, and what benefits does it offer?} & Distinguishes compliance problems driving automation from adoption barriers, and maps functionalities to organizational benefits. \\
\rowsep
RQ3. \textit{What solutions have been proposed for automating compliance verification?} Mechanisms and tools (RQ3.1), practices (RQ3.2), mechanism evaluation (RQ3.3), preconditions (RQ3.4), limitations (RQ3.5), maturity (RQ3.6), and inputs, outputs, and compliance evidence (RQ3.7). & Synthesizes a taxonomy and direct mechanism profiles supporting tool selection. \\
\rowsep
RQ4. \textit{What is the state of research and practice in compliance automation?} Volume, venues, and research types (RQ4.1), contributors and publishers (RQ4.2), and domain or source gaps (RQ4.3). & Evaluates field maturity, growth trends, key research clusters, and research--practice gaps. \\
\bottomrule
\end{tabularx}
\end{table}

\subsection{Search Strategy and Eligibility Criteria}
\label{sec:search-strategy}

Following the Quasi-Gold Standard (QGS) method of Zhang et al.~\cite{zhang2011identifying}, we assembled 27 known-relevant seed studies across requirements engineering, formal methods, process mining, static analysis, and security to derive a Boolean query anchoring on \texttt{"compliance"}, paired with automation and verification modifiers and scoped to software and AI domains. We then searched across four major digital libraries---Scopus, Web of Science, IEEE Xplore, and ACM Digital Library Extended~\cite{chen2010towards}---targeting English-language studies from 2015--2026 (executed in June 2026) and retrieving 901 initial records, reducing to 571 unique records after deduplication (Table~\ref{tab:search-strings}). Study selection was guided by explicit inclusion and exclusion criteria summarized in Table~\ref{tab:eligibility}.

\begin{table}[t]
\centering
\caption{Search String and Initial Retrieval Results Across Digital Libraries}
\label{tab:search-strings}
\scriptsize
\setlength{\tabcolsep}{4pt}
\begin{tabularx}{\textwidth}{@{}Y C{0.95cm} C{1.15cm} C{0.95cm} C{1.15cm} C{0.85cm}@{}}
\toprule
\textbf{Search String} & \textbf{Scopus} & \textbf{Web of Sci.} & \textbf{IEEE} & \textbf{ACM DL} & \textbf{Total} \\
\midrule
\texttt{"compliance"} AND (\texttt{"automated"} OR \texttt{"automation"}) AND (\texttt{"checking"} OR \texttt{"verification"}) AND (\texttt{"information technology"} OR \texttt{"software"} OR \texttt{"software system"} OR \texttt{"AI"} OR \texttt{"artificial intelligence"}) & 572 & 162 & 119 & 48 & 901 \\
\midrule
Unique Records Retained After Deduplication & 400 & 23 & 110 & 38 & 571 \\
\bottomrule
\end{tabularx}
\end{table}

\begin{table}[t]
\centering
\caption{Inclusion and Exclusion Criteria Applied During Study Selection}
\label{tab:eligibility}
\scriptsize
\setlength{\tabcolsep}{4pt}
\begin{tabularx}{\textwidth}{@{}Y Y@{}}
\toprule
\textbf{Inclusion Criteria} & \textbf{Exclusion Criteria} \\
\midrule
IC1: Written in English and accessible in full text. & EC1: Short papers, extended abstracts, tutorials, or editorials ($<4$ pages without a concrete mechanism). \\
\rowsep
IC2: Describes a specific computational mechanism for verifying compliance of a software system or software-intensive process. & EC2: Discusses regulatory compliance only at an abstract conceptual or policy level without a computational mechanism. \\
\rowsep
IC3: Targets legal, regulatory, contractual, or standards-based obligations (e.g., GDPR, EU AI Act, DO-178C, ISO~26262, SOX, HIPAA, WCAG). & EC3: Addresses general software testing, verification, or quality assurance with no regulatory or standards compliance context. \\
\rowsep
IC4: Provides sufficient technical detail to extract operational characteristics, preconditions, limitations, or evaluation evidence. & EC4: Targets purely physical product certification, construction codes (BIM), or legal reasoning without a software target. \\
\rowsep
IC5: Peer-reviewed journal, conference, or workshop paper, book chapter, or authoritative technical report (2015--2026 primary window; seminal pre-2015 works admitted via backward snowballing). & EC5: Duplicate publications across digital libraries or snowballing tracks (retaining the most complete archival version). \\
\rowsep
IC6: Grey-literature sources (screened separately) additionally satisfy source authority, methodology, objectivity, and date thresholds~\cite{garousi2019guidelines}. & EC6: Marketing brochures, press releases, vendor product pages, or unverified forum threads lacking technical mechanism detail. \\
\bottomrule
\end{tabularx}
\end{table}

\subsection{Study Selection and Quality Assessment}
\label{sec:study-selection}

\begin{figure}[t]
\centering
\includegraphics[width=0.76\textwidth]{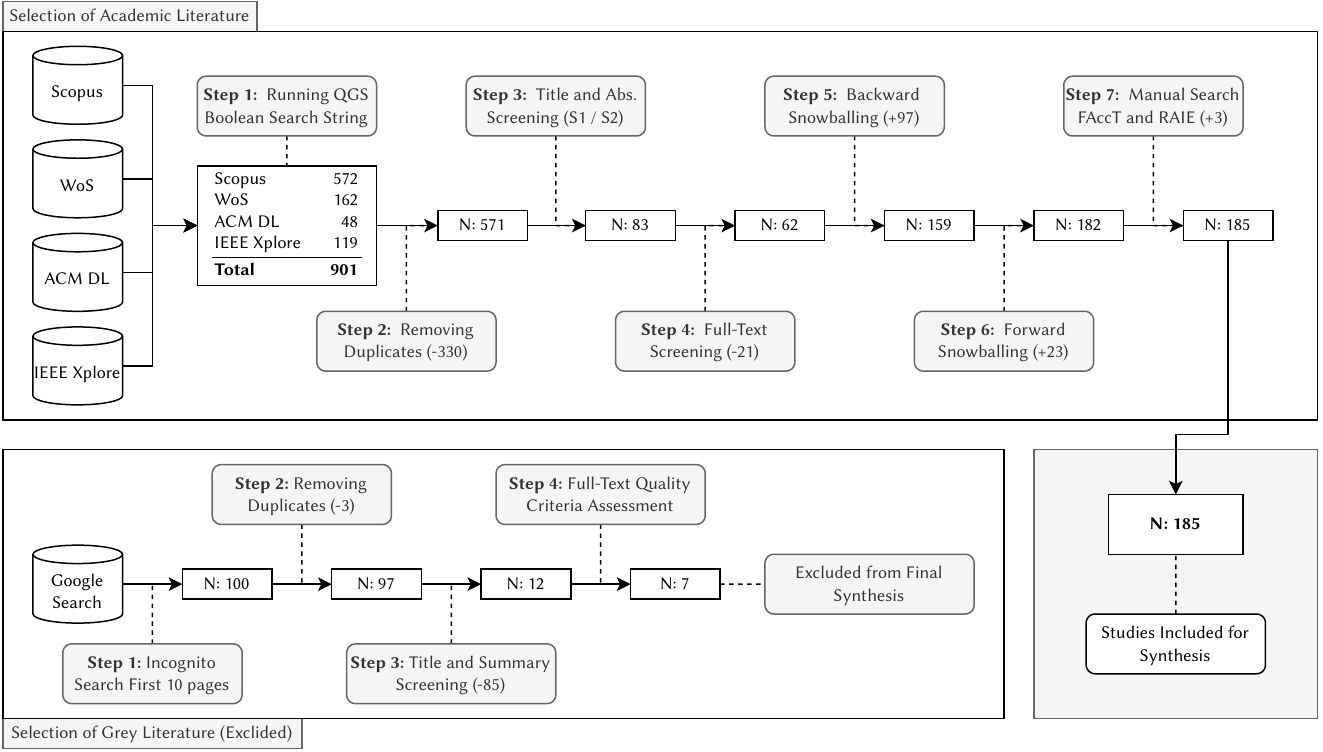}
\caption{Study selection funnel across digital libraries, backward and forward snowballing, manual venue checks, and the separate grey-literature track.}
\label{fig:selection-process}
\end{figure}

Title and abstract screening over the 571 deduplicated database records retained 83 papers for full-text screening, of which 62 met all eligibility criteria. Independent review by the second author achieved strong inter-rater agreement under Gwet's $\mathrm{AC}_1$~\cite{gwet2008computing} ($\mathrm{AC}_1 = 0.89$), with disagreements resolved during full-text screening. Because compliance research spans communities using disparate terminology, we supplemented database searching with systematic backward and forward snowballing~\cite{wohlin2014guidelines}. Through \emph{backward} snowballing we obtained 188 papers from the studies' reference lists and admitted 97 additional papers, including 15 foundational works published between 2006 and 2014. We then performed \emph{forward} snowballing via Crossref and OpenAlex obtaining 25 papers and including 23 of them, while targeted manual checks of recent AI-governance venues (ACM FAccT and IEEE/ACM RAIE) contributed 3 studies. Together, these tracks yielded our final corpus of 185 primary studies (\texttt{A\_001}--\texttt{A\_185}), summarized in Figure~\ref{fig:selection-process} and Table~\ref{tab:selected-studies}.

Following our multivocal protocol~\cite{garousi2019guidelines}, a separate incognito Google Search track obtained 97 unique results and identified 7 eligible grey-literature sources, which were kept out of our academic coding corpus of 185 studies (Table~\ref{tab:selected-studies}); we therefore make no grey-literature synthesis claims and revisit this limitation in Sections~\ref{sec:rq4-gaps} and~\ref{sec:threats}. For academic quality assessment, we evaluated the studies against the six criteria adapted from Kitchenham and Charters~\cite{kitchenham2007guidelines} (Table~\ref{tab:quality-criteria}). The studies scored an  average of 4.86/6.0 (median 5.0, range 2.0--6.0), strongest on aim clarity (1.00) and peer-reviewed venue (0.93) and lowest on evaluation rigor (0.62).

\begin{table}[t]
\centering
\caption{Quality Assessment Rubric for Academic Primary Studies ($n = 159$ Scored Primary and Backward-Snowballed Studies)}
\label{tab:quality-criteria}
\scriptsize
\setlength{\tabcolsep}{4pt}
\begin{tabularx}{\textwidth}{@{}L{2.3cm} Y C{1.45cm} C{1.1cm}@{}}
\toprule
\textbf{Criterion} & \textbf{Assessment Question} & \textbf{Scale} & \textbf{Mean} \\
\midrule
Aim Clarity & (Q1) Does the study clearly state its research or engineering aim? & 0 / 0.5 / 1.0 & 1.00 \\
Methodology & (Q2) Does the study clearly describe its compliance-verification design? & 0 / 0.5 / 1.0 & 0.81 \\
Evaluation Rigor & (Q3) Is the mechanism empirically evaluated rather than illustrated only by example? & 0 / 0.5 / 1.0 & 0.62 \\
Limitations & (Q4) Are technical or methodological limitations explicitly discussed? & 0 / 0.5 / 1.0 & 0.78 \\
Data Support & (Q5) Are the study's conclusions supported by reported data or formal evidence? & 0 / 0.5 / 1.0 & 0.71 \\
Publication Venue & (Q6) Is the study published in a recognized peer-reviewed venue? & 0 / 0.5 / 1.0 & 0.93 \\
\midrule
\multicolumn{3}{@{}r}{Overall Scored Mean / Median (Maximum = 6.0)} & 4.86 / 5.00 \\
\bottomrule
\end{tabularx}
\end{table}

\begin{table}[t]
\centering
\caption{Selected Primary Studies by Publication Venue Type ($N = 185$)}
\label{tab:selected-studies}
\scriptsize
\setlength{\tabcolsep}{4pt}
\begin{tabularx}{\textwidth}{@{}L{2.05cm} Y C{0.75cm}@{}}
\toprule
\textbf{Venue Type} & \textbf{Selected Primary Studies} & \textbf{Total} \\
\midrule
Conference & \cite{A005,A009,A010,A012,A013,A016,A019,A021,A022,A025,A026,A027,A028,A031,A035,A036,A038,A039,A040,A042,A044,A045,A046,A048,A051,A055,A058,A059,A064,A065,A066,A069,A071,A072,A073,A074,A076,A078,A079,A080,A082,A083,A086,A087,A091,A094,A095,A096,A097,A099,A100,A101,A102,A108,A109,A110,A111,A112,A114,A115,A116,A118,A119,A120,A121,A122,A123,A125,A126,A127,A130,A131,A132,A133,A134,A135,A140,A141,A143,A145,A149,A151,A152,A153,A154,A155,A158,A159,A161,A162,A165,A166,A169,A176,A177,A184,A185} & 97 \\
\rowsep
Journal & \cite{A001,A002,A003,A004,A006,A007,A008,A011,A014,A015,A017,A018,A020,A023,A029,A030,A032,A033,A034,A037,A041,A043,A050,A052,A053,A056,A057,A061,A062,A063,A067,A070,A075,A077,A081,A084,A088,A090,A093,A098,A103,A104,A105,A106,A107,A113,A117,A124,A128,A129,A136,A137,A138,A139,A142,A146,A147,A148,A150,A157,A160,A163,A167,A168,A170,A171,A172,A173,A174,A175,A179,A180,A182} & 73 \\
\rowsep
Workshop & \cite{A047,A060,A089,A092,A164,A178,A181,A183} & 8 \\
Book Chapter & \cite{A024,A054,A068,A085,A144,A156} & 6 \\
Technical Report & \cite{A049} & 1 \\
\midrule
\multicolumn{2}{@{}r}{Total Selected Primary Studies} & 185 \\
\bottomrule
\end{tabularx}
\end{table}

\subsection{Data Extraction, Qualitative Coding, and Replication Package}
\label{sec:extraction-synthesis}

Across all 185 selected primary studies (3,262 pages in total), we extracted bibliographic metadata verified against our exports from the digital libraries and OpenAlex~\cite{garousi2017experience}, and conducted full-text inductive thematic analysis~\cite{braun2006using,cruzes2011recommended,saldana2021coding}. Every paper was analyzed in full context against the growing codebook and 15 RQ-bound analytical families (\textit{Definition}, \textit{Activity}, \textit{Component}, \textit{Quality requirement}, \textit{Challenge}, \textit{Mechanism}, \textit{Best} and \textit{Bad practice}, \textit{Evaluation}, \textit{Precondition}, \textit{Limitation}, \textit{Maturity}, \textit{Evidence}, \textit{Input}, and \textit{Output}).

\begin{figure}[t]
\centering
\includegraphics[width=0.81\textwidth]{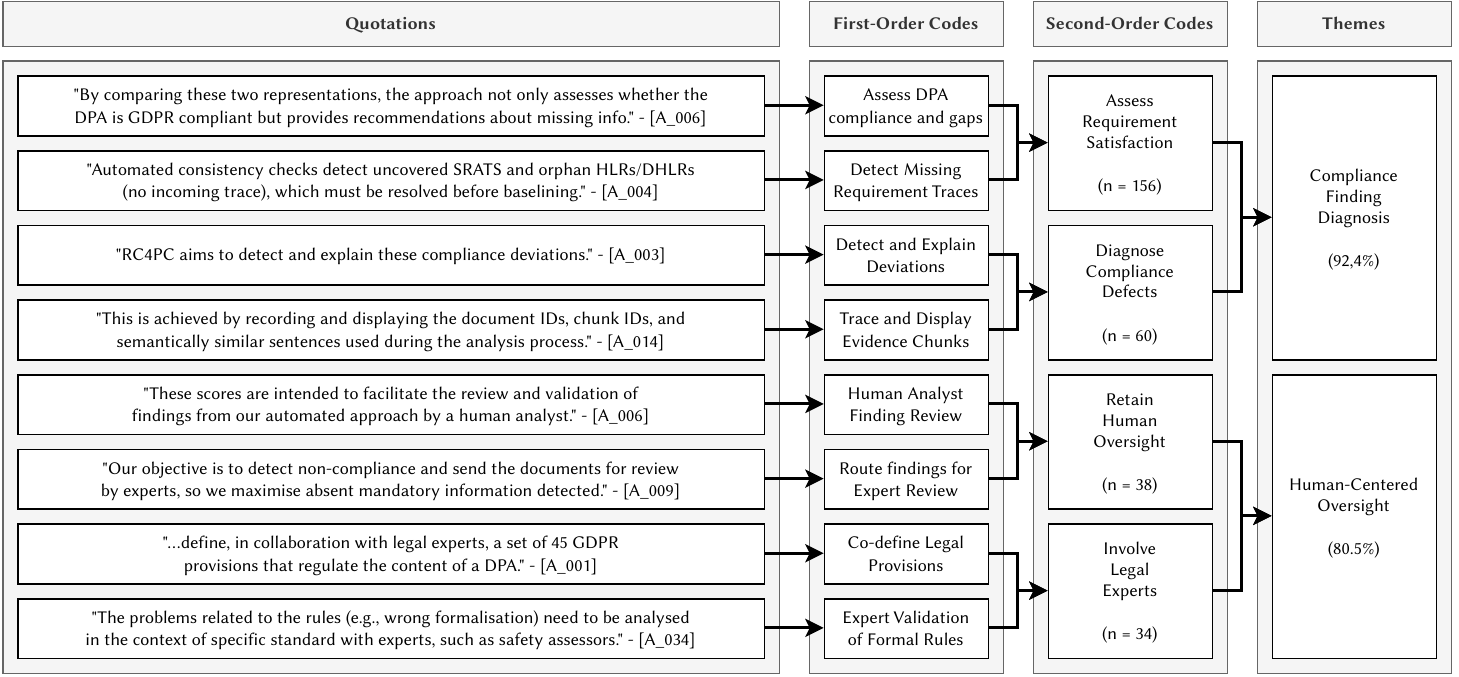}
\caption{Representative output from our thematic analysis process, showing how verbatim quotations from primary academic studies were distilled into first-order codes, abstracted into second-order codes, and grouped into themes.}
\label{fig:thematic-example}
\end{figure}

Our synthesis followed four stages. First, during \textit{pilot coding and codebook stabilization}, we performed open coding on an initial sample of 50 randomly selected studies and extended it in three batches of ten papers (80 studies total) until the codebook reached code saturation, yielding a stabilized initial codebook of 231 codes with almost all findings in the final batch captured by existing codes. Second, during \textit{full-corpus coding}, the remaining 105 papers were coded iteratively, with the second author cross-checking coding consistency on a sample of 16 studies (1,003 coded findings reviewed) and resolving disagreements through consensus meetings~\cite{kitchenham2007guidelines}. Third, \textit{within-family consolidation and relationship mapping} returned 252 consolidated codes and 6,939 code--paper pairs (mean 37.51 codes per paper)%
, alongside a matrix directly linking each mechanism to its preconditions, limitations, inputs, outputs, compliance evidence, evaluations, and maturity. Fourth, \textit{thematic synthesis} partitioned all 252 codes without overlap into 22 themes. Figure~\ref{fig:thematic-example} illustrates this abstraction from quotations to codes and themes.

\subsubsection{Replication Package}
To support transparency and reproducibility, our companion replication archive\footnote{Available on Zenodo at \url{https://doi.org/10.5281/zenodo.25240873}.} releases the Electronic Appendix, the ATLAS.ti coding project, the complete bibliography of all 185 studies and selected-source list with quality scores, the final codebook with definitions and coding guidance, all 264 RQ--theme tables, and high-resolution vector figures.

\section{Automated Regulatory Compliance Verification: Definitions, Functionalities, and Elements (RQ1)}
\label{sec:rq1}

In this section we examine how automated regulatory compliance verification is defined (RQ1.1), map its lifecycle functionalities (RQ1.2), and synthesize its core architectural components and reference architecture (RQ1.3) and quality requirements (RQ1.4). The complete lists of definitions, activities, and architectural components, along with their descriptions, are provided in Electronic Appendix~B.

\subsection{Definitions (RQ1.1)}
\label{sec:definitions}

Although automated regulatory compliance verification is studied across software engineering, business process management, and artificial intelligence and law, its definitions vary with the artifacts inspected and the legal regimes targeted. Across the 68 primary studies (36.8\%) that provide an explicit conceptual characterization, authors consistently frame the discipline as \emph{normative conformance verification}, falling into two complementary perspectives summarized in Table~\ref{tab:definitions}. The first adopts a \textit{system-engineering perspective}, defining compliance verification as determining whether software development processes, business workflows, or system architectures satisfy formalized regulatory rules~\cite{A002,A016,A031,A033,A066,A115,A144}. The second adopts a \textit{legal-governance perspective}, focusing on regulatory completeness over contracts and DPAs, consistency between disclosed privacy policies and observed software behavior, consent subsumption, and traceable AI-lifecycle governance~\cite{A001,A030,A059,A061,A098,A161}.

\begin{table}[t]
\centering
\caption{Representative Definitions of Automated Regulatory Compliance Verification Across Primary Studies (RQ1.1): System-Engineering Perspective (Top) and Legal-Governance Perspective (Bottom)}
\label{tab:definitions}
\scriptsize
\setlength{\tabcolsep}{4pt}
\begin{tabularx}{\textwidth}{@{}L{2.25cm} Y L{3.1cm}@{}}
\toprule
\textbf{Emphasis} & \textbf{Representative Definition / Conceptual Characterization} & \textbf{Articles Referenced} \\
\midrule
Software Process & \textit{``Compliance or conformance checking is the verification of whether a process used to develop a specific software application adheres to a determined set of normative requirements (i.e., standards, policies, or regulations).''} & \cite{A002,A020,A032,A034,A066,A097,A154,A158,A175} \\
\rowsep
Business Process & \textit{``Business process compliance is a relationship between the formal representation of a process model and the formal representation of the relevant regulations,''} assessing whether execution paths satisfy obligations and prohibitions. & \cite{A003,A011,A024,A028,A031,A033,A039,A043,A070,A092,A136,A160} (rep.) \\
\rowsep
System Architecture & \textit{``In the context of software architecture, compliance refers to ensuring that the system design adheres to requirements in line with applicable standards,''} including compliance-by-design and architectural controls. & \cite{A016,A069,A109,A112,A115,A119,A133,A144,A148} \\
\midrule[\heavyrulewidth]
Contract / DPA & \textit{``GDPR compliance checking is the assessment of the provisions of a compliance document in relation to: (1) a regulation, (2) another document in the supply chain, and (3) an operation,''} including clause completeness. & \cite{A001,A009,A010,A015,A047,A126,A129,A151} \\
\rowsep
Privacy / Consent & \textit{``Compliance issues exist when an app's [or website's] actual data practices are not consistent with the practices disclosed in its privacy policy,''} or when business policies fail consent subsumption ($BP \sqsubseteq CPS$). & \cite{A048,A059,A061,A064,A077,A088,A117,A161,A172} \\
\rowsep
AI Lifecycle & \textit{``AI compliance checking refers to the systematic and traceable process of verifying whether an artificial intelligence system meets applicable legal, ethical, and organizational requirements''} across its lifecycle. & \cite{A005,A030,A098,A128,A184} \\
\bottomrule
\end{tabularx}
\end{table}

Despite these differing emphases, four conceptual primitives recur consistently across the literature: applicable normative criteria derived from laws or standards, concrete target artifacts or executions, automated conformance checking to expose violations or omissions, and lifecycle coverage spanning design time, delivery, and runtime. Following established conceptual-synthesis guidelines~\cite{gong2021developing,wacker2004theory,suddaby2010construct}, we integrate these shared elements into a unified working definition:

\begin{quote}
\itshape
Automated regulatory compliance verification for software systems is a systematic, tool-supported process that evaluates whether software artifacts, process models, policies, contractual documents, or observed operational executions adhere to applicable normative criteria derived from laws, regulations, or standards. It covers formalizing or structuring regulatory requirements, aligning them with system or behavioral representations, automatically detecting violations or missing provisions across design-time, delivery, and runtime stages, and producing traceable diagnostic or audit evidence to support accountable human oversight.
\end{quote}

\subsection{Functionalities of Automated Compliance Verification (RQ1.2)}
\label{sec:functionalities}

\begin{figure}[t]
\centering
\includegraphics[width=0.86\textwidth]{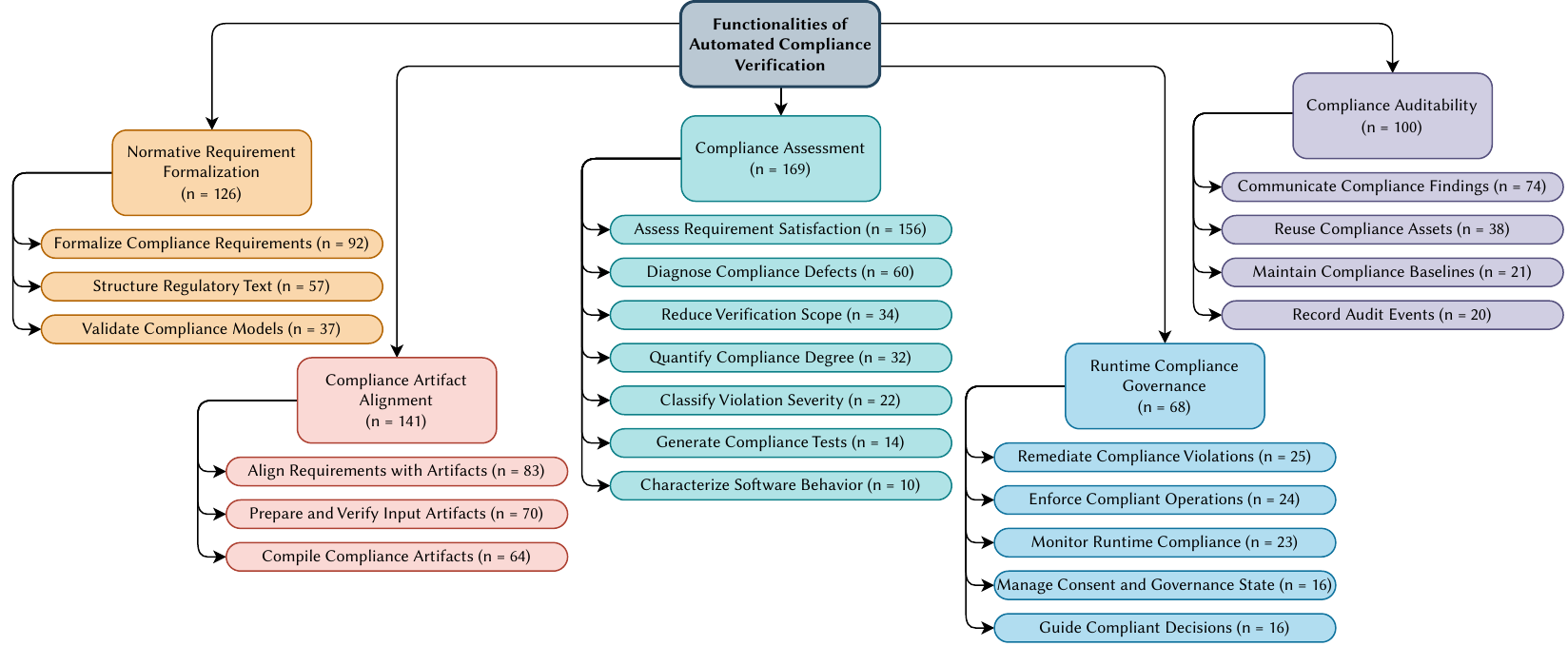}
\caption{Key Functionalities Provided by Automated Regulatory Compliance Verification Mechanisms (RQ1.2).}
\label{fig:functionalities}
\end{figure}

In line with this definition, compliance-automation mechanisms rely on 22 recurring operational activities observed across 180 of the 185 primary studies (97.3\%). Organizing these activities yields five core lifecycle phases summarized in Table~\ref{tab:core-activities} and depicted in Figure~\ref{fig:functionalities} (the complete list of activities and their descriptions are provided in Electronic Appendix~B).

\begin{table}[t]
\centering
\caption{Core Lifecycle Phases and Activities in Automated Regulatory Compliance Verification (RQ1.2; $N = 185$)}
\label{tab:core-activities}
\scriptsize
\setlength{\tabcolsep}{4pt}
\begin{tabularx}{\textwidth}{@{}L{2.75cm} Y L{2.65cm} C{1.25cm}@{}}
\toprule
\textbf{Lifecycle Phase} & \textbf{Activities ($n$)} & \textbf{Articles Referenced} & \textbf{Total (\%)} \\
\midrule
Normative Requirement Formalization & Structure regulatory text (57); formalize compliance requirements (92); validate compliance models (37). & \cite{A001,A003,A006,A031,A052,A061} & 126 (68.1\%) \\
\rowsep
Compliance Artifact Alignment & Prepare and verify input artifacts (70); align requirements with artifacts (83); compile compliance artifacts (64). & \cite{A002,A004,A005,A006,A042,A059} & 141 (76.2\%) \\
\rowsep
Compliance Assessment & Reduce verification scope (34); assess requirement satisfaction (156); diagnose compliance defects (60); quantify compliance degree (32); classify violation severity (22); generate compliance tests (14); characterize software behavior (10). & \cite{A001,A003,A006,A014,A017,A042} & 169 (91.4\%) \\
\rowsep
Runtime Compliance Governance & Monitor runtime compliance (23); manage consent and governance state (16); enforce compliant operations (24); guide compliant decisions (16); remediate compliance violations (25). & \cite{A005,A012,A033,A036,A080,A141} & 68 (36.8\%) \\
\rowsep
Compliance Auditability & Record audit events (20); communicate compliance findings (74); reuse compliance assets (38); maintain compliance baselines (21). & \cite{A001,A003,A007,A022,A058,A181} & 100 (54.1\%) \\
\bottomrule
\end{tabularx}
\end{table}

\subsubsection{Normative Requirement Formalization}
This opening phase builds the structured legal baseline needed for automated checking. When obligations reside in unstructured prose such as regulations, privacy policies, or contracts, NLP classifiers, semantic-role parsers, and LLM extractors first isolate regulated actors, obligations, rights, and cross-references~\cite{A001,A006,A052,A108}. Next, requirement formalization translates these extracted elements into executable notations---such as deontic logic, temporal patterns, Alloy or Z specifications, OWL2/SHACL axioms, or Policy-as-Code rules---while preserving exceptions and reparations~\cite{A003,A004,A031,A047,A061}. Before applying the resulting baseline to software systems, validation checks verify internal consistency, satisfiability, schema conformance, and conflict freedom~\cite{A003,A028,A031,A048,A061}.

\subsubsection{Compliance Artifact Alignment}
Formal rules cannot be evaluated directly against raw repositories, graphical process diagrams, or unparsed legal documents. To close this gap, mechanisms first prepare and verify input artifacts---normalizing and embedding textual documents~\cite{A006,A010}, extracting dependency graphs and API data flows from source code or binaries~\cite{A005,A059,A103}, aggregating organizational records such as GDPR Records of Processing Activities~\cite{A007}, and checking the integrity of third-party evidence~\cite{A053,A157}. Alignment then establishes explicit trace links binding regulatory clauses to safety requirements, annotated BPMN or SPEM tasks, contractual provisions, or observed software behaviors~\cite{A004,A006,A034,A059,A161}. Finally, model-driven transformations compile these visual or domain-specific specifications into solver-native verification inputs (such as timed automata, PLTL, SPARQL, or Alloy) or directly executable enforcement policies~\cite{A002,A012,A016,A022,A042}.

\subsubsection{Compliance Assessment}
Compliance assessment is the most common phase in the reviewed literature (169 studies; 91.4\%) and covers the actual checking of software and legal artifacts. Because checking large documents, models, or codebases in full can be expensive, many approaches first narrow the verification scope by filtering out unrelated clauses, extracting relevant subgraphs, or pruning unaffected model branches~\cite{A003,A006,A010,A042}. They then check whether documents, models, source code, or execution traces satisfy the applicable obligations, flagging issues such as missing contract clauses, forbidden workflow paths, or broken trace links~\cite{A001,A004,A006,A031,A092}.

Rather than returning only a pass or fail result, many systems also help interpret the findings. Diagnostic mechanisms explain where and why a violation occurred (for example, via model-checking counterexamples, exact source sentences, or minimal repair paths~\cite{A004,A014,A017,A140}), while scoring and classification methods measure the degree of conformance and rank the severity of detected issues~\cite{A002,A003,A006,A022,A029,A175}. Finally, when static inspection is not enough, some approaches derive compliance test cases from formal models~\cite{A027,A055,A112,A155} or analyze code and network traffic directly to see how the software handles personal data in practice~\cite{A012,A019,A041,A161}.

\subsubsection{Runtime Compliance Governance}
Static checks before deployment cannot observe live data or changing user consents, so runtime governance extends compliance checking into production (68 studies; 36.8\%). Runtime monitors continuously check event streams and live accountability records against active obligations~\cite{A007,A033,A092,A141}, while state-management mechanisms track triggered duties and propagate updated user consents across system services~\cite{A012,A024,A053,A061}.

When a violation is about to happen or has already occurred, systems respond in three ways. Enforcement mechanisms block or adjust non-compliant actions directly through access-control and safety guards~\cite{A004,A012,A036,A064}. Where automatic blocking is too disruptive, guidance tools warn developers and operators before a rule is broken~\cite{A005,A013,A032}. Finally, remediation mechanisms help restore compliance by repairing process models, generating policy or code patches, or adjusting compliance controls~\cite{A005,A080,A120,A131,A147}.

\subsubsection{Compliance Auditability}
Running a compliance check once is not enough if an organization cannot prove compliance to auditors or keep its checks up to date over time (100 studies; 54.1\%). Audit infrastructures record timestamped operational events alongside adjudication rationales (human experts' decisions to confirm, override, or resolve ambiguous verdicts), often using tamper-evident logs or distributed ledgers~\cite{A007,A058,A121,A141}. Reporting tools then turn technical results into formats usable by legal, audit, and engineering stakeholders, such as gap reports, license matrices, regulatory packages, and dashboards~\cite{A001,A005,A007,A022,A089}.

To avoid repeating formalization work from scratch, many approaches store reusable rule templates, patterns, and verified proofs for use across contracts or product variants~\cite{A002,A006,A013,A034,A049}. Maintenance workflows also track regulatory amendments and software updates so that only affected parts of the compliance baseline need to be re-verified~\cite{A003,A007,A015,A062}.

\subsection{Key Architectural Components and Reference Architecture (RQ1.3)}
\label{sec:components}

\begin{figure}[t]
\centering
\includegraphics[width=0.88\textwidth]{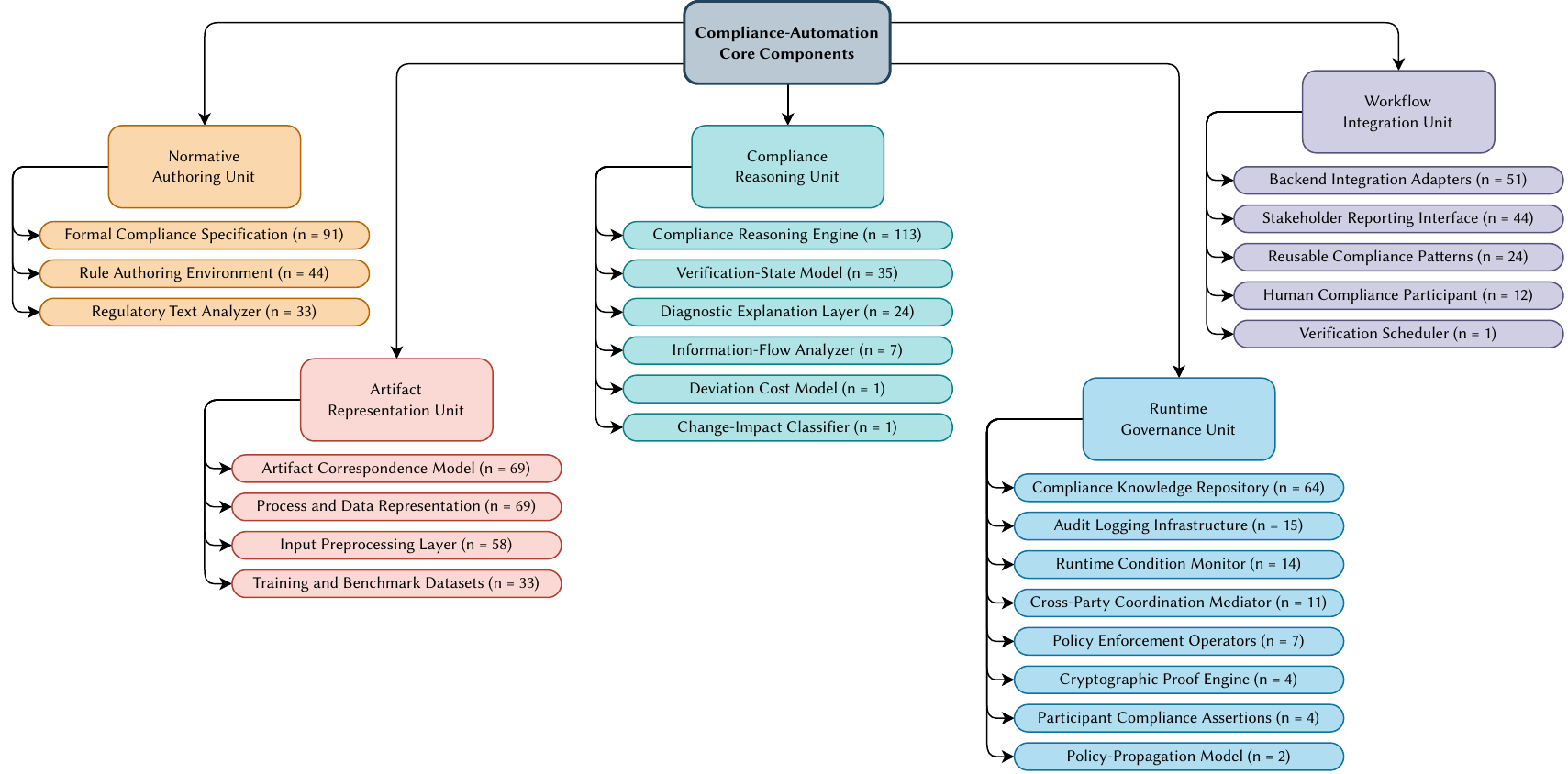}
\caption{Key Architectural Components of Compliance-Automation Mechanisms (RQ1.3).}
\label{fig:components}
\end{figure}

Understanding how compliance-automation mechanisms are structured helps engineers evaluate and integrate possible solutions. Across 179 studies (96.8\%), we identified 26 recurring architectural components grouped into five modular units, shown in Figure~\ref{fig:components} (the complete list of components and their descriptions are provided in Electronic Appendix~B). We integrated all 26 components into a reference architecture in Section~\ref{sec:reference-architecture} (Figure~\ref{fig:reference-architecture}).

\subsubsection{Normative Authoring Unit}
This unit creates and structures machine-processable regulatory criteria. Its central element is the \textit{Formal Compliance Specification}, which encodes regulatory obligations, conditions, and cross-references in languages such as DDL, FCL, LTL, OWL2/SHACL, Alloy, JsonLogic, or Rego~\cite{A003,A004,A009,A031,A061,A181}. Because raw formal notations are hard for legal and domain specialists to write directly, interactive \textit{Rule Authoring Environments} offer visual BPMN-Q, UML, EMF/Xtext, or low-code interfaces for drafting and checking rules~\cite{A009,A013,A016,A089,A104}. Alongside them, \textit{Regulatory Text Analyzers} use NLP and machine learning to extract relevant legal statements directly from unstructured prose~\cite{A001,A006,A018,A052}.

\subsubsection{Artifact Representation Unit}
Target systems and documents must be converted into structured formats before automated checking can run. \textit{Input Preprocessing Layers} handle upstream tasks such as tokenization, semantic embedding, SPDX license normalization, and feature extraction~\cite{A001,A005,A006,A059}. \textit{Process and Data Representations} then capture the BPMN workflows, Petri nets, AADL architectures, or data-flow graphs under review~\cite{A002,A004,A009,A012,A017}, while \textit{Artifact Correspondence Models} explicitly link regulatory clauses to the responsible software components or process tasks~\cite{A002,A004,A022,A034}. Approaches that rely on machine learning also depend on \textit{Training and Benchmark Datasets} containing expert-annotated DPAs, privacy policies, and regulatory question--answer pairs~\cite{A001,A009,A014,A029,A138}.

\subsubsection{Compliance Reasoning Unit}
This unit carries out the core compliance checks. At its center is the \textit{Compliance Reasoning Engine} (the most common component in the corpus), which checks conformance using model checkers, SMT or deontic reasoners, OWL2/SHACL engines, similarity matchers, or agentic LLM/RAG verifiers~\cite{A001,A002,A006,A042,A077,A131}. During execution, \textit{Verification-State Models} track exploration trees and active obligations~\cite{A011,A028,A039,A092}, while \textit{Diagnostic Explanation Layers} turn raw solver outputs into visual counterexamples, logical traces, or clause-level explanations~\cite{A014,A017,A046,A054,A120}. To inspect implementation behavior directly, \textit{Information-Flow Analyzers} combine static taint tracking with dynamic traffic inspection~\cite{A019,A023,A059,A094,A161}. Some pipelines also include a \textit{Deviation Cost Model} to weight non-compliance severity~\cite{A175} or a \textit{Change-Impact Classifier} to limit re-verification to affected model regions~\cite{A003}.

\subsubsection{Runtime Governance Unit}
Sustaining compliance during operation requires persistent storage for compliance state and audit proof. \textit{Compliance Knowledge Repositories} serve as this central store for versioned rules, trace matrices, and certification evidence graphs such as RACK~\cite{A002,A004,A005,A022,A122}, while \textit{Audit Logging Infrastructures} record operational events and compliance decisions for later inspection, optionally using tamper-evident logs or blockchain-backed storage~\cite{A025,A032,A040,A121,A141}. As software runs, \textit{Runtime Condition Monitors} watch live events for emerging violations~\cite{A036,A070,A082,A141}. Rather than stopping at passive detection, \textit{Policy Enforcement Operators} intervene to block or adapt non-compliant actions~\cite{A025,A036,A125,A172}, supported by \textit{Policy-Propagation Models} that track how data-governance rules carry over as data moves across processing stages~\cite{A095,A127}. Across organizational boundaries where partners cannot share proprietary internals, \textit{Cross-Party Coordination Mediators} synchronize multi-actor workflows~\cite{A012,A076,A163,A165}, and recent approaches have explored \textit{Participant Compliance Assertions} (local partner attestations) and \textit{Cryptographic Proof Engines} to support encrypted queries and zero-knowledge proofs without revealing private data~\cite{A012,A053,A111,A157,A166}.

\subsubsection{Workflow Integration Unit}
Automated checkers have limited practical impact unless they fit into existing engineering and legal workflows. Rather than building general-purpose formal solvers, language models, or enterprise platforms from scratch, most frameworks rely on external engines such as SMT or model checkers, hosted LLM APIs, and CI/CD or ERP tools. \textit{Backend Integration Adapters} bridge that gap by translating internal compliance models into solver inputs or structured LLM prompts (for example, formatting legal clauses and retrieved context for automated checking) and returning outputs from these external tools~\cite{A003,A007,A010,A014,A131}. To keep verification continuous without manual runs, a \textit{Verification Scheduler} triggers recurring checks automatically~\cite{A053}. Their findings then flow through \textit{Stakeholder Reporting Interfaces} (such as status dashboards and DPO portals~\cite{A002,A004,A007,A022,A089}) to the \textit{Human Compliance Participant}, whom twelve studies model explicitly as part of the architecture because legal specialists and engineers must still review ambiguous results and make final adjudications~\cite{A004,A014,A055,A120,A131}. Finally, \textit{Reusable Compliance Patterns} package verified control-flow and safety fragments for reuse across projects~\cite{A002,A016,A050,A066,A115}.

\begin{figure}[t!p]
\centering
\includegraphics[width=\textwidth]{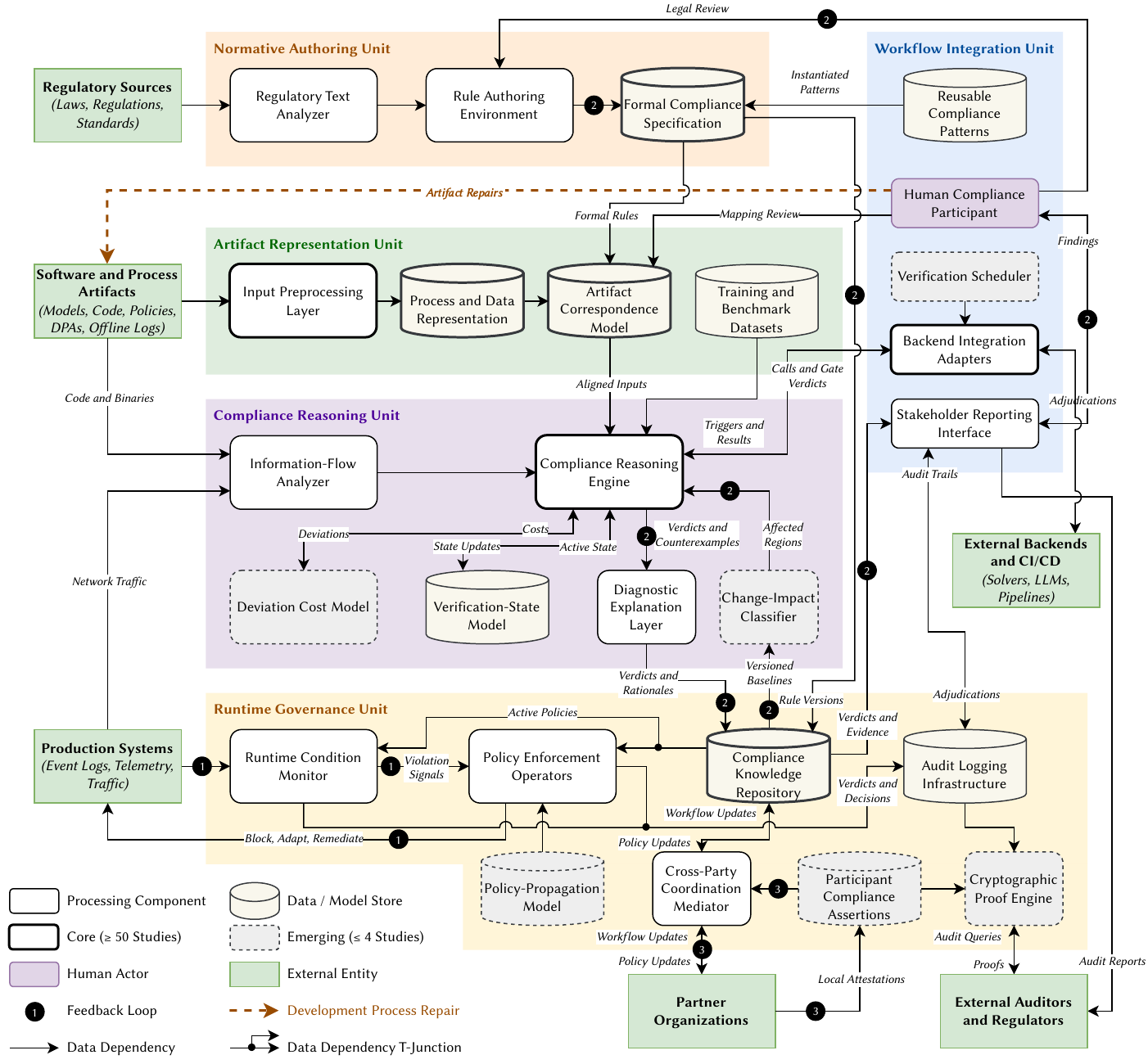}
\caption{Reference Architecture for Automated Regulatory Compliance Verification (RQ1.3).}
\label{fig:reference-architecture}
\end{figure}

\subsubsection{Integrated Reference Architecture}
\label{sec:reference-architecture}
In Figure~\ref{fig:reference-architecture}, we integrate the five units into a technology-independent reference architecture. The 26 components come directly from our coded studies, and the arrows represent our synthesis of their main interactions, derived by mapping component inputs and outputs to Section~\ref{sec:functionalities} and checking them against representative static (BPMN-Q~\cite{A042}, RITE/RACK~\cite{A022,A122}), learned (DERECHA~\cite{A006}, CLAUDETTE~\cite{A029}), runtime (FLARE~\cite{A141}), and cross-party (SPECIAL~\cite{A061}, choreography checking~\cite{A163}) pipelines. During a verification pass, regulatory text analyzers extract legal provisions that specialists refine in rule authoring environments and combine with reusable patterns to publish formal compliance specifications. In parallel, preprocessing layers normalize models, code, policies, DPAs, and offline event logs (supporting process-mining checks~\cite{A092}) into process and data representations, which artifact correspondence models link to formal rules. The reasoning engine then checks these aligned inputs using information-flow facts, labeled datasets, and verification state, passing detected deviations to a deviation cost model to weight severity~\cite{A175}. Backend adapters connect external solvers, LLMs, and CI/CD pipelines~\cite{A022,A120,A181}, sending analysis requests and CI/CD pass/fail compliance results outward while returning external outputs, build triggers, and scheduled sweeps~\cite{A053}. Finally, diagnostic layers turn verdicts and counterexamples into explanations stored alongside rule versions and previously verified compliance baselines (saved snapshots pairing approved rules with the last checked versions of models, contracts, or code and their verdicts) in the compliance knowledge repository.

Three feedback loops and an external repair cycle keep compliance valid over time. In loop~\ding{182}, active policies reach runtime monitors and enforcement operators. Monitors send conformance verdicts straight to tamper-evident audit logs (supporting monitoring-only setups) and forward violation signals to enforcement operators, which combine them with propagated obligations to block, adapt, or remediate live operations while logging their decisions~\cite{A040,A121,A141}. In loop~\ding{183}, reporting interfaces present repository evidence and audit trails to human participants, whose adjudications (final decisions confirming, dismissing, or qualifying automated findings) are logged and whose legal review updates rules in the authoring environment. When updated rules enter the repository, the change-impact classifier compares them with previously verified compliance baselines so the reasoning engine re-checks only affected regions~\cite{A003}, sending updated diagnostics back to reporting interfaces. Human participants also verify that regulatory clauses are accurately linked to the right software artifacts and act on adjudicated findings (including proposed patches from automated refinement workflows~\cite{A131}) to repair code, models, or contracts through the development process (dashed brown arrow), while reporting interfaces compile audit reports for external auditors and regulators.

In loop~\ding{184}, coordination mediators exchange policy and workflow updates between the repository and partner organizations, which return local attestations to keep multi-party compliance state synchronized~\cite{A163,A165}. Branching off this loop, attestations and logged evidence allow cryptographic proof engines to answer external audit queries without exposing confidential artifacts~\cite{A111,A157}. In practice, individual tools implement only parts of this architecture: for example, CLAUDETTE~\cite{A029} centers on a learned reasoning engine, while FLARE~\cite{A141} focuses on loop~\ding{182}.

\subsection{Quality Requirements (RQ1.4)}
\label{sec:quality-reqs}

Across 174 primary studies (94.1\%), we identified 18 quality requirements for automated compliance verification, listed with their reported measurement metrics in Table~\ref{tab:quality-reqs}. Overall, these requirements fall into four main areas: computational performance and analytical accuracy, human usability and auditability, architectural portability and maintainability, and operational confidentiality and resilience.

Which qualities matter most depends on the regulatory domain and the cost of errors, and stating a quality goal is not the same as demonstrating it in practice. For example, when checking contracts against GDPR requirements, missing a mandatory clause exposes an organization to legal risk, while a false alarm only adds a brief manual check; studies in this domain therefore prioritize high recall alongside practical review speed~\cite{A001,A006}.

\begin{table}[t]
\centering
\caption{Quality Requirements, Reported Measurement Metrics, and Study Counts (RQ1.4; All 18 Requirements, $N = 185$)}
\label{tab:quality-reqs}
\scriptsize
\setlength{\tabcolsep}{3.5pt}
\begin{tabularx}{\textwidth}{@{}L{2.35cm} Y Y L{2.2cm} C{0.6cm}@{}}
\toprule
\textbf{Quality Requirement} & \textbf{Description} & \textbf{Reported Measurement Metrics} & \textbf{Articles Referenced} & \textbf{Total} \\
\midrule
Computational Scalability & Manageable latency, memory, and cost at scale. & Runtime, proof latency, throughput, state-space size. & \cite{A001,A006,A011,A036,A042,A111} & 66 \\
\rowsep
Analytical Validity & Task-appropriate accuracy, soundness, and error balance. & Precision, recall, F1/F2, accuracy, $\kappa$, formal soundness. & \cite{A001,A006,A009,A029,A041,A107} & 62 \\
\rowsep
Manual Effort Reduction & Lower human review labor and specialist dependence. & Person-hours saved, share manually reviewed, audit time. & \cite{A001,A004,A020,A052,A098,A130} & 60 \\
\rowsep
Evidence Auditability & Verifiable, tamper-evident, end-to-end traceable records. & Traceability coverage, log completeness, integrity rate. & \cite{A004,A007,A022,A058,A121,A180} & 55 \\
\rowsep
Formal Analyzability & Unambiguous formal semantics with feasible complexity. & Complexity class, validation error rate, expressiveness. & \cite{A039,A058,A070,A081,A083,A097} & 46 \\
\rowsep
Assessment Repeatability & Deterministic or calibrated thresholds and verdict rules. & Decision thresholds, repair cost, similarity cutoffs. & \cite{A001,A024,A093,A102,A140,A181} & 45 \\
\rowsep
Notation Intelligibility & Intuitive rules/models accessible to legal/domain users. & Comprehension scores, learning effort, familiarity ratings. & \cite{A002,A031,A090,A097,A104} & 44 \\
\rowsep
Explanation Understandability & Clear verdict rationales enabling root-cause repair. & Clause alignment, usefulness ratings, counterexample clarity. & \cite{A002,A003,A014,A050,A110,A147} & 41 \\
\rowsep
Semantic Faithfulness & Preserve legal meaning and metadata across translations. & Expert completeness validation, preservation checks. & \cite{A058,A083,A100,A150,A154} & 36 \\
\rowsep
Technology Independence & Avoid lock-in across modeling tools, LLMs, or clouds. & Supported platforms/LLMs, open export (UML/OWL/SPDX). & \cite{A004,A007,A012,A013,A014,A090} & 28 \\
\rowsep
Normative--Operational Alignment & Compatible abstractions linking norms to software. & Mapping coverage, rubric consistency, scale drift. & \cite{A013,A034,A088,A091,A146} & 27 \\
\rowsep
Broad Compliance Coverage & Support diverse obligation types, timing, and stages. & Share of standard clauses, patterns, or stages covered. & \cite{A018,A033,A035,A054,A089} & 26 \\
\rowsep
Capability Extensibility & Add new rules, vocabularies, or checks modularly. & Rule-base modularity, incremental rule-addition effort. & \cite{A006,A066,A097,A103,A160} & 26 \\
\rowsep
Semantic Interoperability & Consistent exchange across tools and organizations. & Template coverage (e.g., 98\% ROPA terms~\cite{A007}), SPDX. & \cite{A005,A006,A007,A013,A031,A061} & 25 \\
\rowsep
Assessment Confidentiality & Protect private data or processes during verification. & Disclosure bounds, cryptographic overhead, minimization. & \cite{A014,A053,A111,A157,A165,A182} & 14 \\
\rowsep
Adaptive Continuity & Sustain alignment under legal amendments or drift. & Recovery time after drift (e.g., 2 weeks~\cite{A120}), adaptation rate. & \cite{A010,A120,A150,A162,A179,A181} & 6 \\
\rowsep
Proactive Violation Response & Warn of impending violations before breaches occur. & Prediction lead time, early-warning precision/recall. & \cite{A033,A095,A177} & 3 \\
\rowsep
Behavioral Preservation & Retain valid executions while repairing violations. & Edit distance, preserved trace ratio, zero new breaches. & \cite{A080} & 1 \\
\bottomrule
\end{tabularx}
\end{table}

\section{Drivers, Adoption Barriers, and Benefits of Automated Compliance Verification (RQ2)}
\label{sec:rq2}

\begin{figure}[t]
\centering
\includegraphics[width=0.90\textwidth]{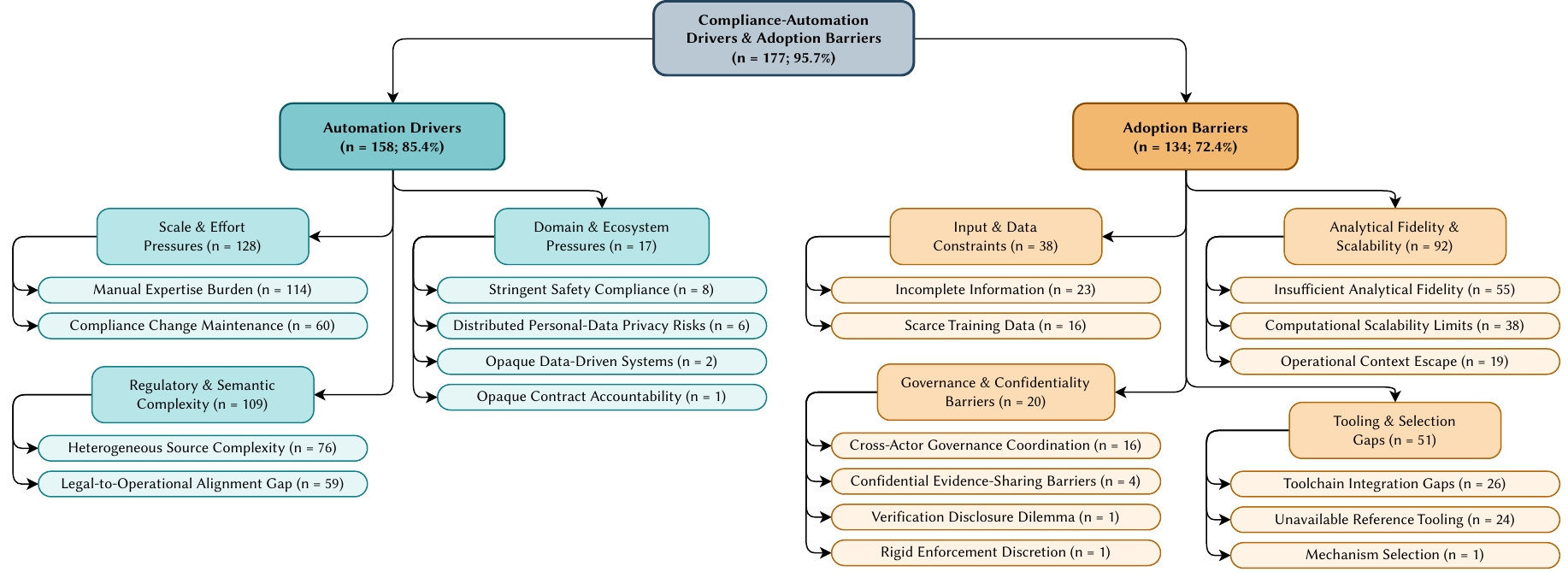}
\caption{Drivers and Adoption Barriers in Automated Regulatory Compliance Verification (RQ2).}
\label{fig:challenges}
\end{figure}

In this section we examine why organizations automate compliance verification, what hinders its adoption, and what benefits it delivers. Across the corpus, 177 of 185 primary studies (95.7\%) report 20 challenges split into \textit{Automation Drivers} (8 compliance problems motivating automation across 158 studies; 85.4\%) and \textit{Adoption Barriers} (12 technical, tooling, data, and governance hurdles across 134 studies; 72.4\%), with 115 studies (62.2\%) reporting both. In Section~\ref{sec:preconditions} (RQ3.5), we separately examine operational limitations tied to specific verification mechanisms. Figure~\ref{fig:challenges} shows all 20 codes and counts (the complete list of drivers and adoption barriers and their descriptions are provided in Electronic Appendix~C).

\subsection{Automation Drivers}
\label{sec:drivers}

\subsubsection{Scale and Effort Pressures}
The strongest push toward automation comes from the human cost of keeping large systems compliant over time (128 studies; 69.2\%). \textit{Manual expertise burden} is the single most reported issue in the corpus ($n=114$): reading lengthy regulations, tracking cross-referenced clauses, and auditing technical artifacts manually is slow and error-prone, while formal temporal and deontic notations themselves impose steep learning curves that make legal specialists reluctant to author rules directly~\cite{A001,A002,A004,A006,A066,A090}. At the same time, \textit{compliance change maintenance} ($n=60$) undermines static manual reviews because regulatory amendments constantly collide with agile software releases, causing silent drift into non-compliance or costly over-compliance whenever audits fall behind~\cite{A001,A003,A007,A062,A120,A181}.

\subsubsection{Regulatory and Semantic Complexity}
Even when expert effort is available, the structure of legal and engineering artifacts makes manual checking difficult (109 studies; 58.9\%). \textit{Heterogeneous source complexity} ($n=76$) arises because regulations, DPAs, privacy policies, system specifications, and logs differ widely in format and bundle multiple cross-referenced duties into dense prose that simple keyword search misses~\cite{A001,A002,A006,A161}. Alongside this sits the \textit{legal-to-operational alignment gap} ($n=59$): regulations are written in abstract, technology-neutral language, leaving a persistent conceptual divide between legal text and concrete APIs, data schemas, and workflow tasks that automated traceability and policy-to-code analyzers aim to bridge~\cite{A006,A007,A009,A059,A094,A144}.

\subsubsection{Domain and Ecosystem Pressures}
Certain application domains also impose demands that manual reviews and conventional testing cannot meet (17 studies; 9.2\%). In safety-critical sectors such as aviation and automotive engineering, \textit{stringent safety compliance} ($n=8$) requires proving system-wide safety properties and assembling certification evidence upfront rather than relying on sample-based testing~\cite{A004,A013,A049,A112}. When personal data moves across connected cloud services and IoT devices, \textit{distributed personal-data privacy risks} ($n=6$) make it hard to track data flows without automated transfer and policy checks~\cite{A012,A040,A076,A146,A172,A182}. Modern AI and autonomous software intensify this pressure, because \textit{opaque data-driven systems} ($n=2$) act through learned weights rather than inspectable code paths~\cite{A082,A157}, and \textit{opaque contract accountability} ($n=1$) blurs who is legally responsible when autonomous agents execute contracts~\cite{A105}.

\subsection{Adoption Barriers}
\label{sec:adoption-barriers}

\subsubsection{Analytical Fidelity and Scalability}
Technical weaknesses in existing checkers often keep organizations from trusting or scaling automated results (92 studies; 49.7\%). The most common obstacle is \textit{insufficient analytical fidelity} ($n=55$): checkers that oversimplify rules or software models miss real violations, raise false alarms, or output bare warnings without explaining what went wrong or how to fix it~\cite{A002,A003,A010,A059,A161}. Making analysis more precise can hit \textit{computational scalability limits} ($n=38$), as formal checks grow rapidly in memory and runtime across enterprise models, rule sets, and dependencies~\cite{A005,A011,A022,A042,A077}. Even accurate, fast static checks face \textit{operational context escape} ($n=19$): checking models or code before release cannot capture live inputs, timing, or service interactions that appear only at runtime~\cite{A002,A004,A033,A177}.

\subsubsection{Tooling and Selection Gaps}
Adoption also stalls when compliance tools do not fit engineering workflows (51 studies; 27.6\%). Under \textit{toolchain integration gaps} ($n=26$), requirements, models, contracts, and build pipelines sit in separate tools with incompatible formats, breaking end-to-end checking~\cite{A004,A007,A022,A122,A181}. This is compounded by \textit{unavailable reference tooling} ($n=24$): mainstream platforms rarely include built-in compliance checkers, and many prototypes are closed-source or tied to narrow formats, hindering adoption and fair comparison~\cite{A003,A032,A040,A138}. Practitioners also struggle with \textit{mechanism selection} ($n=1$) across scattered communities~\cite{A033}, which we address in Section~\ref{sec:rq3}.

\subsubsection{Input and Data Constraints}
Automated checking depends heavily on input quality, yet inputs are often incomplete or costly to prepare (38 studies; 20.5\%). Under \textit{incomplete information} ($n=23$), checkers must handle noisy execution logs, undocumented workflow steps, missing requirement-to-code links, or ambiguous rules, making reliable verdicts hard to reach~\cite{A003,A011,A033,A102}. Machine-learning and NLP approaches face an added hurdle, \textit{scarce training data} ($n=16$): building reliable classifiers requires legal experts to label contracts and policies clause by clause, which is costly and prone to annotator disagreement~\cite{A001,A006,A009,A106,A118}.

\subsubsection{Governance and Confidentiality Barriers}
Organizational structures, secrecy rules, and legal norms also limit automation (20 studies; 10.8\%). \textit{Cross-actor governance coordination} ($n=16$) breaks down when compliance duties are split across internal teams, suppliers, and auditors working on different timelines and incompatible formats~\cite{A007,A022,A031,A066,A130,A181}. Cross-party audits also trigger \textit{confidential evidence-sharing barriers} ($n=4$): most checkers expect direct access to code, models, or logs, which partners withhold for trade-secret or privacy reasons, motivating encrypted, federated, and zero-knowledge checks~\cite{A012,A053,A111,A157,A163,A165,A166,A182}. Two further tensions constrain automation: the \textit{verification disclosure dilemma} ($n=1$), where publishing checking logic for transparency can help actors game the rules~\cite{A182}, and \textit{rigid enforcement discretion} ($n=1$), where strict automated blocking leaves no room for human judgment in legitimate edge cases~\cite{A148}.

\subsection{Organizational Benefits}
\label{sec:benefits}

Table~\ref{tab:benefits} maps the twelve leading compliance-automation functionalities from Section~\ref{sec:functionalities} to the organizational benefits they deliver. Across the literature, systematic automation helps organizations reduce manual review effort, detect missing clauses and policy-to-code inconsistencies early, strengthen diagnostic transparency for legal and engineering teams, adapt rapidly to regulatory amendments, and sustain continuous audit readiness~\cite{A001,A003,A006,A022,A094,A120,A181}.

\begin{table}[t]
\centering
\caption{Mapping of Core Compliance-Automation Functionalities to Organizational Benefits (RQ2)}
\label{tab:benefits}
\scriptsize
\setlength{\tabcolsep}{3.5pt}
\begin{tabularx}{\textwidth}{@{}L{2.45cm} Y Y L{2.15cm} C{0.6cm}@{}}
\toprule
\textbf{Core Functionality} & \textbf{Activity Performed} & \textbf{Organizational Benefit} & \textbf{Articles Referenced} & \textbf{Total} \\
\midrule
Assess Requirement Satisfaction & Evaluate models, documents, code, or traces against rules. & Cuts manual effort; detects violations consistently. & \cite{A001,A006,A017,A029,A031,A131} & 156 \\
\rowsep
Formalize Compliance Requirements & Encode legal clauses into logics, ontologies, or policies. & Eliminates ambiguity; builds machine-checkable baselines. & \cite{A003,A004,A006,A031,A047,A061} & 92 \\
\rowsep
Align Requirements with Artifacts & Establish trace links between norms and software elements. & Bridges legal--engineering silos; verifies realization. & \cite{A004,A006,A034,A044,A059,A161} & 83 \\
\rowsep
Communicate Compliance Findings & Emit gap reports, visual overlays, dashboards, and alerts. & Improves visibility; speeds legal and developer action. & \cite{A006,A007,A022,A028,A089,A122} & 74 \\
\rowsep
Prepare and Verify Input Artifacts & Parse, normalize, and integrity-check source inputs. & Enables uniform checking across prose, code, and logs. & \cite{A005,A006,A010,A053,A059,A120} & 70 \\
\rowsep
Compile Compliance Artifacts & Compile models into solver queries, tests, or policy code. & Reduces coding errors; keeps models and code aligned. & \cite{A012,A016,A026,A042,A064,A141} & 64 \\
\rowsep
Diagnose Compliance Defects & Produce counterexamples, traces, and clause explanations. & Builds auditor trust; pinpoints root causes rapidly. & \cite{A003,A014,A017,A046,A104,A140} & 60 \\
\rowsep
Structure Regulatory Text & Extract legal entities, duties, rights, and data practices. & Accelerates onboarding of regulations and contracts. & \cite{A001,A006,A009,A018,A029,A052} & 57 \\
\rowsep
Reuse Compliance Assets & Curate shared standards templates, patterns, and proofs. & Amortizes formalization cost and speeds recertification. & \cite{A002,A022,A034,A044,A049,A090} & 38 \\
\rowsep
Validate Compliance Models & Check rule bases and ontologies for conflict freedom. & Prevents contradictory policies from false assurance. & \cite{A003,A028,A031,A048,A061} & 37 \\
\rowsep
Remediate Compliance Violations & Refine models, propose patches, and optimize controls. & Restores conformance rapidly; limits exposure. & \cite{A005,A013,A080,A120,A131,A141} & 25 \\
\rowsep
Maintain Compliance Baselines & Compare policy versions, assess impacts, update rules. & Sustains alignment across amendments; prevents drift. & \cite{A002,A003,A007,A015,A062,A181} & 21 \\
\bottomrule
\end{tabularx}
\end{table}

\section{Automated Compliance Verification Framework (RQ3)}
\label{sec:rq3}

In this section we synthesize the solution landscape for automated regulatory compliance verification. We first introduce a taxonomy of 42 compliance-automation mechanisms (RQ3.1, Section~\ref{sec:taxonomy}) and map twelve representative tools across its dimensions (Section~\ref{sec:tools}). We then study documented adoption practices (RQ3.2, Section~\ref{sec:practices}), how proposed mechanisms are evaluated (RQ3.3, Section~\ref{sec:evaluation}), applicability preconditions, limitations, and maturity (RQ3.4--RQ3.6, Section~\ref{sec:preconditions}), and mechanism inputs, outputs, and compliance evidence alongside direct links to preconditions, limitations, evaluations, and maturity (RQ3.7, Section~\ref{sec:evidence-io}). The complete lists of mechanisms, best practices, and input, output, and evidence types and their descriptions are provided in Electronic Appendix~D.

\subsection{Taxonomy of Compliance-Automation Mechanisms (RQ3.1)}
\label{sec:taxonomy}

\begin{figure}[t]
\centering
\includegraphics[width=\textwidth]{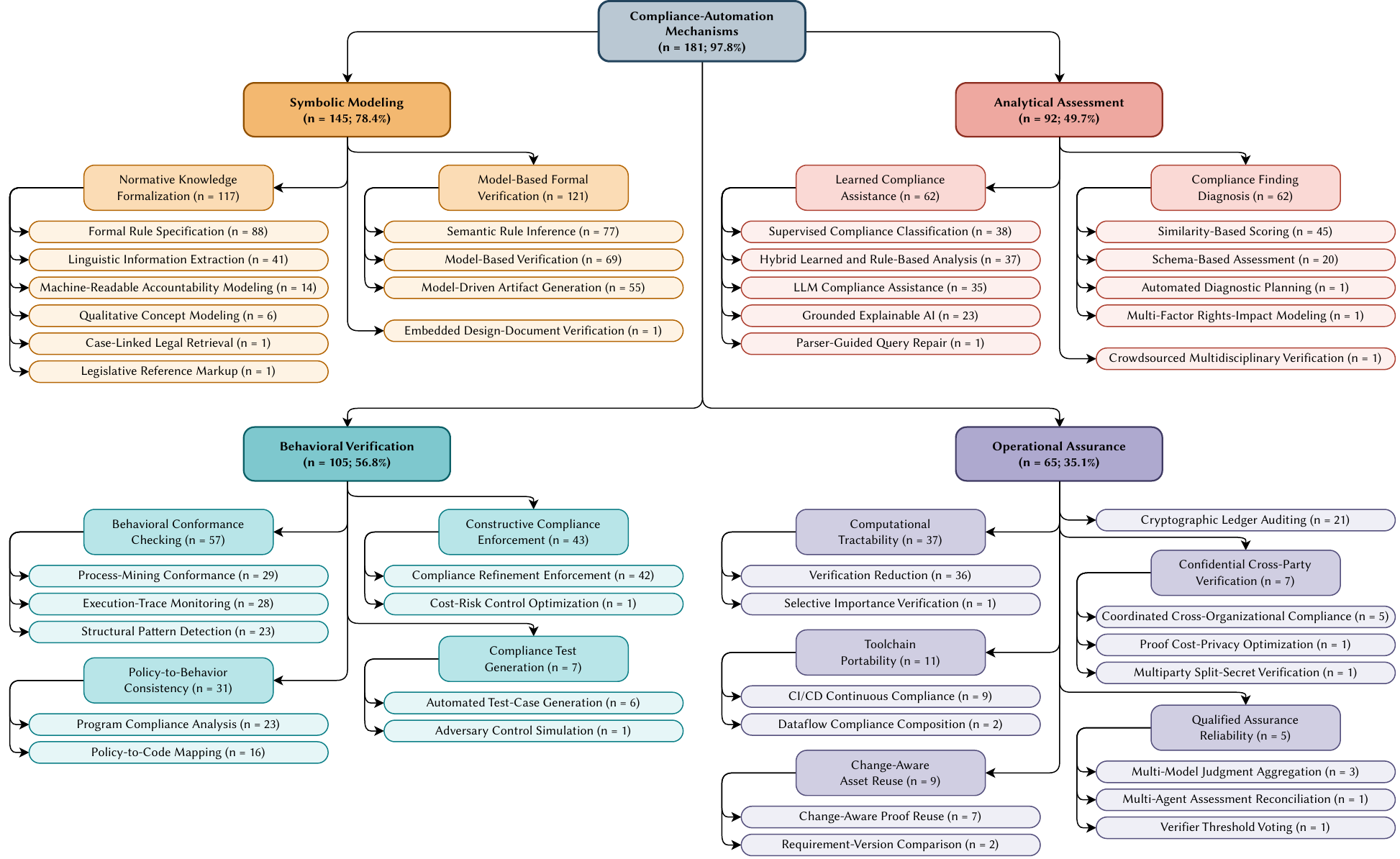}
\caption{Taxonomy of Automated Compliance Verification Mechanisms (RQ3.1).}
\label{fig:mechanism-taxonomy}
\end{figure}

From 181 studies (97.8\%), we organized all 42 mechanisms into 16 themes and four dimensions: \textit{Symbolic Modeling}, \textit{Analytical Assessment}, \textit{Behavioral Verification}, and \textit{Operational Assurance}. Because tools often combine paradigms---such as NLP extraction with formal rule checking, or static model verification with runtime trace monitoring---studies may span multiple dimensions. Figure~\ref{fig:mechanism-taxonomy} presents the full hierarchy across all 42 mechanisms. Table~\ref{tab:taxonomy-codes} summarizes the 16 coded theme groups and the relative counts (the complete list of mechanisms and their descriptions are provided in Electronic Appendix~D).

\begin{table}[t]
\centering
\caption{Coded Theme Groups and Mechanisms in the RQ3.1 Taxonomy ($N = 185$)}
\label{tab:taxonomy-codes}
\scriptsize
\setlength{\tabcolsep}{3.5pt}
\begin{tabularx}{\textwidth}{@{}L{1.95cm} L{2.75cm} Y L{1.95cm} C{1.05cm}@{}}
\toprule
\textbf{Dimension} & \textbf{Coded Theme} & \textbf{Mechanisms ($n$)} & \textbf{Articles Referenced} & \textbf{Total (\%)} \\
\midrule
\multirow{3}{1.95cm}{Symbolic Modeling\\(145; 78.4\%)} & Model-Based Formal Verification & Semantic rule inference (77); model-based verification (69); model-driven artifact generation (55). & \cite{A002,A012,A017,A022,A034} & 121 (65.4\%) \\
\subrowsep
 & Normative Knowledge Formalization & Formal rule specification (88); linguistic information extraction (41); machine-readable accountability modeling (14); qualitative concept modeling (6); case-linked legal retrieval (1); legislative reference markup (1). & \cite{A001,A003,A006,A007,A018,A061} & 117 (63.2\%) \\
\subrowsep
 & Embedded Design-Document Verification & Embed semantic verification models inside editable CAD/design documents (1). & \cite{A139} & 1 (0.5\%) \\
\midrule
\multirow{3}{1.95cm}{Analytical Assessment\\(92; 49.7\%)} & Compliance Finding Diagnosis & Similarity-based scoring (45); schema-based assessment (20); automated diagnostic planning (1); multi-factor rights-impact modeling (1). & \cite{A004,A006,A024,A034,A140} & 62 (33.5\%) \\
\subrowsep
 & Learned Compliance Assistance & Supervised compliance classification (38); hybrid learned and rule-based analysis (37); LLM compliance assistance (35); grounded explainable AI (23); parser-guided query repair (1). & \cite{A001,A003,A009,A014,A179} & 62 (33.5\%) \\
\subrowsep
 & Crowdsourced Multidisciplinary Verification & Collaborative multi-role modeling, testing, and review across legal/engineering teams (1). & \cite{A058} & 1 (0.5\%) \\
\midrule
\multirow{4}{1.95cm}{Behavioral Verification\\(105; 56.8\%)} & Behavioral Conformance Checking & Process-mining conformance (29); execution-trace monitoring (28); structural pattern detection (23). & \cite{A002,A005,A012,A033,A036} & 57 (30.8\%) \\
\subrowsep
 & Constructive Compliance Enforcement & Compliance refinement enforcement (42); cost-risk control optimization (1). & \cite{A002,A016,A034,A080,A147} & 43 (23.2\%) \\
\subrowsep
 & Policy-to-Behavior Consistency & Program compliance analysis (23); policy-to-code mapping (16). & \cite{A004,A019,A041,A059,A094} & 31 (16.8\%) \\
\subrowsep
 & Compliance Test Generation & Automated test-case generation (6); adversary control simulation (1). & \cite{A002,A004,A112,A155,A181} & 7 (3.8\%) \\
\midrule
\multirow{6}{1.95cm}{Operational Assurance\\(65; 35.1\%)} & Computational Tractability & Verification reduction (36); selective importance verification (1). & \cite{A006,A011,A042,A061,A076} & 37 (20.0\%) \\
\subrowsep
 & Cryptographic Ledger Auditing & Distributed-ledger audit trails, smart-contract logging, encrypted storage (21). & \cite{A015,A040,A058,A111,A141} & 21 (11.4\%) \\
\subrowsep
 & Toolchain Portability & CI/CD continuous compliance (9); dataflow compliance composition (2). & \cite{A022,A089,A120,A131,A160} & 11 (5.9\%) \\
\subrowsep
 & Change-Aware Asset Reuse & Change-aware proof reuse (7); requirement-version comparison (2). & \cite{A003,A022,A049,A159,A178} & 9 (4.9\%) \\
\subrowsep
 & Confidential Cross-Party Verification & Coordinated cross-organizational compliance (5); proof cost-privacy optimization (1); multiparty split-secret verification (1). & \cite{A111,A117,A157,A165,A182} & 7 (3.8\%) \\
\subrowsep
 & Qualified Assurance Reliability & Multi-model judgment aggregation (3); multi-agent assessment reconciliation (1); verifier threshold voting (1). & \cite{A014,A076,A125,A126,A146} & 5 (2.7\%) \\
\bottomrule
\end{tabularx}
\end{table}

\subsubsection{Symbolic Modeling}
Symbolic modeling (145 studies; 78.4\%) makes legal obligations and system designs explicit for formal checking before deployment. Because regulations are written in natural language, these approaches first build a formal baseline, encoding legal obligations in DDL, FCL, LTL, Alloy, JsonLogic, or Rego~\cite{A003,A009,A031,A092}. To reduce manual effort, many studies extract actors and obligations from legal text with \emph{NLP}~\cite{A001,A006,A052} or structure recurring concepts into \emph{accountability and conceptual models}~\cite{A007,A018,A022,A090}.

Once a baseline exists, two checking paradigms emerge. \emph{Semantic rule inference} reasons over logical axioms and facts (via Description Logic, OWL2, Prolog, or SHACL) to check whether policies satisfy legal obligations~\cite{A002,A061,A077,A138}. \emph{Model-based verification} instead inspects system models directly, such as BPMN workflows, Petri nets, UML/SPEM processes, and safety metamodels, to catch structural flaws or forbidden paths~\cite{A004,A017,A034,A042}. Finally, \emph{model-driven transformations} translate these models and rules automatically into solver inputs or enforcement policies~\cite{A012,A016,A022,A026}.

\subsubsection{Analytical Assessment}
Analytical assessment (92 studies; 49.7\%) handles natural-language artifacts such as contracts, privacy policies, and checklists where full formal modeling is impractical. These approaches measure how closely an artifact meets regulatory criteria, pinpoint missing clauses, and guide human review.

Two main families dominate and differ in labeled-data needs and flexibility. Diagnostic comparison methods use \emph{similarity-based scoring} to match sentences against regulatory templates or apply \emph{schema-based questionnaires and checklists}~\cite{A004,A005,A006,A010,A149}. They are transparent and easy to audit, but struggle with unexpected wording. The second family therefore uses machine learning and LLMs to interpret complex legal text and classify compliance automatically. For example, \emph{supervised classifiers} trained on labeled datasets check data-processing agreements, privacy policies, or terms of service for missing or unfair clauses, and \emph{LLMs} generalize more easily to new regulations and software requirements documents via prompting and retrieval~\cite{A001,A009,A014,A029,A118,A131}. Because standalone models can hallucinate or hide their reasoning, recent systems pair them with explicit rules in \emph{hybrid pipelines}~\cite{A003,A010,A059,A131} and add \emph{grounded explainable AI} linking verdicts to exact regulatory clauses~\cite{A009,A014,A107,A110}.

\subsubsection{Behavioral Verification}
Behavioral verification (105 studies; 56.8\%) shifts attention from static models and policies to actual code and running software. Because implementations often drift from their initial design, these approaches check how software behaves in practice and, in advanced setups, enforce compliance directly.

The main approaches differ in how actively they interact with the running system. Passive checks audit execution evidence without altering software: \emph{process mining} inspects recorded event logs~\cite{A002,A020,A050}, and \emph{runtime monitors} watch live streams for violations as they happen~\cite{A028,A033,A036,A141}. Closer to the code, \emph{program analysis} and \emph{policy-to-code mapping} inspect binaries, API calls, and network traffic to expose undisclosed data practices or forbidden dependencies~\cite{A004,A005,A019,A023,A041,A059,A094}. Going beyond observation, \emph{compliance test generation} probes controls using rule-derived test suites~\cite{A004,A112,A155,A181}, and \emph{constructive enforcement} corrects violations automatically by repairing models, blocking unauthorized actions, or patching infrastructure code~\cite{A012,A036,A080,A131,A147}.

\subsubsection{Operational Assurance}
Operational assurance (65 studies; 35.1\%) does not add a new checking method. Instead, it supplies engineering mechanisms that make symbolic, analytical, and behavioral verification practical across regulatory amendments, software updates, audit scrutiny, confidentiality limits, and uncertain verdicts.

Several complementary techniques address these hurdles. \emph{Verification reduction} keeps large checks fast enough to run at scale, for example by shrinking large process graphs before model checking, filtering out irrelevant contract clauses upfront, or running independent checks in parallel~\cite{A006,A011,A042,A061}. To make compliance checking continuous, \emph{CI/CD and workflow integration} tools run checks automatically inside build pipelines and enterprise workflows~\cite{A022,A089,A120,A131,A181}. When regulations are amended or software is updated, \emph{version comparison} and \emph{proof reuse} identify modified parts so only affected rules are re-checked~\cite{A003,A022,A049,A159,A178}. Across organizations where partners cannot share proprietary code or personal data, \emph{cryptographic ledgers} keep tamper-evident audit logs~\cite{A007,A040,A111,A141}, and \emph{privacy-preserving protocols} prove adherence without exposing sensitive internals~\cite{A111,A117,A157,A165,A182}. Finally, because a single classifier, LLM, or verifier can make mistakes, \emph{multi-model reliability mechanisms} run multiple models or agents in parallel and combine their outputs (for example, through majority voting or cross-checking) before issuing a final verdict~\cite{A014,A076,A125,A126,A146}.

\subsection{Representative Compliance-Automation Tools (RQ3.1)}
\label{sec:tools}

To illustrate how real tools combine these mechanisms, in Table~\ref{tab:tools-comparison} we compare twelve tools (T1--T12; 2008--2026) spanning all four dimensions, where each checkmark marks a mechanism implemented directly by that tool. Very few stay within one dimension. Most start from one core checking approach and add mechanisms from other dimensions to handle scale, live execution, or daily workflows. Formal-model tools (T1, T2, T6, T7, T9) show this clearly: some stay at design time, using logical inference for GDPR consent (T6) or simplifying large business-process graphs before model checking so analysis finishes quickly (T1). Others reach later lifecycle stages, pairing deontic logic with event-log analysis and runtime monitoring (T2) or linking formal checks to accountability models, refinement, and CI/CD pipelines for aerospace certification (T7, T9).

Natural-language tools (T3--T5) skip upfront formal modeling and instead trade off machine learning against structured text analysis. Some rely solely on supervised classifiers to flag unfair contract clauses (T3). Others avoid black-box classification by pairing text extraction with similarity scoring and pre-filtering (T4), or by extracting formal models for downstream checking (T5). Finally, recent tools move beyond static documents toward running code, live enforcement, and automatic repair (T8, T10--T12): IoT privacy checkers combine policy and program analysis to expose hidden data flows (T8), runtime systems pair live monitoring and enforcement with tamper-evident logs (T11) or low-code workflows (T10), and LLM-based tools combine grounded Policy-as-Code checks with automated fixes (T12).

\begin{table}[t]
\centering
\caption{Comparison of Twelve Representative Compliance-Automation Tools Across the Mechanism Taxonomy (RQ3.1)}
\label{tab:tools-comparison}
\setlength{\tabcolsep}{2pt}
\setlength{\aboverulesep}{0pt}
\setlength{\belowrulesep}{0pt}
\renewcommand{\arraystretch}{1.12}
\resizebox{\textwidth}{!}{
\begin{tabular}{@{}l!{\color{black!25}\vrule}l!{\color{black!60}\vrule}c!{\color{black!22}\vrule}c!{\color{black!22}\vrule}c!{\color{black!22}\vrule}c!{\color{black!22}\vrule}c!{\color{black!22}\vrule}c!{\color{black!60}\vrule}c!{\color{black!22}\vrule}c!{\color{black!22}\vrule}c!{\color{black!22}\vrule}c!{\color{black!22}\vrule}c!{\color{black!60}\vrule}c!{\color{black!22}\vrule}c!{\color{black!22}\vrule}c!{\color{black!22}\vrule}c!{\color{black!22}\vrule}c!{\color{black!60}\vrule}c!{\color{black!22}\vrule}c!{\color{black!22}\vrule}c!{\color{black!22}\vrule}c@{}}
\toprule
\multirow{2}{*}{\textbf{ID}} & \multirow{2}{*}{\textbf{Tool / System (Ref.)}} & \multicolumn{6}{c!{\color{black!60}\vrule}}{\textbf{Symbolic Modeling}} & \multicolumn{5}{c!{\color{black!60}\vrule}}{\textbf{Analytical Assessment}} & \multicolumn{5}{c!{\color{black!60}\vrule}}{\textbf{Behavioral Verification}} & \multicolumn{4}{c}{\textbf{Operational Assurance}} \\
\arrayrulecolor{black!45}\cline{3-22}\arrayrulecolor{black}
 & & \makecell{Formal\\Rule} & \makecell{Semant.\\Infer.} & \makecell{Model\\Verif.} & \makecell{Artifact\\Gen.} & \makecell{Text\\Extr.} & \makecell{Acct.\\Model} & \makecell{Sim.\\Score} & \makecell{ML\\Classif.} & \makecell{Hybrid\\AI} & \makecell{LLM\\Assist} & \makecell{Expl.\\AI} & \makecell{Proc.\\Mining} & \makecell{Trace\\Mon.} & \makecell{Enforce\\Repair} & \makecell{Prog.\\Anal.} & \makecell{Policy\\Code} & \makecell{Verif.\\Reduct.} & \makecell{Ledger\\Audit} & \makecell{CI/CD\\Checks} & \makecell{Dataflow\\Comp.} \\
\midrule
T1 & BPMN-Q \cite{A042} & \cmark & & \cmark & & & & & & & & & & & & & & \cmark & & & \\
\arrayrulecolor{black!22}\hline\arrayrulecolor{black}
T2 & Regorous \cite{A092} & \cmark & \cmark & \cmark & & & & & & & & & \cmark & \cmark & & & & & & & \\
\arrayrulecolor{black!22}\hline\arrayrulecolor{black}
T3 & CLAUDETTE \cite{A029} & & & & & & & & \cmark & & & & & & & & & & & & \\
\arrayrulecolor{black!22}\hline\arrayrulecolor{black}
T4 & DERECHA \cite{A006} & & & & & \cmark & & \cmark & & & & & & & & & & \cmark & & & \\
\arrayrulecolor{black!22}\hline\arrayrulecolor{black}
T5 & GaiusT \cite{A052} & & & & \cmark & \cmark & & & & & & & & & & & & & & & \\
\arrayrulecolor{black!22}\hline\arrayrulecolor{black}
T6 & SPECIAL \cite{A061,A077} & \cmark & \cmark & & & & & & & & & & & & & & & & & & \\
\arrayrulecolor{black!22}\hline\arrayrulecolor{black}
T7 & ACCEPT \cite{A034} & \cmark & & \cmark & & & & & & & & & & & \cmark & & & & & & \\
\arrayrulecolor{black!22}\hline\arrayrulecolor{black}
T8 & IoTPrivComp \cite{A059} & & & & & \cmark & & & \cmark & \cmark & & & & & & \cmark & \cmark & & & & \\
\arrayrulecolor{black!22}\hline\arrayrulecolor{black}
T9 & RITE / RACK \cite{A022,A122} & \cmark & \cmark & & \cmark & & \cmark & \cmark & & & & & & & & & & & & \cmark & \\
\arrayrulecolor{black!22}\hline\arrayrulecolor{black}
T10 & STATUS \cite{A089} & & & & & & & & & & & & & & & & & & & & \cmark \\
\arrayrulecolor{black!22}\hline\arrayrulecolor{black}
T11 & FLARE \cite{A141} & & & & & & & & & & & & & \cmark & \cmark & & & & \cmark & & \\
\arrayrulecolor{black!22}\hline\arrayrulecolor{black}
T12 & ARPaCCino \cite{A131} & & & & \cmark & & & & & \cmark & \cmark & \cmark & & & \cmark & & & & & & \\
\bottomrule
\end{tabular}
}
\end{table}

\subsection{Adoption Practices (RQ3.2)}
\label{sec:practices}

Effective adoption of compliance automation depends on pairing automated verification with sound socio-technical governance. Across 120 studies (64.9\%), we identified 38 best practices and 5 bad practices. In Table~\ref{tab:adoption-practices}, we highlight the ten most common best practices ($n \ge 13$) and all five bad practices (the complete list of 38 best practices and their descriptions is provided in Electronic Appendix~D).

The leading best practices focus less on algorithms and more on human governance: keeping reviewers in control of final verdicts, involving legal experts early, tuning thresholds to error consequences, and maintaining shared modeling and labeling rules. The five bad practices warn against keeping rules, policies, and code synchronized manually and against shortcuts such as basing formal checks on unvalidated internal software signals or modifying regulated workflows without re-checking compliance rules. Even sound practices depend on the task: paraphrasing legal text to expand training datasets can distort obligations in contract checking~\cite{A001}, yet meaning-preserving rephrasing can help expand queries for regulatory retrieval~\cite{A179}.

\begin{table}[t]
\centering
\caption{Adoption Practices in Compliance Automation (RQ3.2; Complete List of All 38 Best Practices in Electronic Appendix~D): Leading Best Practices ($n \ge 13$; Top 10 of 38, Top) and All Five Bad Practices (Bottom)}
\label{tab:adoption-practices}
\scriptsize
\setlength{\tabcolsep}{3.5pt}
\begin{tabularx}{\textwidth}{@{}L{3.0cm} Y L{2.85cm} C{0.6cm}@{}}
\toprule
\textbf{Practice} & \textbf{Guidance / Failure Pattern} & \textbf{Articles Referenced} & \textbf{Total} \\
\midrule
Retain Human Oversight & Support rather than replace human analysts for verdict adjudication. & \cite{A001,A006,A014,A049,A093,A098} (rep.) & 38 \\
\rowsep
Involve Legal Experts & Engage legal specialists to interpret regulations and validate formal rules. & \cite{A001,A002,A006,A034,A052,A061} (rep.) & 34 \\
\rowsep
Calibrate Application Priorities & Tune thresholds and precision/recall trade-offs to error consequences. & \cite{A001,A006,A049,A082,A118,A141} (rep.) & 26 \\
\rowsep
Reuse Established Resources & Ground vocabularies in upper ontologies and standards taxonomies. & \cite{A002,A005,A007,A022,A061,A100} (rep.) & 23 \\
\rowsep
Review Compliance Mappings & Have independent reviewers adjudicate annotations and semantic mappings. & \cite{A001,A006,A014,A034,A100,A131} (rep.) & 23 \\
\rowsep
Establish Annotation Guidelines & Define explicit modeling and labeling conventions for rule/corpus creation. & \cite{A001,A004,A006,A013,A055,A108} (rep.) & 19 \\
\rowsep
Preserve Interdependent Rules & Link and jointly validate interdependent clauses without flattening semantics. & \cite{A003,A016,A031,A042,A061,A182} (rep.) & 18 \\
\rowsep
Corroborate Complementary Checks & Pair partial automated signals with independent checks or evidence. & \cite{A002,A004,A049,A093,A131,A141} (rep.) & 15 \\
\rowsep
Preserve Interpretive Context & Segment text into context-preserving passages rather than arbitrary splits. & \cite{A010,A014,A021,A078,A149,A179} (rep.) & 13 \\
\rowsep
Provide Interpretable Models & Present formal models via natural-language glosses or configurable views. & \cite{A002,A013,A034,A090,A100,A139} (rep.) & 13 \\
\midrule[\heavyrulewidth]
Manual Compliance Synchronization & Manually syncing rules, policies, and code without consistency assurance. & \cite{A004,A026,A064,A119,A141,A151} (rep.) & 9 \\
\rowsep
Semantic Text Augmentation Distortion & Augmenting legal text datasets in ways that corrupt modal obligations or terms. & \cite{A001} & 1 \\
\rowsep
Tacit Consent Reliance & Treating passive app usage as valid affirmative consent for data transfers. & \cite{A023} & 1 \\
\rowsep
Unvalidated Internal Signals & Specifying formal checks over unvalidated internal signals causing vacuity. & \cite{A049} & 1 \\
\rowsep
Unconstrained Process Tailoring & Omitting regulated process activities without checking compliance rules. & \cite{A154} & 1 \\
\bottomrule
\end{tabularx}
\end{table}

\subsection{Evaluation of Proposed Mechanisms (RQ3.3)}
\label{sec:evaluation}

Understanding how researchers evaluate proposed mechanisms shows what claims the literature supports and how much confidence practitioners can place in reported results. Across 167 studies (90.3\%), authors validate their proposals through eight approaches grouped into \emph{Empirical Evaluation} and \emph{Qualitative Reproducibility Evaluation}, varying widely in rigor from illustrative examples to formal soundness proofs and independent benchmark tests.

Within \emph{Empirical Evaluation}, studies most often show feasibility through \emph{Case-Study Application} (145 studies; 78.4\%) on contracts, avionics software, or synthetic benchmarks~\cite{A003,A004,A006}, though case studies do not equal production deployment. Stronger studies add \emph{Comparative Benchmarking} against baselines or manual reviews (76; 41.1\%)~\cite{A001,A006,A007,A131}, \emph{Analytical Quality Testing} via precision, recall, F1/F2, and inter-rater agreement (71; 38.4\%)~\cite{A001,A006,A029,A106}, and \emph{Scalability Evaluation} measuring latency, proof overhead, and throughput (68; 36.8\%)~\cite{A011,A012,A042,A107,A111,A141}. Because scores alone do not establish legal trust or reproducibility, authors also apply four forms of \emph{Qualitative Reproducibility Evaluation}. \emph{Semantic-Preservation Validation} verifies that formal translations preserve legal meaning (42; 22.7\%)~\cite{A028,A036,A061,A092}, and \emph{Expressiveness Assessment} tests notation coverage, such as CSM-ROPA modeling 98\% of terms across nine of ten ROPA templates (34; 18.4\%)~\cite{A007,A033,A050,A090}. On the human side, \emph{Human-Centered Usability} assesses clarity and workload reduction, such as raising recall from 82.4\% to 93.9\% by reviewing 6\% of statements (41; 22.2\%)~\cite{A006,A014,A020,A034}, and \emph{Public Replication Packages} share code, prompts, or datasets (37; 20.0\%)~\cite{A001,A003,A009,A014}.

\subsection{Preconditions, Limitations, and Maturity Evidence (RQ3.4--RQ3.6)}
\label{sec:preconditions}
\label{sec:limitations}
\label{sec:maturity}

To support realistic mechanism selection, in Table~\ref{tab:applicability-summary} we list all 13 \emph{Preconditions} (RQ3.4; 153 studies), all 12 \emph{Limitations} (RQ3.5; 179 studies), and all 5 non-exclusive \emph{Maturity Indicators} (RQ3.6; 161 studies). The complete lists and their descriptions are provided in Electronic Appendix~D.

\begin{table}[t]
\centering
\caption{Complete Inventory of Applicability Preconditions (RQ3.4; 13 Categories Across 153 Studies, Top), Operational Limitations (RQ3.5; 12 Categories Across 179 Studies, Middle), and Non-Exclusive Maturity Indicators (RQ3.6; 5 Indicators Across 161 Studies, Bottom; $N = 185$; Full Citations in Electronic Appendix~D)}
\label{tab:applicability-summary}
\scriptsize
\setlength{\tabcolsep}{3.5pt}
\begin{tabularx}{\textwidth}{@{}L{3.4cm} Y C{1.25cm}@{}}
\toprule
\textbf{Category} & \textbf{Core Boundary, Failure Condition, or Maturity Scope} & \textbf{Total (\%)} \\
\midrule
Prepared Input Evidence & Accessible artifacts/observations with required format, preprocessing, or observability~\cite{A006,A022,A092}. & 75 (40.5\%) \\
Grounded Compliance Specifications & Formalized rules, ontologies, or validated mappings linking norms to behavior~\cite{A006,A061,A103}. & 56 (30.3\%) \\
Domain Transfer Readiness & Compatible domain structure and legal/feature adaptation resources~\cite{A004,A010,A034}. & 36 (19.5\%) \\
Admissible Formal Inputs & Models/rules satisfying consistency, logic-fragment, or execution-bound restrictions~\cite{A011,A077,A092}. & 33 (17.8\%) \\
Faithful System Models & Process or system models faithfully capturing required semantics~\cite{A016,A042,A049}. & 30 (16.2\%) \\
Labeled Training Datasets & Annotated datasets or ground-truth benchmarks for supervised learning~\cite{A001,A009,A118}. & 28 (15.1\%) \\
Distributed Exchange Protocols & Interoperable credentials, registration, and protocols across distributed actors~\cite{A007,A040,A172}. & 10 (5.4\%) \\
Institutional Lifecycle Integration & Embedding checks into lifecycle stages, multi-stream workflows, or governance~\cite{A016,A022,A184}. & 9 (4.9\%) \\
Specialized High-Assurance (5 codes) & Statistical assumptions~\cite{A175}; automation infrastructure~\cite{A181}; commitment binding~\cite{A182}; log-key custody~\cite{A141}; tool qualification~\cite{A049}. & 1 (0.5\%) ea. \\
\midrule[\heavyrulewidth]
Restricted Analytical Coverage & Covers only selected regulations, clauses, artifact types, or domains~\cite{A001,A006,A122}. & 131 (70.8\%) \\
Residual Human Burden & Leaves interpretation, formalization, review, or remediation to experts~\cite{A001,A034,A095}. & 92 (49.7\%) \\
Assurance Reliability Boundaries & Findings may be inaccurate, opaque, probabilistic, or non-certifiable~\cite{A001,A059,A131}. & 90 (48.6\%) \\
Formal Representation Gaps & Lacks expressive constructs or loses semantics during formal translation~\cite{A011,A042,A077}. & 87 (47.0\%) \\
Input-Understanding Failures & Constrained by missing logs, unseen vocabulary, or misparsed legal text~\cite{A006,A059,A161}. & 69 (37.3\%) \\
Limited Comparative Validation & Preliminary, synthetic, or narrow evaluations constrain generalizability~\cite{A002,A034,A111}. & 64 (34.6\%) \\
Computational Latency Limits & State-space explosion, LLM/model latency, memory, or ledger confirmation delays~\cite{A043,A077,A141}. & 55 (29.7\%) \\
Lifecycle Adaptation Discontinuities & Gaps bridging static models to runtime or maintaining validity across updates~\cite{A003,A007,A149}. & 43 (23.2\%) \\
Limited Domain Transfer & Context-bound training sets, vocabularies, or rules fail in new domains~\cite{A009,A034,A106}. & 39 (21.1\%) \\
Infrastructure Constraints & Tied to specific frameworks, checkers, or backends (e.g., ledger immutability)~\cite{A007,A141,A181}. & 37 (20.0\%) \\
External Model Version Drift & External LLM/API updates alter compliance verdicts, impairing repeatability~\cite{A098,A153}. & 2 (1.1\%) \\
Crash Audit-State Loss & System crashes drop unpersisted events and reset runtime monitor state~\cite{A141}. & 1 (0.5\%) \\
\midrule[\heavyrulewidth]
Research Prototype & Working prototype, research tool, IDE plugin, or tool integration~\cite{A001,A006,A131}. & 123 (66.5\%) \\
Scope-Limited Realization & Explicit unfinished features, unvalidated extensions, or bounded scope~\cite{A002,A061,A181}. & 94 (50.8\%) \\
Experimental Test-Set Validation & Evaluation over controlled experiments, benchmarks, or independent test sets~\cite{A001,A059,A106}. & 82 (44.3\%) \\
Industrial Case-Study Validation & Evaluation in a real industrial or organizational setting (distinct from production)~\cite{A013,A049,A061}. & 24 (13.0\%) \\
Claimed Operational Viability & Authors explicitly assert operational readiness at their reported scope~\cite{A006,A141,A179}. & 11 (5.9\%) \\
\bottomrule
\end{tabularx}
\end{table}

\subsubsection{Applicability Preconditions}
Preconditions specify what must be in place before a mechanism can run reliably. The two most frequent requirements reflect both sides of compliance checking: \emph{Prepared Input Evidence} assumes logs, source code, or preprocessed documents are available in the expected format, and \emph{Grounded Compliance Specifications} assumes regulations are formalized or mapped to validated ontologies. In SPECIAL, for example, automated GDPR checking requires accurate process models and formalized consent rules~\cite{A061}, and OWL2 reasoning guarantees completeness only within restricted logic fragments~\cite{A077}. Beyond these shared foundations, preconditions diverge sharply by paradigm. Formal and model-based tools depend on consistent rule sets and faithful system models~\cite{A016,A042,A049}, machine-learning approaches depend on labeled training datasets and domain adaptation when moving across regulations~\cite{A001,A009,A118}, and multi-party or continuous setups require interoperable protocols and integration into existing engineering workflows~\cite{A007,A022,A172}.

\subsubsection{Operational Limitations}
Even when preconditions are met, current mechanisms remain limited in scope and reliability. Nearly three-quarters of studies report \emph{Restricted Analytical Coverage} because prototypes usually target selected standards (such as DO-178C and ARP4754A in RITE~\cite{A122}) or a small subset of legal articles. Roughly half also report \emph{Residual Human Burden}, \emph{Assurance Reliability Boundaries}, and \emph{Formal Representation Gaps}, for instance when NLP checkers break on non-standard contract wording~\cite{A006} or formal translations omit workflow constructs such as OR-joins~\cite{A042}. Beyond scalability, domain-transfer, and tooling constraints, two recent operational failure modes stand out: \emph{External Model Version Drift}, where updates to hosted LLM APIs alter compliance verdicts over time~\cite{A098,A153}, and \emph{Crash Audit-State Loss}, where system crashes wipe unpersisted runtime monitor state~\cite{A141}.

\subsubsection{Maturity Evidence}
Because a single study can build a prototype, run benchmark experiments, and report unfinished features at the same time, RQ3.6 maturity indicators can overlap. Taken together, they expose a wide gap between academic prototypes and industrial use: \emph{Research Prototypes} (66.5\%), \emph{Scope-Limited Realizations} (50.8\%), and \emph{Experimental Test-Set Validation} (44.3\%) far outnumber \emph{Industrial Case-Study Validation} (13.0\%) and \emph{Claimed Operational Viability} (5.9\%). Moreover, even those last two indicators do not by themselves prove sustained operation in production.

\subsection{Mechanism Inputs, Outputs, and Compliance Evidence (RQ3.7)}
\label{sec:evidence-io}

\begin{table}[t]
\centering
\caption{Direct Links Between Top Mechanism Families and Their Preconditions, Limitations, Inputs, Outputs, Maturity, and Evaluations (1,823 Verified Links Across 175 Papers; Counts Indicate Distinct Linked Papers)}
\label{tab:mechanism-matrix}
\scriptsize
\setlength{\tabcolsep}{3pt}
\begin{tabularx}{\textwidth}{@{}L{2.05cm} C{0.75cm} Y Y Y L{2.05cm}@{}}
\toprule
\textbf{Mechanism Family} & \textbf{Linked Papers} & \textbf{Top Linked Preconditions} & \textbf{Top Linked Limitations} & \textbf{Top Inputs $\rightarrow$ Outputs} & \textbf{Top Maturity / Eval.} \\
\midrule
Formal Rule Specification & 60 & Grounded specs (14); admissible inputs (13); prepared evidence (12) & Restricted coverage (26); human burden (15); formal gaps (15) & Policy specs (19), models (18) $\rightarrow$ verdicts (12), rules (9) & Scope-limited (20), prototype (17); case app. (28) \\
\rowsep
Semantic Rule Inference & 53 & Prepared evidence (17); grounded specs (14); admissible inputs (12) & Formal gaps (23); restricted coverage (22); human burden (15) & Policy specs (16), schemas (15) $\rightarrow$ verdicts (26), states (12) & Prototype (29), exp. val. (16); case app. (35) \\
\rowsep
Model-Based Verification & 38 & Faithful models (16); admissible inputs (10); prepared evidence (6) & Restricted coverage (22); human burden (11); formal gaps (9) & System models (21), policy specs (14) $\rightarrow$ verdicts (14), counterex. (7) & Prototype (21), ind. case (9); case app. (27) \\
\rowsep
Model-Driven Artifact Generation & 35 & Prepared evidence (7); transfer readiness (6); faithful models (6) & Restricted coverage (8); human burden (7); formal gaps (5) & System models (14), policy specs (10) $\rightarrow$ interm. rep. (11), rules (11) & Prototype (17), exp. val. (11); case app. (14) \\
\rowsep
Similarity-Based Scoring & 30 & Transfer readiness (8); grounded specs (8); prepared evidence (7) & Assurance bounds (16); restricted coverage (13); input failures (9) & Text docs (11), schemas (4) $\rightarrow$ scores (16), verdicts (12) & Prototype (15), exp. val. (10); quality test (16) \\
\rowsep
LLM Compliance Assistance & 29 & Prepared evidence (6); labeled data (5); transfer readiness (4) & Assurance bounds (12); input failures (9); restricted coverage (9) & Text docs (17), policy specs (7) $\rightarrow$ verdicts (13), reports (6) & Prototype (20), exp. val. (16); quality test (20) \\
\rowsep
Supervised Compliance Classification & 24 & Labeled data (7); prepared evidence (3); transfer readiness (3) & Restricted coverage (13); assurance bounds (11); input failures (10) & Text docs (16), labeled sets (9) $\rightarrow$ annotations (11), verdicts (8) & Prototype (12), exp. val. (12); quality test (19) \\
\rowsep
Hybrid Learned and Rule-Based Analysis & 23 & Prepared evidence (4); labeled data (4); grounded specs (2) & Input failures (9); restricted coverage (9); assurance bounds (7) & Text docs (13), labeled sets (5) $\rightarrow$ reports (8), verdicts (7) & Exp. val. (12), prototype (10); quality test (16) \\
\rowsep
Execution-Trace Monitoring & 15 & Prepared evidence (7); admissible inputs (3); faithful models (2) & Restricted coverage (5); human burden (5); formal gaps (5) & Event traces (10), policy specs (4) $\rightarrow$ alerts (5), verdicts (2) & Prototype (10), exp. val. (4); case app. (8) \\
\rowsep
Cryptographic Ledger Auditing & 12 & Distributed protocols (6); prepared evidence (5); grounded specs (2) & Latency limits (5); infra. constraints (4); restricted coverage (3) & Policy specs (5), schemas (3) $\rightarrow$ verdicts (4), tx records (4) & Prototype (7), scope-limited (6); scalab. (6) \\
\bottomrule
\end{tabularx}
\end{table}

Across 177 studies (95.7\%), we identified 16 input formats, 18 output types, and 5 forms of compliance evidence (the complete list and descriptions are provided in Electronic Appendix~D). Most mechanisms take two kinds of inputs: regulatory sources such as \emph{policy specifications} (36.8\%) and \emph{textual documents} (35.1\%), and system representations such as \emph{process models} (29.7\%), \emph{case schemas} (23.2\%), and \emph{event traces} (21.6\%). In return, tools rarely stop at a pass or fail flag. Alongside \emph{compliance verdicts} (56.2\%), they commonly produce \emph{audit reports} (27.6\%), \emph{compliance scores} (25.4\%), \emph{intermediate representations}, \emph{runtime alerts}, and \emph{diagnostic counterexamples} to help reviewers fix violations. Where studies explicitly label compliance evidence for external review, they point to \emph{legal structural metadata}, \emph{execution descriptions}, \emph{compliance justifications}, \emph{verification models}, and \emph{process work products}.

To tie together our RQ3 findings, in Table~\ref{tab:mechanism-matrix} we summarize the direct links stated in each study for the ten largest mechanism families (1,823 verified links across 175 papers). Stepping back, no single verification paradigm dominates, and each trades upfront effort against assurance strength. Formal and model-based tools provide deterministic verdicts and diagnostic counterexamples, yet depend on accurate models and validated rules and cover narrow regulatory slices. Machine-learning and LLM approaches lower that formalization barrier on natural-language documents, yet face parsing errors and uncertain reliability requiring labeled datasets, hybrid rules, and human review. Runtime and cryptographic mechanisms extend verification to live operations and multi-party audits, yet add protocol, latency, and integration overhead. Together, these trade-offs explain why practical compliance automation combines complementary mechanisms with human governance instead of expecting one technique to cover everything.

\section{Current State of Automated Compliance Verification (RQ4)}
\label{sec:rq4}

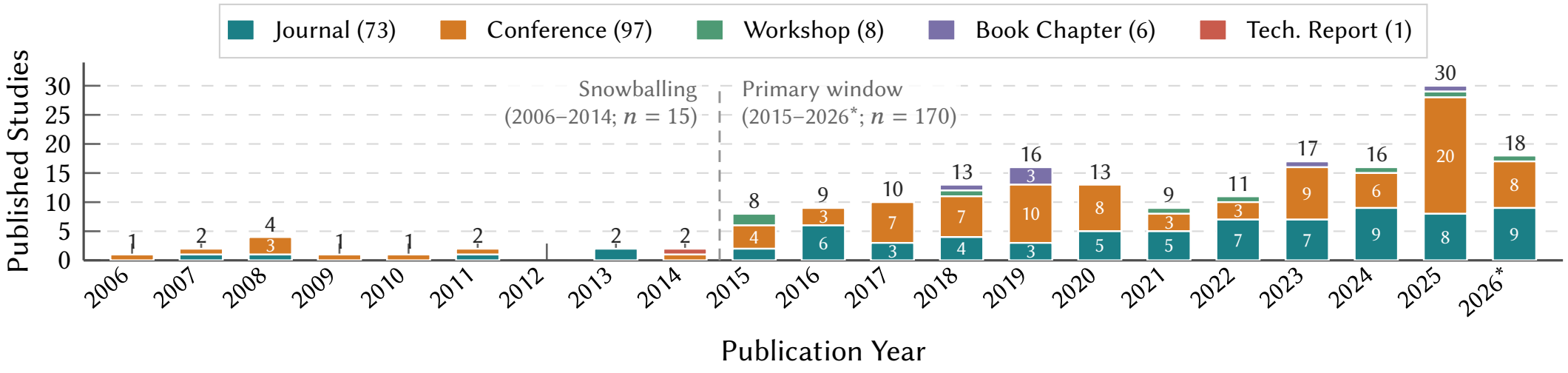
\begin{figure}[t]
\centering
\def\plotseglabel#1/#2/#3\relax{%
    \node[font=\sffamily\fontsize{5.2}{5.8}\selectfont, text=white, inner sep=0pt] at (axis cs:#1,#2) {#3};%
}
\def\plottotlabel#1/#2\relax{%
    \node[font=\sffamily\fontsize{6.2}{6.8}\selectfont, text=black!85, anchor=south, inner sep=1.2pt] at (axis cs:#1,#2) {#2};%
}
\def\drawfigninelabels{%
    \pgfplotsinvokeforeach{%
        2016/3/6, 2017/1.5/3, 2018/2/4, 2019/1.5/3, 2020/2.5/5, 2021/2.5/5, 2022/3.5/7, 2023/3.5/7, 2024/4.5/9, 2025/4/8, 2026/4.5/9,%
        2008/2.5/3, 2015/4/4, 2016/7.5/3, 2017/6.5/7, 2018/7.5/7, 2019/8/10, 2020/9/8, 2021/6.5/3, 2022/8.5/3, 2023/11.5/9, 2024/12/6, 2025/18/20, 2026/13/8,%
        2019/14.5/3%
    }{\plotseglabel##1\relax}%
    \pgfplotsinvokeforeach{%
        2006/1, 2007/2, 2008/4, 2009/1, 2010/1, 2011/2, 2013/2, 2014/2,%
        2015/8, 2016/9, 2017/10, 2018/13, 2019/16, 2020/13, 2021/9, 2022/11, 2023/17, 2024/16, 2025/30, 2026/18%
    }{\plottotlabel##1\relax}%
}
\begin{tikzpicture}
\begin{axis}[
    ybar stacked,
    after end axis/.code={\drawfigninelabels},
    width=0.98\textwidth,
    height=3.35cm,
    bar width=11pt,
    axis lines*=left,
    axis line style={black!70, line width=0.6pt},
    tick style={black!60, line width=0.5pt},
    ymajorgrids=true,
    grid style={dashed, black!15, line width=0.4pt},
    ymin=0, ymax=34,
    ytick={0,5,10,15,20,25,30},
    xmin=2005.3, xmax=2026.7,
    xtick={2006,2007,2008,2009,2010,2011,2012,2013,2014,2015,2016,2017,2018,2019,2020,2021,2022,2023,2024,2025,2026},
    xticklabels={2006,2007,2008,2009,2010,2011,2012,2013,2014,2015,2016,2017,2018,2019,2020,2021,2022,2023,2024,2025,2026*},
    xticklabel style={font=\sffamily\fontsize{6.8}{7.5}\selectfont, rotate=40, anchor=east, yshift=-1pt},
    yticklabel style={font=\sffamily\fontsize{7}{8}\selectfont},
    ylabel={Published Studies},
    xlabel={Publication Year},
    label style={font=\sffamily\fontsize{7.8}{9}\selectfont},
    xlabel style={yshift=2pt},
    ylabel style={yshift=-2pt},
    legend style={
        at={(0.5,1.02)},
        anchor=south,
        legend columns=5,
        draw=black!18,
        fill=white,
        font=\sffamily\fontsize{6.5}{7.2}\selectfont,
        column sep=3pt,
        inner sep=1.8pt,
        /tikz/every even column/.append style={column sep=9pt},
    },
    legend cell align=left,
    legend image code/.code={\draw[#1, draw=white, line width=0.3pt] (0cm,-0.08cm) rectangle (0.24cm,0.10cm);},
    every axis plot/.append style={draw=white, line width=0.45pt},
]
\draw[densely dashed, black!42, line width=0.55pt] (axis cs:2014.5,0) -- (axis cs:2014.5,30);
\node[font=\sffamily\fontsize{6.0}{6.9}\selectfont, text=black!60, anchor=east, align=right, fill=white, fill opacity=0.85, text opacity=1, inner sep=1pt]
    at (axis cs:2014.25,26.8) {Snowballing\\(2006--2014; $n=15$)};
\node[font=\sffamily\fontsize{6.0}{6.9}\selectfont, text=black!60, anchor=west, align=left, fill=white, fill opacity=0.85, text opacity=1, inner sep=1pt]
    at (axis cs:2014.75,26.8) {Primary window\\(2015--2026*; $n=170$)};

\addplot[fill=statTeal] coordinates {
    (2006,0)(2007,1)(2008,1)(2009,0)(2010,0)(2011,1)(2012,0)(2013,2)(2014,0)
    (2015,2)(2016,6)(2017,3)(2018,4)(2019,3)(2020,5)(2021,5)(2022,7)(2023,7)(2024,9)(2025,8)(2026,9)
};
\addlegendentry{Journal (73)}

\addplot[fill=statAmber] coordinates {
    (2006,1)(2007,1)(2008,3)(2009,1)(2010,1)(2011,1)(2012,0)(2013,0)(2014,1)
    (2015,4)(2016,3)(2017,7)(2018,7)(2019,10)(2020,8)(2021,3)(2022,3)(2023,9)(2024,6)(2025,20)(2026,8)
};
\addlegendentry{Conference (97)}

\addplot[fill=statSage] coordinates {
    (2006,0)(2007,0)(2008,0)(2009,0)(2010,0)(2011,0)(2012,0)(2013,0)(2014,0)
    (2015,2)(2016,0)(2017,0)(2018,1)(2019,0)(2020,0)(2021,1)(2022,1)(2023,0)(2024,1)(2025,1)(2026,1)
};
\addlegendentry{Workshop (8)}

\addplot[fill=statLavender] coordinates {
    (2006,0)(2007,0)(2008,0)(2009,0)(2010,0)(2011,0)(2012,0)(2013,0)(2014,0)
    (2015,0)(2016,0)(2017,0)(2018,1)(2019,3)(2020,0)(2021,0)(2022,0)(2023,1)(2024,0)(2025,1)(2026,0)
};
\addlegendentry{Book Chapter (6)}

\addplot[fill=statCoral] coordinates {
    (2006,0)(2007,0)(2008,0)(2009,0)(2010,0)(2011,0)(2012,0)(2013,0)(2014,1)
    (2015,0)(2016,0)(2017,0)(2018,0)(2019,0)(2020,0)(2021,0)(2022,0)(2023,0)(2024,0)(2025,0)(2026,0)
};
\addlegendentry{Tech.\ Report (1)}
\end{axis}
\end{tikzpicture}
\caption{Distribution of Primary Studies by Publication Year and Venue Type (RQ4.1; *through June 2026).}
\label{fig:yearly-venues}
\end{figure}

In this section we examine research types (Section~\ref{sec:rq4-research-type}), publication volume and venues (Section~\ref{sec:rq4-yearly}), and publishers, contributors, domains, and paradigm shifts (Section~\ref{sec:rq4-trends}).

\subsection{Research Types (RQ4.1)}
\label{sec:rq4-research-type}

To assess empirical maturity, we classified every study into a research type adapted from Wieringa et al.~\cite{wieringa2006requirements} using its coded maturity and evaluation evidence. Overall, the corpus leans toward laboratory testing and early prototypes instead of industrial studies. \emph{Validation Research}, testing implemented mechanisms in controlled experiments or independent benchmarks without industrial deployment, leads at 75 studies (40.5\%). \emph{Solution Proposals} (prototypes on illustrative scenarios) and \emph{Conceptual or Analytical Evaluations} (formal models without prototypes) each make up 36 studies (19.5\%). By contrast, \emph{Evaluation Research} conducted in real industrial settings accounts for only 23 studies (12.4\%). The remaining 15 studies consist of 13 \emph{Philosophical or Conceptual Proposals} (7.0\%) and two secondary surveys (1.1\%~\cite{A002,A185}).

In Figure~\ref{fig:research-type}, we see a clear shift over the past decade. Following GDPR enforcement in 2018 and the rise of transformer NLP and LLMs after 2022, controlled validation research grew rapidly from 3--6 papers a year (2017--2022) to 10 in 2023, 9 in 2024, 17 in 2025, and 11 in the first half of 2026. Over the entire twenty-year period, however, empirical evidence from industry remained consistently low, never exceeding four studies in any single year.

\subsection{Publication Trends and Venue Types (RQ4.1)}
\label{sec:rq4-yearly}

In Figure~\ref{fig:yearly-venues}, we show the publication timeline of all 185 primary studies from 2006 through June 2026. Fifteen early studies from 2006 to 2014, retrieved through backward snowballing, laid the foundations for deontic business-process compliance, BPMN-Q checking, and DO-333 safety assurance~\cite{A017,A031,A042,A049,A052,A066,A104}. Within our main search window (2015--2026), output grew in two clear waves. First, the GDPR drove steady growth from 8 studies in 2015 to 16 in 2019, followed by a brief slowdown in 2021--2022 (9--11 studies). A sharper second rise then pushed output to 30 studies in 2025 (plus 18 already indexed by June 2026), driven by the EU AI Act and LLM-assisted compliance tools. Looking at venue types, conference papers account for slightly over half of the corpus at 97 studies (52.4\%, peaking at 20 in 2025), and journal articles follow closely at 73 studies (39.5\%, rising steadily to 7--9 per year since 2022). Workshops (8), book chapters (6), and technical reports (1) play a minor role.

\begin{figure}[t]
\centering
\def\plotrtlabel#1/#2\relax{%
    \node[font=\sffamily\fontsize{5.5}{6}\selectfont, text=black!80, anchor=south, inner sep=1pt] at (axis cs:#1,#2) {#2};%
}
\def\plotpublabel#1/#2/#3\relax{%
    \node[font=\sffamily\fontsize{5.6}{6.2}\selectfont, text=black!85, anchor=west, fill=white, fill opacity=0.85, text opacity=1, inner xsep=1.2pt, inner ysep=0.3pt, xshift=1pt] at (axis cs:#1,#2) {#1~(#3\%)};%
}
\begin{minipage}[t]{0.49\textwidth}
\centering
\begin{tikzpicture}
\begin{axis}[
    ybar stacked,
    width=0.97\textwidth,
    height=3.15cm,
    bar width=7.6pt,
    axis lines*=left,
    axis line style={black!70, line width=0.6pt},
    tick style={black!60, line width=0.5pt},
    ymajorgrids=true,
    grid style={dashed, black!15, line width=0.4pt},
    ymin=0, ymax=34,
    ytick={0,5,10,15,20,25,30},
    xmin=-0.65, xmax=12.65,
    xtick={0,1,2,3,4,5,6,7,8,9,10,11,12},
    xticklabels={06--14,2015,2016,2017,2018,2019,2020,2021,2022,2023,2024,2025,2026*},
    xticklabel style={font=\sffamily\fontsize{6.0}{6.6}\selectfont, rotate=45, anchor=east, yshift=-1pt},
    yticklabel style={font=\sffamily\fontsize{6.4}{7.0}\selectfont},
    ylabel={Published Studies},
    xlabel={Publication Period},
    label style={font=\sffamily\fontsize{7.1}{8}\selectfont},
    xlabel style={yshift=2pt},
    ylabel style={yshift=-4pt},
    legend style={
        at={(0.46,1.02)},
        anchor=south,
        legend columns=2,
        draw=black!18,
        fill=white,
        font=\sffamily\fontsize{5.35}{6.0}\selectfont,
        row sep=-0.2pt,
        column sep=2.2pt,
        /tikz/every even column/.append style={column sep=5pt},
        inner sep=1.6pt,
    },
    legend cell align=left,
    legend image code/.code={\draw[#1, draw=white, line width=0.25pt] (0cm,-0.06cm) rectangle (0.18cm,0.08cm);},
    every axis plot/.append style={draw=white, line width=0.4pt},
]
\addplot[fill=statTeal] coordinates {
    (0,4)(1,2)(2,4)(3,1)(4,2)(5,0)(6,4)(7,1)(8,0)(9,0)(10,2)(11,2)(12,1)
};
\addlegendentry{Evaluation Research (23)}

\addplot[fill=statCoral] coordinates {
    (0,2)(1,1)(2,1)(3,3)(4,6)(5,4)(6,3)(7,4)(8,4)(9,10)(10,9)(11,17)(12,11)
};
\addlegendentry{Validation Research (75)}

\addplot[fill=statSage] coordinates {
    (0,5)(1,4)(2,1)(3,2)(4,2)(5,6)(6,3)(7,2)(8,3)(9,2)(10,3)(11,3)(12,0)
};
\addlegendentry{Solution Proposal (36)}

\addplot[fill=statAmber] coordinates {
    (0,4)(1,1)(2,3)(3,3)(4,3)(5,4)(6,3)(7,2)(8,3)(9,3)(10,1)(11,3)(12,3)
};
\addlegendentry{Conceptual / Analytical (36)}

\addplot[fill=statLavender] coordinates {
    (0,0)(1,0)(2,0)(3,1)(4,0)(5,2)(6,0)(7,0)(8,0)(9,2)(10,1)(11,4)(12,3)
};
\addlegendentry{Philosophical / Conceptual (13)}

\addplot[fill=statTaupe] coordinates {
    (0,0)(1,0)(2,0)(3,0)(4,0)(5,0)(6,0)(7,0)(8,1)(9,0)(10,0)(11,1)(12,0)
};
\addlegendentry{Secondary / Survey (2)}

\pgfplotsinvokeforeach{
    0/15,1/8,2/9,3/10,4/13,5/16,6/13,7/9,8/11,9/17,10/16,11/30,12/18%
}{\plotrtlabel#1\relax}
\end{axis}
\end{tikzpicture}
\caption{Research Types of Primary Studies over Publication Periods (RQ4.1; *through June 2026).}
\label{fig:research-type}
\end{minipage}
\hfill
\begin{minipage}[t]{0.48\textwidth}
\centering
\begin{tikzpicture}
\begin{axis}[
    xbar,
    width=0.90\textwidth,
    height=3.85cm,
    bar width=6.4pt,
    axis lines*=left,
    axis line style={black!70, line width=0.6pt},
    tick style={black!60, line width=0.5pt},
    xmajorgrids=true,
    grid style={dashed, black!15, line width=0.4pt},
    xmin=0, xmax=90,
    xtick={0,20,40,60,80},
    ymin=-0.6, ymax=9.6,
    ytick={0,1,2,3,4,5,6,7,8,9},
    yticklabels={Other,IOS Press,IJCAI,CEUR-WS,Taylor \& Francis,SCITEPRESS,ACM,Elsevier,Springer,IEEE},
    yticklabel style={font=\sffamily\fontsize{6.2}{6.8}\selectfont},
    xticklabel style={font=\sffamily\fontsize{6.4}{7.0}\selectfont},
    xlabel={Published Studies},
    label style={font=\sffamily\fontsize{7.1}{8}\selectfont},
    xlabel style={yshift=2pt},
    y axis line style={black!70},
    enlarge y limits=false,
    bar shift=0pt,
]
\addplot[fill=statTeal, draw=none] coordinates {
    (2,1)(2,2)(2,3)(3,4)(3,5)(13,6)(22,7)(61,8)(65,9)
};
\draw[densely dotted, black!35, line width=0.5pt] (axis cs:0,0.5) -- (axis cs:88,0.5);
\addplot[fill=statSlate, draw=none] coordinates {
    (12,0)
};
\pgfplotsinvokeforeach{
    65/9/35.1, 61/8/33.0, 22/7/11.9, 13/6/7.0, 3/5/1.6,
    3/4/1.6, 2/3/1.1, 2/2/1.1, 2/1/1.1, 12/0/6.5%
}{\plotpublabel#1\relax}
\end{axis}
\end{tikzpicture}
\caption{Distribution of Primary Studies by Publisher and Outlet Family (RQ4.2).}
\label{fig:publisher-dist}
\end{minipage}
\end{figure}

\subsection{Publishers, Key Contributors, and Regulatory Domains (RQ4.2, RQ4.3)}
\label{sec:rq4-trends}
\label{sec:rq4-gaps}

\subsubsection{Publishers, Influential Works, and Research Clusters}
As shown in Figure~\ref{fig:publisher-dist}, IEEE (65 studies; 35.1\%) and Springer (61; 33.0\%) together publish over two-thirds of the field, followed by Elsevier (22; 11.9\%) and ACM (13; 7.0\%). Journal output spans software engineering, AI and law, information systems, and security, led by \emph{Information and Software Technology} (7), \emph{Artificial Intelligence and Law} (5), \emph{IEEE Access} (5), and \emph{Information Systems} (4), with three papers each in \emph{IEEE Transactions on Software Engineering}, \emph{Empirical Software Engineering}, \emph{Computers \& Security}, and \emph{IEEE Transactions on Services Computing}. On the conference side, Springer LNCS/CCIS proceedings carry 32 studies alongside recurring venues such as \emph{IEEE EDOC} (5), \emph{DASC} (4), and \emph{IEEE RE} (3).

Citation impact reflects four historical waves mirroring the field's evolution. Early work centered on formal business-process compliance, led by Sadiq et al.~\cite{A066} (525 citations) with Governatori, Awad, and colleagues~\cite{A017,A031,A033,A039,A042,A050,A070,A104}. A second wave targeted legal text extraction and policy-to-code checking, led by Slavin et al.~\cite{A094} (240) and related work~\cite{A019,A052,A071,A073,A117}. Machine-learning checks on contracts and privacy policies formed a third wave, led by Lippi et al.~\cite{A029} (373), Amaral et al.~\cite{A006,A106}, and Torre et al.~\cite{A108}, followed recently by LLM-based verification~\cite{A098,A131}. Geographically, Europe leads through Italy (26), Germany (24), the UK (21), Luxembourg (14), and the Netherlands (13), alongside the US (20), Australia (19), Canada (15), and China (15). Top authors are Guido Governatori (14), Stefanie Rinderle-Ma (10), Lionel Briand (10), Mehrdad Sabetzadeh (8), and Sallam Abualhaija (7), with groups at M{\"a}lardalen University, TU Munich/TU Eindhoven, TCS Research, and Cairo/Nile University (5--6 each).

\subsubsection{Regulatory Domains and Shifting Verification Paradigms}
Research attention is unevenly spread across domains. Most studies target general business-process compliance (95 studies) and GDPR or privacy (86), followed by healthcare/HIPAA (46), IoT and blockchain (31), safety-critical engineering (25), and finance (23). Newer regimes remain far less explored, including cloud security such as ISO~27001, SOC~2, and NIS2 (10), AI regulations like the EU AI Act and ISO/IEC~42001 (9), DevSecOps licensing (7), and WCAG accessibility (4).

Tracking mechanisms over time shows that regulatory waves reshaped compliance automation without displacing formal methods. In 2006--2017 (42 studies), work centered on formal rule specification (26) and model-based verification (28) for business processes and safety engineering, with one supervised-learning study and no LLMs. In 2018--2022 (62 studies), GDPR drove natural-language checking alongside ledger auditing (9) and supervised classifiers (10). Since 2023 (81 studies), the corpus accounts for 34 of 35 LLM studies, 22 of 23 grounded explainable AI studies, and 29 of 37 hybrid learned-and-rule studies, yet formal specification (29) and semantic inference (26) stayed just as active, increasingly paired with LLMs and explicit grounding.

\section{Discussion}
\label{sec:discussion}

We synthesize key implications (Section~\ref{sec:implications}), open research challenges (Section~\ref{sec:open-issues}), and threats to validity (Section~\ref{sec:threats}).

\subsection{Implications of Findings}
\label{sec:implications}

Partitioning all 252 codes (8,721 occurrences) yielded 22 themes (the complete list and descriptions are provided in Electronic Appendix~E), focused heavily on input preparation, diagnosis, and formalization with sparse work on runtime enforcement, testing, and confidentiality. Five implications follow.

\subsubsection{Design for Accountable Decision Support, Not Autonomous Sign-Off}
Many organizations automate compliance hoping to eliminate manual audits. Our findings show that is the wrong target, because even sound checkers cannot resolve legal ambiguity or absorb liability. Leaders should prioritize explainability and workflow fit: tying warnings to legal clauses, logging overrides as audit evidence, and embedding checks into reviews instead of rigid blockers.

\subsubsection{Choose Mechanisms Around Input Readiness and Error Cost}
Despite enthusiasm for LLMs, tool choice should follow available artifacts and error cost (Table~\ref{tab:mechanism-matrix}). Where safety liability is high and accurate models exist, formal checks remain irreplaceable. For natural-language contracts and policies, grounded NLP and LLM pipelines fit when tuned for high recall, paired with task-aware practices~\cite{A001,A179}, and scoped openly~\cite{A093}. Where live software can drift or hide sensitive data, static checks need code analysis, monitoring, or privacy protocols~\cite{A111,A157,A182}.

\subsubsection{Pair Learned Flexibility with Formal Guardrails}
Steady formal-methods work alongside post-2023 LLM growth shows generative AI is not replacing symbolic verification. Tool builders should combine both: LLMs extract structure, draft rules, or explain clauses upstream, and deterministic engines handle repeatable checks and regression tracking downstream~\cite{A003,A120,A131}, shielding verdicts from model drift.

\subsubsection{Shift Research Evaluation From Static Benchmarks to Living Systems}
Academic output grew rapidly, yet industrial evidence barely moved because testing a prototype on a static dataset is far easier than sustaining it across regulatory amendments and software releases. Researchers should look past marginal benchmark gains and move toward testing solutions in practice, measuring update effort, legal usability, and open replication.

\subsubsection{Prioritize Investment Through Compliance-Automatability Profiles}
Not every legal rule is worth automating equally: deterministic schema or access rules check cheaply, yet open-ended principles like proportionality or fairness under the EU AI Act still require human judgment. Organizations can use our taxonomy and direct links as a \emph{compliance-automatability metamodel} separating continuously verifiable rules from those needing assisted review or governance.

\subsection{Open Research Issues and Practical Challenges}
\label{sec:open-issues}

\subsubsection{Institutional Governance Challenges}
A core governance challenge is that passing an automated check does not prove regulatory compliance~\cite{A007,A049,A148,A182}. Responsibilities split across departments and suppliers~\cite{A007,A130,A181}, regulators lack tool-qualification rules~\cite{A049,A122}, agent liability is unclear~\cite{A105}, disclosing logic invites gaming~\cite{A182}, and rigid checks limit human discretion under laws like the EU AI Act~\cite{A148}. Addressing this requires empirical work with auditors and regulators to define admissible evidence, qualification standards, and exceptions.

\subsubsection{Dual-Domain Expertise Gaps}
In over 60\% of studies, lawyers rarely master formal logics or model checkers, and engineers lack training for legal ambiguity and cross-references~\cite{A002,A006,A034,A144}. Even LLM pipelines need expert rubrics and review, leaving effort and input errors~\cite{A001,A014,A146}, and formalization loses legal nuance~\cite{A002,A090}. Controlled natural languages with verified compilers, hybrid validators, and collaborative review remain essential.

\subsubsection{Operational Scalability Constraints}
Sustaining compliance checks over evolving software carries steep computational and maintenance costs~\cite{A003,A042,A077,A120,A141}. Model checkers and cryptographic engines face state-space and computation overhead, and LLMs add latency, non-determinism, and version drift that reduce repeatability~\cite{A098,A153}. Baselines age under legal updates and API revisions~\cite{A003,A103}, and crash-safe audit state remains unsolved~\cite{A141}. Future work should prioritize incremental re-verification reusing prior results, drift-resistant hybrids, and open benchmarks.

\subsubsection{Confidentiality-Preserving Verification}
\label{sec:open-private-crypto}
Verifying compliance is difficult when sensitive artifacts cannot be shared due to privacy rules~\cite{A012,A040,A182}, trade secrets~\cite{A157,A163,A165,A166}, opaque AI models~\cite{A082,A157}, or disclosure risks~\cite{A182}. Early approaches using encrypted or federated auditing~\cite{A012,A053,A121}, multiparty computation, and zero-knowledge proofs exist~\cite{A111,A157,A182,waiwitlikhit2024trustless,scaramuzza2026zkmlops}, but remain limited in scalability and generality. Maturing them needs compact encodings, cryptographic data bindings~\cite{A141,A182}, lower overhead~\cite{A111,A157}, selective explanations, and admissibility~\cite{A049,A157,A182}.

\subsection{Threats to Validity}
\label{sec:threats}

\subsubsection{Threats to External Validity}
External validity concerns how far findings generalize beyond our study~\cite{wohlin2012experimentation}. Relevant papers using alternative terms (such as policy checking or normative monitoring) or non-English text may be missed, and excluding seven grey-literature sources limits findings to academic work. We mitigated coverage gaps through QGS-derived synonym queries (Table~\ref{tab:search-strings}), backward snowballing (213 full texts), and manual searches in recent AI-governance venues, keeping our claims within academic literature. Moreover, our taxonomy has not yet undergone external validation with practitioners, and Table~\ref{tab:tools-comparison} examines twelve representative tools for feasibility. Broader tool coverage and practitioner validation remain priorities for future work.

\subsubsection{Threats to Construct and Internal Validity}
Construct validity concerns capturing target concepts, and internal validity concerns methodological soundness and bias control~\cite{wohlin2012experimentation}. Because qualitative coding carries observer bias, we applied quality assessment scoring to enhance construct validity, followed a structured protocol, and ran a pilot coding phase until the codebook reached saturation. The first author coded all papers, and the second independently cross-checked a sample of the studies, resolving disagreements in consensus meetings. We also released the selected sources, final codebook, and RQ--theme tables in Electronic Appendices~A--E and our archive for reproducibility.

\subsubsection{Threats to Conclusion Validity}
Conclusion validity concerns whether conclusions are grounded in the analyzed data~\cite{wohlin2012experimentation}. Qualitative synthesis depends on primary-study scope and quality (including four framing studies without coded mechanisms~\cite{A132,A143,A183,A185}) and risks interpretation bias. We mitigated these threats by following established thematic coding guidelines~\cite{braun2006using,cruzes2011recommended,saldana2021coding}, cross-checking findings against the original papers, and applying quality assessment (Table~\ref{tab:quality-criteria}). For RQ3.4--RQ3.7, we counted only relationships explicitly stated in each paper, instead of assuming a link whenever two concepts appeared in the same study.

\section{Conclusion and Future Work}
\label{sec:conclusion}

As laws like the GDPR and EU AI Act expand, manual auditing cannot keep pace with evolving software and AI systems. Across 185 academic studies (2006--2026), we proposed a working definition of automated regulatory compliance verification, mapped its lifecycle activities, reference architecture, and quality requirements, and separated automation drivers from adoption barriers. We also organized verification mechanisms and representative tools into a taxonomy, examining how they are applied, evaluated, and limited in practice. Overall, we found fast growth driven by privacy, AI regulation, and LLMs, yet a wide gap still separates prototypes from industrial use.

Next, we plan four directions. First, we will study commercial RegTech and Policy-as-Code tools to connect research and practice. Second, we will validate our taxonomy in focus groups with auditors, lawyers, and engineers. Third, we will build a \emph{compliance-automatability metamodel} separating checkable rules from obligations needing human judgment. Finally, we will run longitudinal industrial studies testing tools across regulatory amendments and software releases.

\begin{acks}
During the preparation of this review, we used generative AI tools for grammar checking and writing assistance, refining theme names, checking for inconsistencies across our qualitative coding, and preparing the replication package and Electronic Appendix. We manually reviewed, verified against the primary studies, and approved all AI-assisted outputs, and we take full responsibility for the analysis, manuscript, and accompanying materials.
\end{acks}

\bibliographystyle{ACM-Reference-Format}
\bibliography{references}

\end{document}


\title[Electronic Appendix: Automated Regulatory Compliance Verification]{Electronic Appendix: Automated Regulatory Compliance Verification for Software and AI Systems:\\A Reference Architecture, Taxonomy, and Systematic Literature Review}

\author{Filippo Scaramuzza}
\orcid{https://orcid.org/0009-0007-9289-3182}
\email{f.scaramuzza@tue.nl}
\affiliation{%
  \institution{Tilburg University, Eindhoven University of Technology and Jheronimus Academy of Data Science}
  \city{Eindhoven}
  \country{Netherlands}
}

\author{Damian Andrew Tamburri}
\orcid{https://orcid.org/0000-0003-1230-8961}
\email{datamburri@unisannio.it}
\affiliation{%
  \institution{Jheronimus Academy of Data Science and NXP Semiconductors}
  \city{'s-Hertogenbosch}
  \state{North Brabant}
  \country{Netherlands}
}
\affiliation{%
  \institution{University of Sannio}
  \city{Benevento}
  \country{Italy}
}

\renewcommand{\shortauthors}{Scaramuzza and Tamburri}

\begin{abstract}
This companion electronic appendix accompanies our ACM Computing Surveys systematic literature review of 185 primary studies (2006--2026) on automated regulatory compliance verification for software and AI systems. Here we provide the complete protocol tables (Appendix~A), verbatim definition tables, complete lists and descriptions of all 22 operational activities and all 26 architectural components (Appendix~B), all 20 automation drivers and adoption barriers (Appendix~C), all 42 verification mechanisms alongside all 38 best practices, 5 bad practices, 13 preconditions, 12 limitations, 5 maturity indicators, and 39 input, output, and evidence types (Appendix~D), and the corpus theme synthesis table (Appendix~E).
\end{abstract}

\maketitle
\appendix

\section{Extended Review Protocol and Quality Assessment}
\label{app:methodology}

\begin{figure}[t]
\centering
\includegraphics[width=0.98\textwidth]{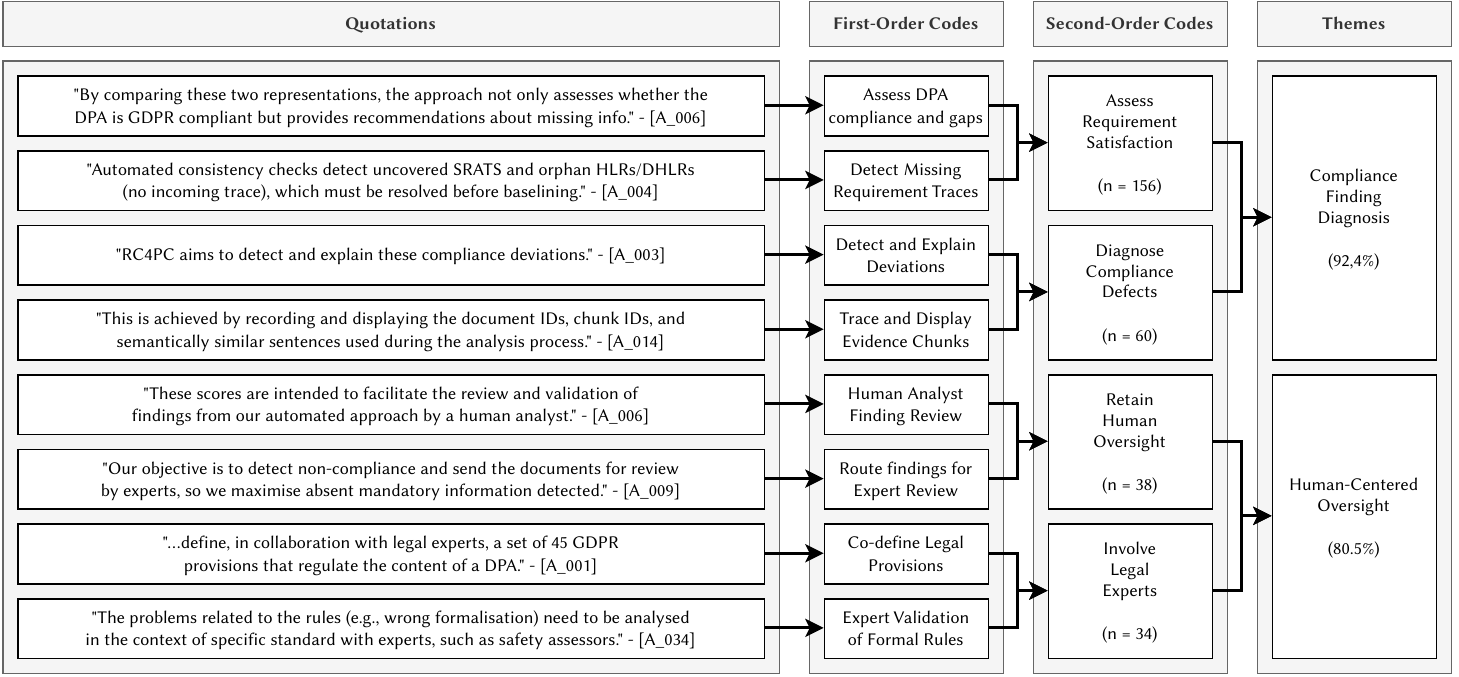}
\caption{A representative output from our thematic analysis process, illustrating how verbatim quotations from primary academic studies were distilled into first-order codes, abstracted into second-order codes, and grouped into themes.}
\label{fig:app-thematic-example}
\end{figure}

Tables~\ref{tab:app-search-strings}--\ref{tab:app-quality-criteria} record the exact Boolean query and digital-library retrieval counts, inclusion and exclusion criteria (IC1--IC6, EC1--EC6), and academic quality assessment rubric applied across the 159 scored primary-database and backward-snowballed studies. Figure~\ref{fig:app-thematic-example} illustrates how verbatim quotations from primary studies were abstracted into keywords, codes, and published themes.

\begin{table}[t]
\centering
\caption{Search String and Initial Retrieval Results Across Digital Libraries}
\label{tab:app-search-strings}
\footnotesize
\setlength{\tabcolsep}{4pt}
\begin{tabularx}{\textwidth}{@{}Y C{1.1cm} C{1.4cm} C{1.1cm} C{1.3cm} C{1.0cm}@{}}
\toprule
\textbf{Search String} & \textbf{Scopus} & \textbf{Web of Science} & \textbf{IEEE Xplore} & \textbf{ACM DL (Ext.)} & \textbf{Total} \\
\midrule
\texttt{"compliance"} AND (\texttt{"automated"} OR \texttt{"automation"}) AND (\texttt{"checking"} OR \texttt{"verification"}) AND (\texttt{"information technology"} OR \texttt{"software"} OR \texttt{"software system"} OR \texttt{"AI"} OR \texttt{"artificial intelligence"}) & 572 & 162 & 119 & 48 & 901 \\
\midrule
Unique Records Retained After Deduplication & 400 & 23 & 110 & 38 & 571 \\
\bottomrule
\end{tabularx}
\end{table}

\begin{table}[t]
\centering
\caption{Inclusion and Exclusion Criteria}
\label{tab:app-eligibility}
\footnotesize
\setlength{\tabcolsep}{4pt}
\begin{tabularx}{\textwidth}{@{}Y Y@{}}
\toprule
\textbf{Inclusion Criteria} & \textbf{Exclusion Criteria} \\
\midrule
IC1: Articles must be written in English and be readily accessible in full text. & EC1: Short articles, extended abstracts, tutorials, editorials, or book reviews (fewer than four pages unless detailing a concrete mechanism). \\
\addlinespace[1.5pt]
IC2: Articles must describe a specific automation mechanism (tool, method, technique, or framework) for verifying compliance of a software system or software-intensive process. & EC2: Articles discussing regulatory compliance only at an abstract conceptual or policy level without describing a computational verification mechanism. \\
\addlinespace[1.5pt]
IC3: The verification target must involve regulatory, legal, contractual, or standards-based compliance obligations (e.g., GDPR, EU AI Act, DO-178C, ISO~26262, SOX, HIPAA, WCAG). & EC3: Studies addressing general software testing, formal verification, or quality assurance with no regulatory, legal, or standards-based compliance context. \\
\addlinespace[1.5pt]
IC4: Articles must provide sufficient technical detail to extract operational characteristics, preconditions, limitations, or evaluation evidence (beyond mere name-dropping). & EC4: Studies targeting purely physical product certification, building/construction codes (BIM), or legal reasoning without a software-system or software-process target. \\
\addlinespace[1.5pt]
IC5: Peer-reviewed journal, conference, or workshop publications, book chapters, or authoritative technical reports (2015--2026 primary window; seminal pre-2015 works admitted via backward snowballing). & EC5: Duplicate publications across digital libraries or snowballing tracks (retaining the most complete archival version). \\
\addlinespace[1.5pt]
IC6: Grey-literature sources (screened separately) must additionally satisfy source authority, methodology, objectivity, and date thresholds~\cite{garousi2019guidelines}. & EC6: Marketing brochures, press releases, vendor product-catalogue pages, or unverified forum threads lacking technical mechanism descriptions. \\
\bottomrule
\end{tabularx}
\end{table}

\begin{table}[t]
\centering
\caption{Criteria for Quality Assessment of Academic Primary Studies ($n = 159$ Scored Primary and Backward-Snowballed Studies)}
\label{tab:app-quality-criteria}
\footnotesize
\setlength{\tabcolsep}{4pt}
\begin{tabularx}{\textwidth}{@{}L{2.7cm} Y C{1.7cm} C{1.6cm}@{}}
\toprule
\textbf{Criterion} & \textbf{Assessment Question} & \textbf{Scale} & \textbf{Mean Score} \\
\midrule
Aim Clarity & (Q1) Does the study clearly state its research or engineering aim? & 0 / 0.5 / 1.0 & 1.00 \\
\addlinespace[1.5pt]
Methodology & (Q2) Does the study clearly describe its compliance-verification methodology or design? & 0 / 0.5 / 1.0 & 0.81 \\
\addlinespace[1.5pt]
Evaluation Rigor & (Q3) Is the mechanism empirically evaluated (case study, experiment, or benchmark) instead of solely illustrated by example? & 0 / 0.5 / 1.0 & 0.62 \\
\addlinespace[1.5pt]
Limitations & (Q4) Are technical or methodological limitations of the mechanism explicitly discussed? & 0 / 0.5 / 1.0 & 0.78 \\
\addlinespace[1.5pt]
Data Support & (Q5) Are the study's conclusions adequately supported by reported data or formal evidence? & 0 / 0.5 / 1.0 & 0.71 \\
\addlinespace[1.5pt]
Publication Venue & (Q6) Is the study published in a recognized peer-reviewed venue (journal, conference, or workshop)? & 0 / 0.5 / 1.0 & 0.93 \\
\midrule
\multicolumn{3}{r}{Overall Scored Mean / Median (Max = 6.0)} & 4.86 / 5.00 \\
\bottomrule
\end{tabularx}
\end{table}

\subsection{Replication Package}
All analytical findings derive from full-text qualitative coding of the 185 selected primary studies (3,262 pages). The companion replication archive (\url{https://doi.org/10.5281/zenodo.25240873}) includes: (i)~this Electronic Appendix (Appendices~A--E, \texttt{electronic\_appendix.pdf}) containing the complete protocol tables, individual code lists and descriptions, and corpus theme synthesis; (ii)~the complete ATLAS.ti project (\texttt{regulatory-automation-review.atlasti}) preserving all 185 coded primary studies, codebooks, code groups, and quotation-to-code mappings across all 8,721 occurrences; (iii)~the curated spreadsheet of selected primary studies with quality scores (\texttt{selected\_sources.xlsx}, alongside the 7 separately tracked grey-literature sources excluded from coding) and the complete BibTeX file of all 185 studies (\texttt{primary\_studies.bib}); (iv)~the final codebook with definitions and coding guidance (\texttt{final\_codebook.csv}) plus the summary of the 22 themes (\texttt{theme\_summary.csv}) and RQ--theme prevalence tables (\texttt{rq\_theme\_tables.csv}); and (v)~high-resolution vector PDFs of Figures~1--8 (\texttt{figures/}) under a CC~BY~4.0 license.

\section{Definitions, Operational Activities, and Components (RQ1)}
\label{app:rq1}

\subsection{Representative Definitions (RQ1.1)}
Tables~\ref{tab:app-def-process} and~\ref{tab:app-def-policy} list representative conceptual characterizations across the 68 definition-bearing primary studies (36.8\%).

\begin{table}[t]
\centering
\caption{System-Engineering Perspective Definitions of Automated Compliance Verification}
\label{tab:app-def-process}
\footnotesize
\setlength{\tabcolsep}{4pt}
\begin{tabularx}{\textwidth}{@{}Y L{3.5cm}@{}}
\toprule
\textbf{Representative Definition / Conceptual Characterization} & \textbf{Articles Referenced} \\
\midrule
\textit{``Compliance or conformance checking is the verification of whether a process used to develop a specific software application adheres to a determined set of normative requirements (i.e., standards, policies, or regulations).''} & \cite{A002,A020,A032,A034,A066,A097,A154,A158,A175} \\
\addlinespace[1.5pt]
\textit{``Business process compliance is a relationship between the formal representation of a process model and the formal representation of the relevant regulations,''} assessing whether execution paths satisfy obligations and prohibitions at design time or runtime. & \cite{A003,A011,A024,A028,A031,A033,A039,A043,A051,A070,A083,A084,A089,A092,A101,A102,A130,A136,A138,A140,A159,A160,A164,A166,A167,A168,A170,A171} \\
\addlinespace[1.5pt]
\textit{``In the context of software architecture, compliance refers to ensuring that the system design adheres to requirements in line with applicable standards''} (including compliance-by-design and systematic architectural control). & \cite{A016,A069,A109,A112,A115,A119,A133,A144,A148} \\
\bottomrule
\end{tabularx}
\end{table}

\begin{table}[t]
\centering
\caption{Legal-Governance Perspective Definitions of Automated Compliance Verification}
\label{tab:app-def-policy}
\footnotesize
\setlength{\tabcolsep}{4pt}
\begin{tabularx}{\textwidth}{@{}Y L{3.5cm}@{}}
\toprule
\textbf{Representative Definition / Conceptual Characterization} & \textbf{Articles Referenced} \\
\midrule
\textit{``GDPR compliance checking is the assessment of the provisions of a compliance document in relation to: (1) a regulation, (2) another document in the supply chain, and (3) an operation,''} including formal completeness over mandatory clauses. & \cite{A001,A009,A010,A015,A047,A126,A129,A151} \\
\addlinespace[1.5pt]
\textit{``Compliance issues exist when an app's [or website's] actual data practices are not consistent with the practices disclosed in its privacy policy,''} or when business policies fail consent-policy subsumption ($BP \sqsubseteq CPS$) or purpose limitation. & \cite{A048,A059,A061,A064,A077,A088,A117,A161,A172} \\
\addlinespace[1.5pt]
\textit{``AI compliance checking refers to the systematic and traceable process of verifying whether an artificial intelligence system meets applicable legal, ethical, and organizational requirements''} across the entire lifecycle (including LLM auditing, OSS license compatibility, and WCAG conformance). & \cite{A005,A030,A098,A128,A184} \\
\bottomrule
\end{tabularx}
\end{table}

\subsection{Individual Operational Activities (RQ1.2)}
Table~\ref{tab:app-core-activities} summarizes the five core lifecycle phases and their 22 activities; in the remainder of this subsection we document all 22 \textit{Activity} codes individually.

\begin{table}[t]
\centering
\caption{Core Lifecycle Phases and Activities in Automated Regulatory Compliance Verification (RQ1.2; $N = 185$)}
\label{tab:app-core-activities}
\scriptsize
\setlength{\tabcolsep}{3pt}
\begin{tabularx}{\textwidth}{@{}L{2.75cm} Y L{2.65cm} C{1.25cm}@{}}
\toprule
\textbf{Lifecycle Phase} & \textbf{Activities ($n$)} & \textbf{Articles Referenced} & \textbf{Total (\%)} \\
\midrule
Normative Requirement Formalization & Structure regulatory text (57); formalize compliance requirements (92); validate compliance models (37). & \cite{A001,A003,A006,A031,A052,A061} & 126 (68.1\%) \\
\addlinespace[1.5pt]
Compliance Artifact Alignment & Prepare and verify input artifacts (70); align requirements with artifacts (83); compile compliance artifacts (64). & \cite{A002,A004,A005,A006,A042,A059} & 141 (76.2\%) \\
\addlinespace[1.5pt]
Compliance Assessment & Reduce verification scope (34); assess requirement satisfaction (156); diagnose compliance defects (60); quantify compliance degree (32); classify violation severity (22); generate compliance tests (14); characterize software behavior (10). & \cite{A001,A003,A006,A014,A017,A042} & 169 (91.4\%) \\
\addlinespace[1.5pt]
Runtime Compliance Governance & Monitor runtime compliance (23); manage consent and governance state (16); enforce compliant operations (24); guide compliant decisions (16); remediate compliance violations (25). & \cite{A005,A012,A033,A036,A080,A141} & 68 (36.8\%) \\
\addlinespace[1.5pt]
Compliance Auditability & Record audit events (20); communicate compliance findings (74); reuse compliance assets (38); maintain compliance baselines (21). & \cite{A001,A003,A007,A022,A058,A181} & 100 (54.1\%) \\
\bottomrule
\end{tabularx}
\end{table}

\subsubsection{Normative Requirement Formalization}
This phase establishes the machine-processable normative baseline required for automated verification. It converts ambiguous natural-language regulations, contracts, and standards into structured, formalized, and internally consistent specifications before any target system is checked \cite{A002,A003,A031,A052}. Three upstream activities support this goal:

\textit{Structure Regulatory Text ($n=57$; 30.8\%).} When applicable norms or contractual documents exist in unstructured natural language (such as GDPR articles, privacy policies, DPAs, or open-source licenses), NLP and machine-learning pipelines isolate compliance-relevant spans and organize them into structured metadata. Concrete realizations include binary classifiers predicting which DPA text spans address specific GDPR provisions \cite{A001}, semantic-role parsers decomposing contractual sentences into predicate-argument frames \cite{A006}, and LLM or hybrid extractors identifying legal rights, obligations, roles, copyleft terms, and cross-references \cite{A005,A009,A018,A029,A052,A108}.

\textit{Formalize Compliance Requirements ($n=92$; 49.7\%).} Once relevant clauses are identified, formalization translates them into structured, visual, logical, or executable specifications. Across the corpus, requirements are encoded as deontic logic tuples capturing preconditions and temporal validity \cite{A003,A031}, structured ``shall'' templates preserving regulatory wording \cite{A006}, formal mathematical specifications such as Alloy or Z notation for safety-critical software \cite{A004}, temporal logic patterns \cite{A002,A039,A070}, or OWL2 and SHACL policy axioms \cite{A047,A061}. Preserving normative modalities---obligations, permissions, prohibitions, exceptions, and reparations---is essential to prevent semantic distortion during encoding \cite{A031,A039,A070}.

\textit{Validate Compliance Models ($n=37$; 20.0\%).} Before formalized rules are applied to target systems, validation checks the specifications themselves for internal consistency, satisfiability, subsumption, and structural well-formedness. Examples include checking updated security and privacy policies for logical contradictions \cite{A012,A028,A031,A048,A061}, validating LLM-generated formal rules against predefined JSON schemas \cite{A003}, and model-checking formal requirements early so specification defects cannot propagate downstream \cite{A002,A004}.

\subsubsection{Compliance Artifact Alignment}
Formal compliance rules cannot be checked directly against raw source repositories, compiled application packages, unstructured policy documents, or graphical process diagrams. This phase bridges that gap by converting raw engineering artifacts into analyzable inputs, linking them explicitly to applicable obligations, and compiling high-level models into the executable formats required by downstream checkers or enforcement engines \cite{A004,A044,A059}:

\textit{Prepare and Verify Input Artifacts ($n=70$; 37.8\%).} Before checking can run, target artifacts must be gathered, parsed, and normalized into the exact format expected by the analysis engine. In practice, preparation spans three artifact classes: (i)~for textual documents (such as DPAs, privacy policies, and software requirements specifications), pipelines apply NLP preprocessing (tokenization, sentence splitting, lemmatization, and dependency parsing \cite{A006}) or encode passages into dense semantic vectors (e.g., SBERT) for retrieval-based matching \cite{A010,A014}; (ii)~for source repositories and application binaries, analyzers parse build manifests (such as \texttt{pom.xml} or \texttt{package.json}) to resolve transitive dependency graphs for open-source license checking \cite{A005} or inspect compiled packages to extract sensitive API calls and data flows \cite{A059,A103}; and (iii)~for organizational records and cryptographic evidence, mechanisms aggregate records across business units and external processors (e.g., GDPR Records of Processing Activities \cite{A007}) and verify the origin authenticity and cryptographic integrity of supplied evidence before assessment \cite{A053,A157}.

\textit{Align Requirements with Artifacts ($n=83$; 44.9\%).} Once both normative criteria and target artifacts are structured, alignment establishes explicit correspondence links specifying which technical elements must satisfy which legal obligations. This operates across three recurring scenarios: (i)~process and safety traceability, where engineers refine regulatory objectives into traced High-Level Requirements (HLRs) and Derived HLRs for aviation assurance \cite{A004} or annotate SPEM and BPMN tasks with compliance effects \cite{A034,A044}; (ii)~document-to-regulation matching, where phrasal representations extracted from a contract or DPA are mapped against regulatory requirement templates such as GDPR Article~28 \cite{A006}; and (iii)~policy-to-code behavioral alignment, where privacy analyzers match data-collection statements declared in a privacy policy against personal-data flows observed in compiled code or web traffic \cite{A059,A103,A161}.

\textit{Compile Compliance Artifacts ($n=64$; 34.6\%).} Because domain and legal specialists typically author models and rules in visual or domain-specific notations instead of solver syntax, model-driven transformations compile these designs into executable verification or enforcement artifacts. Examples include translating SPEM~2.0 processes into formal ontologies \cite{A002}, converting BPMN diagrams into timed automata for Uppaal \cite{A026} or PLTL temporal queries \cite{A042}, compiling graphical nodegroups into executable SPARQL queries \cite{A022}, synthesizing Alloy models from architectural DSLs \cite{A016}, and generating executable XACML policies and CP-ABE encryption rules from privacy labels \cite{A012}. Importantly, the literature distinguishes transformations that emit \emph{human-readable policy documents} from those that synthesize \emph{directly executable queries or runtime enforcement code} \cite{A012,A052,A141}.

\subsubsection{Compliance Assessment}
Once normative rules and target artifacts have been aligned and compiled into executable form, this phase executes the core compliance check, localizes detected defects, and quantifies violation severity and coverage \cite{A001,A006,A033,A092}. Seven individual activities operate within this phase:

\textit{Reduce Verification Scope ($n=34$; 18.4\%).} Before running exhaustive analysis, mechanisms prune irrelevant inputs to keep checking fast and manageable. Examples include filtering DPA sentences to predicates resembling target GDPR clauses \cite{A006}, extracting connected knowledge subgraphs \cite{A010}, reducing BPMN state spaces prior to model checking \cite{A042}, and discarding requirement relaxations that cannot introduce new compliance violations \cite{A003}.

\textit{Assess Requirement Satisfaction ($n=156$; 84.3\%).} As the single most widespread activity in the corpus, satisfaction assessment evaluates whether documents, process models, source code, or execution traces satisfy applicable obligations, permissions, exceptions, and compensations. Typical outputs flag missing mandatory DPA clauses \cite{A001,A006}, newly prohibited or omitted workflow tasks \cite{A003}, or uncovered requirement traceability links before baselining \cite{A004,A031,A092}.

\textit{Diagnose Compliance Defects ($n=60$; 32.4\%).} Instead of stopping at opaque pass/fail verdicts, diagnostic routines pinpoint \emph{why} and \emph{where} a violation occurs. Realizations include inspecting model-checking counterexamples to locate offending requirements or design nodes \cite{A004,A017}, explaining rule-change deviations and conflicting knowledge fragments \cite{A003,A010}, computing minimum-cost repair plans \cite{A140}, and surfacing the exact document IDs, chunk IDs, and sentences supporting a verdict \cite{A014,A104}.

\textit{Quantify Compliance Degree ($n=32$; 17.3\%).} Because binary verdicts cannot distinguish minor omissions from systemic non-compliance, scoring routines compute graded indicators of conformance. These include clause matching-degree ratios, requirement-coverage percentages, and process capability ratings that help practitioners track compliance progress quantitatively \cite{A002,A004,A006,A022,A089,A175}.

\textit{Classify Violation Severity ($n=22$; 11.9\%).} To help practitioners triage findings efficiently, classification modules sort compliance outcomes by risk and legal impact. Studies distinguish no-impact, non-compliance, and over-compliance deltas \cite{A003}, differentiate ideal from sub-ideal conformance \cite{A031}, and assign Low, Medium, or High severity tiers to detected defects \cite{A004,A029,A133}.

\textit{Generate Compliance Tests ($n=14$; 7.6\%).} Complementary to static checking, test-generation routines derive executable compliance test suites and negative risk scenarios directly from formalized rules and system models. This allows developers to validate that software implementations uphold regulatory constraints during regression and integration testing \cite{A027,A055,A112,A155}.

\textit{Characterize Software Behavior ($n=10$; 5.4\%).} Where declarative documentation cannot confirm actual runtime behavior, behavioral analyzers recover policy-relevant actions directly from code and network traffic. Typical analyses trace personal-data flows from collection sources through encryption APIs to external sinks to surface undeclared data practices \cite{A012,A019,A041,A161}.

\subsubsection{Runtime Compliance Governance}
Static design-time analysis cannot observe dynamic runtime data, evolving consent states, or unexpected operational transfers. This phase extends verification into live execution through five distinct operational activities \cite{A033,A036,A141}:

\textit{Monitor Runtime Compliance ($n=23$; 12.4\%).} Runtime monitors continuously observe streaming execution events, operational telemetry, and live processing records against active compliance constraints. Concrete realizations include instantiating context-specific monitors over live event timestamps and resources \cite{A002,A033,A092,A141} and maintaining live machine-readable ROPAs for ongoing DPO oversight \cite{A007}.

\textit{Manage Consent and Governance State ($n=16$; 8.6\%).} Compliance obligations often depend on evolving legal state instead of static rules alone. State-management routines track which obligations have been triggered and remain active across execution traces \cite{A024,A034}, and propagate updated data-subject consent attributes across system dependency graphs and access policies \cite{A012,A053,A061}.

\textit{Enforce Compliant Operations ($n=24$; 13.0\%).} Moving beyond passive detection, enforcement mechanisms actively control live software execution to prevent violations from occurring. Systems evaluate access, purpose-limitation, and transfer constraints in flight, permitting, generalizing, or blocking non-compliant operations via attribute-based access control or online safety-assurance guards \cite{A002,A004,A012,A036,A064}.

\textit{Guide Compliant Decisions ($n=16$; 8.6\%).} Where fully automated blocking is undesirable or infeasible, proactive guidance assistants steer human users and developers away from impending violations. Examples include warning operators of imminent rule breaches on the fly \cite{A002,A032}, guiding engineers through certification-mandated model constraints \cite{A013}, and recommending compatible open-source licenses during development \cite{A005,A034}.

\textit{Remediate Compliance Violations ($n=25$; 13.5\%).} When non-compliance is detected, constructive remediation mechanisms help restore conformance systematically. Approaches refine procedural or domain process models to satisfy formal rules \cite{A013,A080}, generate targeted policy, requirement, or infrastructure-as-code patches \cite{A014,A120,A131}, optimize control portfolios \cite{A147}, or compute constraint-satisfying license migration paths \cite{A005}.

\subsubsection{Compliance Auditability}
One-off compliance checks rapidly lose value unless organizations can prove adherence to external auditors, communicate actionable defects across roles, and sustain valid baselines as laws and software evolve \cite{A003,A022,A040,A058}. Four distinct activities make up this phase:

\textit{Record Audit Events ($n=20$; 10.8\%).} Audit infrastructures capture durable operational records supporting ex-post regulatory inspection. Systems persist timestamped execution metadata, verification parameters, nonconformity closures, and expert adjudication rationales \cite{A003,A004,A014}, often backed by tamper-evident provenance logs or distributed-ledger entries \cite{A007,A058,A121,A141}.

\textit{Communicate Compliance Findings ($n=74$; 40.0\%).} Reporting subsystems translate technical verdicts into audience-specific deliverables so legal, audit, and engineering teams can act on them. Outputs include structured DPA gap reports detailing missing clauses and recommended fixes \cite{A001,A006}, open-source license compatibility matrices \cite{A005}, digital regulatory-exchange packages for DPOs and authorities \cite{A007}, and interactive compliance dashboards or visual model highlights \cite{A022,A040,A089}.

\textit{Reuse Compliance Assets ($n=38$; 20.5\%).} To avoid repeating costly manual formalization across projects, frameworks encode normative rules, standards templates, and verified proofs once for systematic reuse. Practitioners instantiate shared compliance models across multiple supplier DPAs, product-family variants, or multi-standard certification overlays \cite{A002,A006,A013,A016,A022,A034,A049}.

\textit{Maintain Compliance Baselines ($n=21$; 11.4\%).} Because regulations are amended and software architectures evolve continuously, maintenance workflows keep active compliance baselines synchronized with change. Systems compare policy versions, pinpoint affected clauses or process elements, and trigger targeted impact re-verification---keeping legislative change-impact analysis distinct from routine operational threshold tuning \cite{A002,A003,A007,A015,A062}.

\subsection{Individual Architectural Components (RQ1.3)}
In this subsection we document all 26 \textit{Component} codes individually across the five architectural units.

\subsubsection{Normative Authoring Unit}
Before a compliance engine can inspect any software artifact, it needs dedicated components to parse legal text, assist specialists in authoring rules, and store validated specifications \cite{A006,A052,A151}. Three architectural components fulfill this role:

\textit{Formal Compliance Specification ($n=91$; 49.2\%).} Serving as the foundational formal specification, this component encodes regulatory obligations, permissions, prohibitions, conditions, and inter-clause references in machine-processable form. Concrete formats span deontic tuples pairing logical preconditions with temporal validity intervals \cite{A003}, semantic-frame predicate-argument representations for GDPR DPA provisions \cite{A006}, JsonLogic policy files over privacy taxonomies such as OPP-115 \cite{A009}, Alloy predicates for safety requirements \cite{A004}, and declarative rule bases written in DDL, FCL, LTL/PLTL, OWL2/SHACL, Prolog, or Policy-as-Code languages such as Rego \cite{A028,A031,A047,A061,A070,A092,A181}.

\textit{Rule Authoring Environment ($n=44$; 23.8\%).} Because raw formal logics create steep adoption barriers for lawyers and domain engineers, interactive authoring tools streamline rule creation and constraint validation. Representative realizations include visual BPMN-Q query editors and graphical legislation tools \cite{A044,A079,A104,A151}, UML modeling suites such as Rational Software Architect \cite{A013}, Eclipse EMF/Xtext DSL workbenches \cite{A016}, low-code compliance mashup builders \cite{A089}, and GUI editors serializing legal conditions into JsonLogic \cite{A002,A009}.

\textit{Regulatory Text Analyzer ($n=33$; 17.8\%).} When regulations or contracts arrive as unstructured text, NLP and machine-learning modules extract the compliance-relevant content needed for downstream authoring or checking. Examples include fine-tuned classifiers predicting whether each DPA sentence satisfies a GDPR provision \cite{A001}, rule-based semantic-role parsers slicing contractual statements into structured frames \cite{A006}, and summarization or classification modules isolating policy context and cross-references \cite{A008,A018,A052}.

\subsubsection{Artifact Representation Unit}
Raw codebases, natural-language contracts, and process diagrams cannot be fed directly into a formal reasoner or classifier. This unit converts target artifacts into structured internal models, binds them to applicable norms, and supplies annotated datasets for learned pipelines \cite{A004,A034,A084}:

\textit{Artifact Correspondence Model ($n=69$; 37.3\%).} Correspondence structures define explicitly which technical elements satisfy which regulatory obligations. Realizations include two-tier metamodels separating abstract standards from concrete implementations (or generic GDPR principles from domain-specific tailoring) \cite{A002}, architectural allocation links mapping high-level requirements to responsible subsystems \cite{A004}, and traceability matrices tying regulatory clauses to BPMN or SPEM tasks \cite{A022,A034,A044,A100}.

\textit{Process and Data Representation ($n=69$; 37.3\%).} Working system models capture the concrete behavior, structure, or data practices under evaluation. Common representations include user-defined BPMN, Petri-net, and SPEM~2.0 process models \cite{A002,A017,A031}, AADL/OSATE software architectures \cite{A004}, System Dependency Graphs tracking services and data flows \cite{A012}, and hierarchical Directed Acyclic Graphs capturing fine-grained privacy practices \cite{A009,A064}.

\textit{Input Preprocessing Layer ($n=58$; 31.4\%).} Preprocessing pipelines convert raw artifacts into normalized features and schemas expected by downstream checkers. Examples include multi-stage NLP pipelines executing tokenization, sentence splitting, lemmatization, dependency parsing, and 768-dimensional SBERT vectorization \cite{A001,A006}, license normalizers mapping declarations to standard SPDX identifiers \cite{A005}, and binary or event-log feature extractors \cite{A059,A084}.

\textit{Training and Benchmark Datasets ($n=33$; 17.8\%).} Learned and empirically benchmarked pipelines depend on curated ground-truth data resources for training, testing, and validation. Corpus resources include expert-annotated DPA datasets \cite{A001}, labeled privacy-policy datasets \cite{A009,A015,A029}, LLM-generated question--answer evaluation benchmarks \cite{A014}, and synthetic state-of-affairs generators \cite{A138}.

\subsubsection{Compliance Reasoning Unit}
This unit houses the computational core that evaluates compliance rules against represented artifacts, maintains internal execution state, and translates raw solver outputs into actionable diagnostics \cite{A017,A042,A092,A107}. Six individual components belong to this unit:

\textit{Compliance Reasoning Engine ($n=113$; 61.1\%).} As the single most prevalent component in the corpus, the reasoning engine executes the core conformance check. Implementations span sentence-level DPA completeness checkers \cite{A001}, model-based inspectors comparing user processes against reference standards \cite{A002}, embedding-based similarity matchers \cite{A003,A006}, license compatibility evaluators \cite{A005}, formal model checkers, SMT/SAT, deontic, and OWL2/SPARQL/SHACL reasoners \cite{A010,A042,A077,A092}, and agentic LLM/RAG verifiers \cite{A131}.

\textit{Verification-State Model ($n=35$; 18.9\%).} While verification executes, internal state structures track intermediate conditions, execution histories, and branching possibilities. Concrete realizations include recursive exploration trees, branching evolution expressions, and node constraint memories that preserve active obligations and uncertain paths during checking \cite{A011,A028,A039,A092}.

\textit{Diagnostic Explanation Layer ($n=24$; 13.0\%).} When violations occur, explanation layers turn raw mathematical or statistical findings into intelligible root-cause diagnostics. Systems trace counterexamples onto visual process graphs \cite{A017}, instrument Prolog traces to reveal missing conditions \cite{A054}, project natural-language explanations from business vocabularies \cite{A046}, or emit audit-ready bidirectional requirement-to-evidence XAI rationales \cite{A014,A104,A120}.

\textit{Information-Flow Analyzer ($n=7$; 3.8\%).} Where static policy documents cannot verify actual software behavior, program and traffic analyzers inspect sensitive data flows directly. Static taint analyzers trace whether protected health or personal data reaches file writes or external network sinks \cite{A019,A041,A059}, while dynamic traffic monitors compare observed outbound transfers against declared privacy policies \cite{A023,A094,A161}.

\textit{Deviation Cost Model ($n=1$; 0.5\%).} Specialized quantitative conformance frameworks incorporate an explicit deviation taxonomy and mathematical cost model. By classifying process deviations into skipping, repetition, and mismatch categories and weighting their impacts, this component computes aggregate non-compliance costs per execution instance \cite{A175}.

\textit{Change-Impact Classifier ($n=1$; 0.5\%).} To guide incremental re-verification after regulatory updates, a dedicated classification component categorizes atomic requirement modifications according to their compliance effect. Distinguishing changes that induce non-compliance, over-compliance, or no impact focuses downstream reasoning strictly on affected model regions \cite{A003}.

\subsubsection{Runtime Governance Unit}
Moving from one-off static inspection to continuous, multi-party operation requires dedicated components for durable evidence storage, live monitoring, active control, and confidential cross-organizational assurance \cite{A022,A036,A111,A141}. This unit keeps eight distinct operational responsibilities architecturally separated:

\textit{Compliance Knowledge Repository ($n=64$; 34.6\%).} Organized repositories store versioned regulatory rules and engineering artifacts for querying, traceability, and reuse. Concrete implementations include standard-model knowledge bases \cite{A002}, requirements traceability databases assigning stable identifiers across requirements and code \cite{A004}, authoritative open-source license databases \cite{A005}, and semantic certification evidence graphs such as RACK \cite{A022,A047,A122}.

\textit{Audit Logging Infrastructure ($n=15$; 8.1\%).} Dedicated logging services record execution events and compliance decisions to support ex-post inspection and replay. Realizations span tracking servers storing deviation rationales \cite{A032}, consent-decision logging services \cite{A053}, and blockchain smart-contract log functions recording actors, timestamps, operations, and processed personal data \cite{A025,A040,A117,A121,A141}.

\textit{Runtime Condition Monitor ($n=14$; 7.6\%).} Streaming monitors and runtime harnesses surround live services or AI components to evaluate ongoing compliance conditions continuously. They inspect event logs, infrastructure telemetry, and sliding temporal windows to emit real-time conformance verdicts \cite{A036,A070,A082,A085,A120,A141,A177}.

\textit{Cross-Party Coordination Mediator ($n=11$; 5.9\%).} In distributed ecosystems, intermediary coordination components synchronize policy updates and verification workflows across independent organizations. Examples include publish/subscribe notifiers \cite{A012}, service brokers and agreement builders orchestrating multi-actor smart contracts \cite{A076}, and REST compliance subscribers ingesting live process updates \cite{A097,A163,A165,A166}.

\textit{Policy Enforcement Operators ($n=7$; 3.8\%).} Kept architecturally separate from passive monitoring, active enforcement operators intervene in live execution to prevent or correct violations. Concrete mechanisms include runtime access-control gates, inserted stream-processing operators, and view builders that block, filter, or adapt non-compliant operations in flight \cite{A025,A036,A125,A172}.

\textit{Cryptographic Proof Engine ($n=4$; 2.2\%).} Where sensitive payloads or proprietary workflows cannot be disclosed to an external verifier, pluggable cryptographic engines execute privacy-preserving verification primitives. Implementations cover CP-ABE policy encryption \cite{A012}, customizable hybrid RSA/AES encrypted consent queries \cite{A053}, and off-chain zero-knowledge proof generation \cite{A111,A157}.

\textit{Participant Compliance Assertions ($n=4$; 2.2\%).} To support cross-organizational assurance without revealing private internal workflows, collaborating partners supply formal local compliance commitments. Examples include cryptographic attestations submitted at collective approval gates \cite{A157} and partial compliance certificates verifying local adherence in isolation \cite{A163,A165,A166}.

\textit{Policy-Propagation Model ($n=2$; 1.1\%).} As data moves through transformations and processing stages, applicable rules can change accordingly. Dedicated flow-rule models specify formally how data-governance obligations propagate or transform from process inputs to outputs across a data-flow graph \cite{A095,A127}.

\subsubsection{Workflow Integration Unit}
Even accurate verification engines fail to gain adoption unless integrated cleanly into existing engineering toolchains, recurring schedules, pattern libraries, and human review loops \cite{A004,A022,A131,A181}. Five individual components support this integration:

\textit{Backend Integration Adapters ($n=51$; 27.6\%).} Mediation adapters translate models or assemble structured inputs for external analysis backends. Examples include prompt templates formatting legal passages and retrieved knowledge-graph triples for T5 or LLM engines \cite{A003,A009,A010,A014,A131} and enterprise mediation layers linking operational business systems to compliance reporting services \cite{A007,A049}.

\textit{Stakeholder Reporting Interface ($n=44$; 23.8\%).} User-facing interfaces present compliance status, metrics, and alerts in role-appropriate formats. Representative tools include web-based process dashboards \cite{A002}, requirement-to-code traceability matrix viewers \cite{A004}, DPO monitoring portals \cite{A007}, and data-subject consent and alert interfaces \cite{A012,A022,A089,A122}.

\textit{Reusable Compliance Patterns ($n=24$; 13.0\%).} Curated libraries package recurring control-flow, data, resource, and temporal rules alongside standard-specific process fragments (such as ISO~26262 safety patterns or architectural security-control libraries). Practitioners instantiate these verified patterns across projects instead of authoring constraints from scratch \cite{A002,A003,A016,A022,A050,A066,A115}.

\textit{Human Compliance Participant ($n=12$; 6.5\%).} Distinct from user-interface software, twelve studies explicitly model human actors as first-class architectural elements within the verification process. Examples include independent certification engineers executing peer-review checklists and legal specialists providing final adjudication over ambiguous AI findings \cite{A004,A014,A032,A055,A091,A120,A131}.

\textit{Verification Scheduler ($n=1$; 0.5\%).} To sustain continuous assurance without manual triggering, a dedicated scheduling component configures and launches recurring automated compliance sweeps on daily, weekly, or monthly intervals \cite{A053}.

\section{Complete List of Automation Drivers and Adoption Barriers (RQ2)}
\label{app:rq2}

In this appendix we document individually all 20 \textit{Challenge} codes identified across 177 studies (95.7\%): 8 automation drivers (Section~\ref{app:rq2-drivers}; $n=158$, 85.4\%) and 12 adoption barriers (Section~\ref{app:rq2-barriers}; $n=134$, 72.4\%), with 115 studies (62.2\%) reporting both.

\subsection{Automation Drivers ($n=158$; 85.4\%)}
\label{app:rq2-drivers}

\subsubsection{Scale and Effort Pressures ($n=128$; 69.2\%)}
\textit{Manual Expertise Burden ($n=114$; 61.6\%).} The single most widespread challenge in the corpus is the heavy human effort required to conduct compliance work manually \cite{A001,A002,A006}. Eliciting obligations from lengthy regulations, tracking cross-referenced clauses, and auditing technical documentation are slow, error-prone tasks that rely on scarce dual-domain expertise \cite{A003,A020,A052,A066}. At the same time, specialist formal notations such as temporal or deontic logics impose steep learning curves that exclude lawyers and business analysts from authoring or checking rules directly \cite{A004,A013,A090}. Compliance automation reduces this burden by automating routine screening, providing visual or low-code authoring environments, and focusing human review on prioritized findings \cite{A006,A089,A104,A122}.

\textit{Compliance Change Maintenance ($n=60$; 32.4\%).} Compliance baselines decay rapidly because both laws and software systems evolve continuously. Organizations must track amended regulations and overlapping standard versions while shipping frequent software updates under agile and continuous-delivery workflows \cite{A001,A002,A007,A062,A066,A120,A162}. When even a single regulatory clause changes, existing processes can silently drift into non-compliance or costly over-compliance, making manual re-auditing across models, policies, and code unsustainable \cite{A003,A034,A100}. Dependency-aware impact analysis, versioned rule bases, reusable compliance proofs, and adaptive compliance-as-code loops help maintain alignment across change \cite{A003,A022,A120,A159,A181}.

\subsubsection{Regulatory and Semantic Complexity ($n=109$; 58.9\%)}
\textit{Heterogeneous Source Complexity ($n=76$; 41.1\%).} Regulations, privacy policies, DPAs, system specifications, and runtime logs differ widely in wording, structure, and level of detail \cite{A001,A006,A010,A018,A029}. Contractual clauses are often lengthy and bundle multiple legal obligations into a single paragraph \cite{A001}, while technical standards often cross-reference external sections or depend on implicit contextual conditions \cite{A002,A003}. As a result, simple keyword matching and rigid regular expressions miss essential obligations \cite{A006,A161}. Automated approaches address this complexity through linguistic parsing, legal ontologies, retrieval-augmented grounding, and context-preserving text segmentation \cite{A006,A010,A052,A149}.

\textit{Legal-to-Operational Alignment Gap ($n=59$; 31.9\%).} Laws and standards are written in deliberately abstract, technology-neutral language so they remain applicable across evolving technologies; consequently, no finite rule set can anticipate every concrete software design upfront \cite{A009}. At the same time, legal specialists and software engineers rarely share a common conceptual vocabulary \cite{A007}. Informal organizational interpretations therefore introduce persistent gaps between what a regulation or privacy policy states and what actual code, APIs, data schemas, and process tasks do \cite{A006,A013,A031,A039,A059,A088,A094,A144}. Model-driven correspondence structures, shared domain vocabularies, and policy-to-code taint mapping are used to bridge this semantic divide systematically \cite{A034,A044,A094,A161}.

\subsubsection{Domain and Ecosystem Pressures ($n=17$; 9.2\%)}
\textit{Stringent Safety Compliance ($n=8$; 4.3\%).} Safety-critical domains impose strict certification requirements that exceed standard verification workflows \cite{A112,A158}. Examples include certifying autonomous UAV collision-avoidance software under DO-178C \cite{A004}, identifying mandated safety evidence upfront instead of trying to reconstruct it after development \cite{A013}, and proving universal avionics mode invariants that finite software testing can only sample \cite{A049}. Formal specification and structured certification-case repositories help satisfy these stringent assurance demands \cite{A004,A049}.

\textit{Distributed Personal-Data Privacy Risks ($n=6$; 3.2\%).} Aggregating personal data across connected devices and cloud services exposes users to unauthorized onward transfers, motivating automated security-policy and regulatory checks across distributed services \cite{A012,A040,A076,A146,A172,A182}.

\textit{Opaque Data-Driven Systems ($n=2$; 1.1\%).} Unlike conventional software built around explicit control flow, learned machine-learning and reasoning models lack compositional structural abstractions \cite{A082}. Moreover, large reasoning models can degrade unpredictably as problem complexity rises, obstructing direct formal verification and motivating external runtime harnesses or verifiable mathematical proofs \cite{A082,A157}.

\textit{Opaque Contract Accountability ($n=1$; 0.5\%).} When autonomous software or connected device agents participate in smart-contract execution, their operational role can become obscured within the broader chain of responsibility. This opacity complicates legal attribution and liability determination whenever a regulatory violation or contractual dispute arises \cite{A105}.

\subsection{Adoption Barriers ($n=134$; 72.4\%)}
\label{app:rq2-barriers}

\subsubsection{Analytical Fidelity and Scalability ($n=92$; 49.7\%)}
\textit{Insufficient Analytical Fidelity ($n=55$; 29.7\%).} Many existing checkers rely on overly coarse abstractions, suffer from high false-positive or false-negative rates, or emit outputs that practitioners cannot act upon \cite{A041,A059,A161}. In particular, tools frequently report bare violation flags without explanations or repair guidance \cite{A002}, generate opaque counterexamples when several deviations overlap \cite{A003}, or use flat text embeddings that lose global process structure \cite{A010}. Recent systems improve fidelity by combining explainable diagnostic layers, targeted counterexample localization, and hybrid symbolic--neural verification \cite{A014,A104,A110,A120}.

\textit{Computational Scalability Limits ($n=38$; 20.5\%).} As models, rule bases, and event streams grow to realistic enterprise sizes, verification engines frequently hit severe memory, state-space, and latency ceilings \cite{A011,A025,A036,A042,A077}. Pairwise open-source license checking, for example, expands combinatorially across transitive dependency graphs \cite{A005}, while multi-year aerospace programs accumulate hundreds of thousands of certification artifacts requiring ongoing curation \cite{A022}. Designers must therefore navigate a fundamental trade-off between expressive formal languages and manageable reasoning cost \cite{A039,A043,A070}. Automated frameworks mitigate these limits through model reduction, prefix sharing, precomputation, and parallel checking \cite{A042,A061,A077,A079}.

\textit{Operational Context Escape ($n=19$; 10.3\%).} Static design-time checks verify only intended process models or blueprints, which can diverge substantially from actual execution \cite{A002,A088}. Dynamic runtime values, timing constraints, service interactions, and adaptive learning behaviors often escape pre-deployment analysis \cite{A004,A011,A033,A177}. To close this observability gap, recent architectures complement static checking with continuous runtime monitoring and dynamic execution-trace alignment \cite{A036,A141}.

\subsubsection{Tooling and Selection Gaps ($n=51$; 27.6\%)}
\textit{Toolchain Integration Gaps ($n=26$; 14.1\%).} Engineering artifacts and compliance records are typically scattered across disconnected requirements repositories, modeling IDEs, formal verifiers, supply-chain contracts, CI/CD pipelines, and cloud orchestrators \cite{A004,A009,A022,A111,A122}. Because these tools rarely share interoperable data formats or compliance standards, end-to-end verification and cross-partner synchronization break down easily \cite{A007,A009}. Shared semantic schemas, plugin adapters, and continuous compliance pipelines aim to bridge these disconnected toolchains \cite{A007,A089,A122,A181}.

\textit{Unavailable Reference Tooling ($n=24$; 13.0\%).} Adoption and empirical comparison are further slowed by missing implementation support. Mainstream workflow engines rarely include native compliance-checking features \cite{A032}, closed-source or format-restricted research prototypes hinder independent benchmarking \cite{A003,A059,A138}, and resource-constrained edge nodes cannot connect directly to audit ledgers without dedicated intermediary nodes \cite{A040}. Open reference architectures and lightweight proxy monitors help overcome these capability gaps \cite{A003,A040}.

\textit{Mechanism Selection ($n=1$; 0.5\%).} Compliance-verification research spans disparate disciplinary communities using incompatible specification languages, target artifacts, and lifecycle assumptions. This fragmentation makes it difficult for practitioners to compare possible approaches systematically and choose a mechanism suited to their regulatory context \cite{A033}, a gap directly addressed by our mechanism taxonomy and mechanism-link matrix in Section~6 of the main article.

\subsubsection{Input and Data Constraints ($n=38$; 20.5\%)}
\textit{Incomplete Information ($n=23$; 12.4\%).} Even when source artifacts can be parsed, compliance checkers must frequently reason over missing facts, noisy logs, or underspecified and conflicting norms \cite{A002,A011,A033,A102}. Without explicit traceability links between legal rules and system elements, for example, an analyzer cannot determine with certainty whether a process change causes non-compliance or merely removes redundant controls \cite{A003}. Uncertainty-aware state tracking and partial-information reasoning are used to keep assessments sound under incomplete inputs \cite{A011,A033}.

\textit{Scarce Training Data ($n=16$; 8.6\%).} Supervised machine-learning and NLP checkers depend heavily on expert-annotated legal datasets---such as DPAs or privacy policies labeled clause by clause for each regulatory provision---which are expensive and scarce in practice \cite{A001,A006,A009}. This bottleneck is compounded by overlapping, hierarchical compliance labels that make manual annotation inconsistent and degrade classifier generalization \cite{A106,A118}. Weak supervision, transfer learning, and few-shot LLM grounding are increasingly used to reduce dependence on large labeled datasets \cite{A010,A120,A149}.

\subsubsection{Governance and Confidentiality Barriers ($n=20$; 10.8\%)}
\textit{Cross-Actor Governance Coordination ($n=16$; 8.6\%).} Compliance responsibilities are often split across internal silos, supply-chain partners, and mismatched engineering timelines \cite{A066,A130,A181}. Inconsistent regulatory guidance often leaves organizations facing a fragmented ``Tower of Babel'' of incompatible compliance formats \cite{A007}. Similarly, divergent interpretations between development teams and certification authorities trigger costly milestone rework \cite{A022}, while legal contracts evolve on separate lifecycles from operational business processes \cite{A031}. Shared accountability models (such as machine-readable ROPAs \cite{A007}) and federated compliance protocols \cite{A165,A166} help coordinate oversight across actors.

\textit{Confidential Evidence-Sharing Barriers ($n=4$; 2.2\%).} Distinct from regulatory personal-data protection, trade-secret and intellectual-property concerns prevent mutually distrustful partners from disclosing internal process models, architectures, or execution logs for cross-organizational auditing \cite{A157,A163,A165,A166}. Together with \textit{Distributed Personal-Data Privacy Risks} ($n=6$, Section~\ref{app:rq2-drivers}), \textit{Opaque Data-Driven Systems} ($n=2$), and the \textit{Verification Disclosure Dilemma} ($n=1$, below), this creates a tension between verifiable inspection and non-disclosure, motivating encrypted auditing, federated protocols, secure multiparty computation (MPC), and zero-knowledge proofs \cite{A012,A053,A111,A157,A182}.

\textit{Verification Disclosure Dilemma ($n=1$; 0.5\%).} Public transparency and oversight mandates can require organizations or regulators to disclose automated compliance-checking logic and enforcement thresholds. However, exposing these verification methods can enable strategic circumvention and weaken enforcement effectiveness, creating a direct tension between algorithmic transparency and compliance integrity \cite{A182}.

\textit{Rigid Enforcement Discretion ($n=1$; 0.5\%).} Immediate, inflexible software enforcement of regulatory rules can introduce ``ruleish'' brittleness that removes human judgment from compliance decisions. Leaving no room for legitimate contextual deviation, proportionality, or underlying legal values motivates design-time assistance and auditable human-in-the-loop oversight over purely autonomous hard-coding \cite{A148}.

\section{Complete Lists of Mechanisms, Practices, Applicability Criteria, and Compliance Evidence (RQ3)}
\label{app:rq3}

\subsection{Individual Compliance-Automation Mechanisms (RQ3.1)}
Table~\ref{tab:app-taxonomy-codes} summarizes the 16 coded theme groups and 42 mechanisms across the four atomic taxonomy dimensions; in the remainder of this subsection we document individually all 42 \textit{Mechanism} codes identified across 181 studies (97.8\%).

\begin{table}[t]
\centering
\caption{Coded Theme Groups and Mechanisms in the RQ3.1 Taxonomy ($N = 185$)}
\label{tab:app-taxonomy-codes}
\scriptsize
\setlength{\tabcolsep}{2.8pt}
\begin{tabularx}{\textwidth}{@{}L{1.95cm} L{2.75cm} Y L{1.95cm} C{1.05cm}@{}}
\toprule
\textbf{Dimension} & \textbf{Coded Theme} & \textbf{Mechanisms ($n$)} & \textbf{Articles Referenced} & \textbf{Total (\%)} \\
\midrule
\multirow{3}{1.95cm}{Symbolic Modeling\\(145; 78.4\%)} & Model-Based Formal Verification & Semantic rule inference (77); model-based verification (69); model-driven artifact generation (55). & \cite{A002,A012,A017,A022,A034} & 121 (65.4\%) \\
\addlinespace[1.5pt]
 & Normative Knowledge Formalization & Formal rule specification (88); linguistic information extraction (41); machine-readable accountability modeling (14); qualitative concept modeling (6); case-linked legal retrieval (1); legislative reference markup (1). & \cite{A001,A003,A006,A007,A018,A061} & 117 (63.2\%) \\
\addlinespace[1.5pt]
 & Embedded Design-Document Verification & Embed semantic verification models inside editable CAD/design documents (1). & \cite{A139} & 1 (0.5\%) \\
\midrule
\multirow{3}{1.95cm}{Analytical Assessment\\(92; 49.7\%)} & Compliance Finding Diagnosis & Similarity-based scoring (45); schema-based assessment (20); automated diagnostic planning (1); multi-factor rights-impact modeling (1). & \cite{A004,A006,A024,A034,A140} & 62 (33.5\%) \\
\addlinespace[1.5pt]
 & Learned Compliance Assistance & Supervised compliance classification (38); hybrid learned and rule-based analysis (37); LLM compliance assistance (35); grounded explainable AI (23); parser-guided query repair (1). & \cite{A001,A003,A009,A014,A179} & 62 (33.5\%) \\
\addlinespace[1.5pt]
 & Crowdsourced Multidisciplinary Verification & Collaborative multi-role modeling, testing, and review across legal/engineering teams (1). & \cite{A058} & 1 (0.5\%) \\
\midrule
\multirow{4}{1.95cm}{Behavioral Verification\\(105; 56.8\%)} & Behavioral Conformance Checking & Process-mining conformance (29); execution-trace monitoring (28); structural pattern detection (23). & \cite{A002,A005,A012,A033,A036} & 57 (30.8\%) \\
\addlinespace[1.5pt]
 & Constructive Compliance Enforcement & Compliance refinement enforcement (42); cost-risk control optimization (1). & \cite{A002,A016,A034,A080,A147} & 43 (23.2\%) \\
\addlinespace[1.5pt]
 & Policy-to-Behavior Consistency & Program compliance analysis (23); policy-to-code mapping (16). & \cite{A004,A019,A041,A059,A094} & 31 (16.8\%) \\
\addlinespace[1.5pt]
 & Compliance Test Generation & Automated test-case generation (6); adversary control simulation (1). & \cite{A002,A004,A112,A155,A181} & 7 (3.8\%) \\
\midrule
\multirow{6}{1.95cm}{Operational Assurance\\(65; 35.1\%)} & Computational Tractability & Verification reduction (36); selective importance verification (1). & \cite{A006,A011,A042,A061,A076} & 37 (20.0\%) \\
\addlinespace[1.5pt]
 & Cryptographic Ledger Auditing & Distributed-ledger audit trails, smart-contract logging, encrypted storage (21). & \cite{A015,A040,A058,A111,A141} & 21 (11.4\%) \\
\addlinespace[1.5pt]
 & Toolchain Portability & CI/CD continuous compliance (9); dataflow compliance composition (2). & \cite{A022,A089,A120,A131,A160} & 11 (5.9\%) \\
\addlinespace[1.5pt]
 & Change-Aware Asset Reuse & Change-aware proof reuse (7); requirement-version comparison (2). & \cite{A003,A022,A049,A159,A178} & 9 (4.9\%) \\
\addlinespace[1.5pt]
 & Confidential Cross-Party Verification & Coordinated cross-organizational compliance (5); proof cost-privacy optimization (1); multiparty split-secret verification (1). & \cite{A111,A117,A157,A165,A182} & 7 (3.8\%) \\
\addlinespace[1.5pt]
 & Qualified Assurance Reliability & Multi-model judgment aggregation (3); multi-agent assessment reconciliation (1); verifier threshold voting (1). & \cite{A014,A076,A125,A126,A146} & 5 (2.7\%) \\
\bottomrule
\end{tabularx}
\end{table}

\subsubsection{Symbolic Modeling ($n=145$; 78.4\%)}
Symbolic modeling constitutes the largest dimension in the corpus, capturing ten mechanisms that formalize normative knowledge, verify structured system blueprints, and compile designs into executable verification queries and code. Three mechanisms belong to \textit{Model-Based Formal Verification} ($n=121$; 65.4\%):

\textit{Semantic Rule Inference ($n=77$; 41.6\%).} Deductive engines derive compliance verdicts from executable rules, domain facts, ontologies, or semantic graphs. Realizations span Description Logic axioms for process-assessment standards, OWL2 subsumption ($BP \sqsubseteq CPS$), logic programming, SPARQL/SHACL queries, and three-valued fixed-point evaluation over cyclic legal references \cite{A001,A002,A007,A024,A061,A077,A138}.

\textit{Model-Based Verification ($n=69$; 37.3\%).} Formal and semi-formal engineering models---such as BPMN diagrams, Petri nets, UML/SPEM~2.0 processes, feature-tree process lines, and safety metamodels---are analyzed directly to verify compliance properties or constrain valid process configurations \cite{A002,A004,A013,A017,A034,A042,A090}.

\textit{Model-Driven Artifact Generation ($n=55$; 29.7\%).} Model transformations compile high-level legal, graphical, or platform-independent specifications into executable verification queries and enforcement code. Typical pipelines translate SPEM~2.0 models into formal ontologies, convert timed Petri nets or BPMN diagrams into LTL/PLTL model-checker inputs, or generate executable XACML and consent-enforcement code \cite{A002,A012,A016,A022,A026,A034,A131}.

Six further mechanisms belong to \textit{Normative Knowledge Formalization} ($n=117$; 63.2\%):

\textit{Formal Rule Specification ($n=88$; 47.6\%).} As the single most prevalent mechanism in the entire corpus, formal specification encodes regulatory obligations, permissions, prohibitions, and temporal bounds in structured languages---including Formal Contract Logic, Defeasible Deontic Logic, LTL/PLTL, OWL2/SHACL, Prolog, JsonLogic, and Rego \cite{A002,A003,A004,A006,A009,A031,A092}.

\textit{Linguistic Information Extraction ($n=41$; 22.2\%).} Parsing pipelines, semantic-frame templates, legal dictionaries, and entity normalizers extract compliance-relevant actors, rights, obligations, and data practices from unstructured natural language. For example, DPA checkers normalize company names into standardized \texttt{PROCESSOR} and \texttt{CONTROLLER} roles and parse expected verb frames to locate missing clauses \cite{A001,A006,A018,A052,A059}.

\textit{Machine-Readable Accountability Modeling ($n=14$; 7.6\%).} Semantic vocabularies and enterprise architecture frameworks expose organizational accountability information in standardized, queryable formats, such as conceptual GDPR DPA models, machine-readable Records of Processing Activities (ROPAs), and certification evidence graphs \cite{A006,A007,A022,A034,A090}.

\textit{Qualitative Concept Modeling ($n=6$; 3.2\%).} Several studies apply structured qualitative coding---including protocol coding, hypothesis coding, and inductive thematic subcoding---to legal texts or LLM rationales to construct and validate domain metadata models and extraction rules \cite{A018,A055,A090,A108,A118,A144}.

\textit{Case-Linked Legal Retrieval ($n=1$; 0.5\%).} A legal knowledge-graph mechanism retrieves case-specific legislation alongside relevant prior decisions to reduce interpretive ambiguity during compliance analysis \cite{A061}.

\textit{Legislative Reference Markup ($n=1$; 0.5\%).} Structured regulatory markup methods map internal and external cross-references across regulations and tag structural and semantic metadata in standardized formats such as Akoma Ntoso to support linkage and regulatory change tracking \cite{A178}.

One standalone mechanism bridges design authoring and formal modeling directly:

\textit{Embedded Design-Document Verification ($n=1$; 0.5\%).} Instead of maintaining separate verification files, this mechanism embeds domain-structured semantic model fragments (such as railML infrastructure and interlocking specifications) directly inside editable CAD design-document extension dictionaries so one shared design file serves both human drafting and automated analysis \cite{A139}.

\subsubsection{Analytical Assessment ($n=92$; 49.7\%)}
Analytical assessment spans ten mechanisms that score compliance quantitatively, apply machine learning and LLMs to unstructured artifacts, diagnose defects, or coordinate multidisciplinary human review. Four mechanisms belong to \textit{Compliance Finding Diagnosis} ($n=62$; 33.5\%):

\textit{Similarity-Based Scoring ($n=45$; 24.3\%).} Scoring mechanisms evaluate conformance by computing semantic similarity, thresholded clause matching, coverage percentages, or weighted deviation costs between regulatory criteria and target documents or process enactments \cite{A001,A002,A006,A010,A021,A149}.

\textit{Schema-Based Assessment ($n=20$; 10.8\%).} Requirements are encoded as structured questionnaires, peer-review checklists, or decision schemas whose supplied answers determine conformance or guide compliant choices---such as DO-178C verification checklists and developer license-selection questionnaires \cite{A004,A005,A007,A034,A055,A061}.

\textit{Automated Diagnostic Planning ($n=1$; 0.5\%).} This mechanism formulates process paths and temporal compliance constraints as a cost-optimal AI planning problem, solving it to pinpoint violation-causing activities and compute minimum-cost repair paths \cite{A140}.

\textit{Multi-Factor Rights-Impact Modeling ($n=1$; 0.5\%).} Adapting multi-determinant risk models (combining hazard, exposure, vulnerability, and response drivers), this approach estimates regulatory risk magnitude and detriment severity for AI fundamental-rights impact assessments \cite{A024}.

Five mechanisms belong to \textit{Learned Compliance Assistance} ($n=62$; 33.5\%):

\textit{Supervised Compliance Classification ($n=38$; 20.5\%).} Trained statistical and neural classifiers---ranging from SVM and random forests over SBERT embeddings to fine-tuned BERT, T5, and few-shot SetFit models---predict provision satisfaction, unfair contract clauses, risk levels, or operational anomalies \cite{A001,A006,A009,A018,A029,A118}.

\textit{Hybrid Learned and Rule-Based Analysis ($n=37$; 20.0\%).} Hybrid pipelines combine statistical prediction, NLP extraction, or LLMs with explicit regulatory rules, ontologies, or deterministic delta algorithms---mitigating pure black-box opacity while reducing manual formalization effort \cite{A001,A003,A009,A010,A059,A131}.

\textit{LLM Compliance Assistance ($n=35$; 18.9\%).} Pre-trained and generative language models assist with clause completeness checking, process-change deviation analysis, query generation, test creation, and automated policy or code repair using task-specific prompts and retrieval context \cite{A001,A003,A005,A010,A014,A131}.

\textit{Grounded Explainable AI ($n=23$; 12.4\%).} To counter hallucinations and opaque neural outputs, grounding and explainability mechanisms constrain models with controlled vocabularies, retrieve supporting regulatory passages, attribute verdicts to exact text spans, or adapt pre-trained models through task-specific fine-tuning \cite{A001,A003,A009,A014,A107,A110}.

\textit{Parser-Guided Query Repair ($n=1$; 0.5\%).} When an LLM generates syntactically invalid compliance queries (such as malformed SPARQL), an automated self-correction loop feeds parser diagnostics back into the model to regenerate valid queries iteratively \cite{A179}.

One standalone human-centered mechanism complements automated assessment:

\textit{Crowdsourced Multidisciplinary Verification ($n=1$; 0.5\%).} Instead of relying on a single analyst or tool, this workflow coordinates users, legal experts, developers, formal-methods specialists, and test engineers collaboratively to model properties, test artifacts, and iteratively evaluate smart-contract compliance \cite{A058}.

\subsubsection{Behavioral Verification ($n=105$; 56.8\%)}
Behavioral verification covers nine mechanisms that evaluate observed traces, inspect program behavior, actively enforce compliant execution, or generate compliance test suites. Three mechanisms belong to \textit{Behavioral Conformance Checking} ($n=57$; 30.8\%):

\textit{Process-Mining Conformance ($n=29$; 15.7\%).} Post-hoc auditing techniques discover actual process models (such as Petri nets) from system event logs and align recorded executions against normative reference models like CMMI-DEV or regulatory workflows \cite{A002,A020,A033,A050,A092}.

\textit{Execution-Trace Monitoring ($n=28$; 15.1\%).} Online monitors evaluate live event streams and state transitions as software executes---triggering compliance checks on document updates, evaluating temporal rules in real time, or sampling prospective continuations to predict impending violations \cite{A002,A028,A033,A036,A141}.

\textit{Structural Pattern Detection ($n=23$; 12.4\%).} Graph and pattern analyzers represent dependency chains, system data flows, or compliance rules as structural graphs and match prohibited patterns---such as traversing root-to-leaf license dependency trees or checking security-labeled System Dependency Graphs \cite{A005,A012,A046,A097,A104}.

Two mechanisms belong to \textit{Constructive Compliance Enforcement} ($n=43$; 23.2\%):

\textit{Compliance Refinement Enforcement ($n=42$; 22.7\%).} Constructive approaches embed compliance into system designs or actively enforce it during operation. Examples include preventive compliance-by-design fragments, incremental Abstract State Machine model refinement, automated process repair, runtime access blocking, and infrastructure-as-code remediation \cite{A002,A012,A016,A034,A036,A080,A131,A141}.

\textit{Cost-Risk Control Optimization ($n=1$; 0.5\%).} Genetic optimization searches combinations of missing compliance countermeasures against an ontology gold standard to synthesize control portfolios balancing implementation cost against target residual risk \cite{A147}.

Two mechanisms belong to \textit{Policy-to-Behavior Consistency} ($n=31$; 16.8\%):

\textit{Program Compliance Analysis ($n=23$; 12.4\%).} Static and dynamic code analyzers inspect source code, compiled binaries, and API interfaces directly---such as checking MISRA~C:2012 coding standards via static analysis or tracking sensitive data flows across application calls \cite{A004,A019,A049,A059,A103}.

\textit{Policy-to-Code Mapping ($n=16$; 8.6\%).} Bridging legal text and software implementation, these mechanisms map declared privacy-policy statements onto code permissions, API calls, and observed network traffic to uncover undisclosed data collection or sharing \cite{A019,A023,A041,A059,A094}.

Two mechanisms belong to \textit{Compliance Test Generation} ($n=7$; 3.8\%):

\textit{Automated Test-Case Generation ($n=6$; 3.2\%).} Model checkers, simulation generators, and AI routines synthesize executable compliance test suites directly from formal requirements or system models so regulatory properties can be verified dynamically during testing \cite{A002,A004,A006,A112,A135,A155}.

\textit{Adversary Control Simulation ($n=1$; 0.5\%).} Automated red-teaming tools (such as MITRE Caldera) execute adversary-simulation scenarios inside compliance engines to validate that security-hardening and regulatory controls hold under realistic attack conditions \cite{A181}.

\subsubsection{Operational Assurance ($n=65$; 35.1\%)}
Operational assurance spans thirteen mechanisms designed to keep compliance checking scalable, tamper-evident, pipeline-integrated, change-resilient, confidential across parties, and consensus-verified. Two mechanisms belong to \textit{Computational Tractability} ($n=37$; 20.0\%):

\textit{Verification Reduction ($n=36$; 19.5\%).} Optimization routines reduce computational overhead through predicate-similarity pre-filtering, BPMN state-space reduction, shared-prefix exploration, precomputation, and parallel execution of independent checks \cite{A006,A011,A017,A042,A061}.

\textit{Selective Importance Verification ($n=1$; 0.5\%).} A threshold filter compares a stakeholder-assigned importance weight for each operational action against a verifier threshold, executing compliance checks only when operation criticality meets that cutoff \cite{A076}.

One standalone mechanism provides tamper-evident audit continuity:

\textit{Cryptographic Ledger Auditing ($n=21$; 11.4\%).} Distributed ledgers, smart-contract rule opcodes, and protected off-chain storage certify compliance records such as ROPAs and record provider operations on user data in tamper-evident audit trails \cite{A007,A015,A040,A058,A111,A141}.

Two mechanisms belong to \textit{Toolchain Portability} ($n=11$; 5.9\%):

\textit{CI/CD Continuous Compliance ($n=9$; 4.9\%).} Delivery-integrated pipelines embed automated compliance checks, static code analysis, and certification evidence reporting directly into continuous build and release workflows \cite{A022,A120,A122,A131,A181}.

\textit{Dataflow Compliance Composition ($n=2$; 1.1\%).} Low-code mashup frameworks allow engineers to assemble modular data-extraction and processing pipes that retrieve live operational facts and evaluate compliance rules visually across heterogeneous tools \cite{A089,A160}.

Two mechanisms belong to \textit{Change-Aware Asset Reuse} ($n=9$; 4.9\%):

\textit{Change-Aware Proof Reuse ($n=7$; 3.8\%).} Dependency-tracking frameworks trace how requirement or model updates propagate through traceability links and formal axioms so unaffected compliance proofs can be reused instead of re-executed from scratch \cite{A022,A049,A062,A159,A165}.

\textit{Requirement-Version Comparison ($n=2$; 1.1\%).} Structural differencing algorithms traverse versioned regulatory texts or formalized specifications to compute typed additions, deletions, and temporal modifications prior to change-impact checking \cite{A003,A178}.

Three mechanisms belong to \textit{Confidential Cross-Party Verification} ($n=7$; 3.8\%):

\textit{Coordinated Cross-Organizational Compliance ($n=5$; 2.7\%).} Multi-party protocols verify compliance across independent organizations through global-to-local assertion decomposition, multi-blockchain relay coordination, or collective cryptographic attestation gates \cite{A117,A157,A163,A165,A166}.

\textit{Proof Cost-Privacy Optimization ($n=1$; 0.5\%).} Constrained multi-objective optimization (combining integer linear programming, Pareto discovery, and simulated annealing) selects and parameterizes cryptographic proof configurations to balance verification latency against disclosure risk \cite{A111}.

\textit{Multiparty Split-Secret Verification ($n=1$; 0.5\%).} Secure multiparty computation enables mutually distrustful parties holding separate private records to evaluate an agreed compliance function jointly without exposing their raw inputs to one another \cite{A182}.

Three mechanisms belong to \textit{Qualified Assurance Reliability} ($n=5$; 2.7\%):

\textit{Multi-Model Judgment Aggregation ($n=3$; 1.6\%).} Ensemble pipelines fuse independent binary or ordinal verdicts from multiple classifiers or LLMs via confidence-weighted majority voting or iterative consensus estimation \cite{A125,A126,A146}.

\textit{Multi-Agent Assessment Reconciliation ($n=1$; 0.5\%).} Specialized AI agents evaluate target requirements independently and reconcile conflicting reports through structured discrepancy detection and cross-agent feedback before emitting a consolidated verdict \cite{A014}.

\textit{Verifier Threshold Voting ($n=1$; 0.5\%).} Voting smart contracts aggregate binary violation assessments from independent third-party verifiers and trigger non-compliance actions only when votes exceed a predefined acceptance threshold \cite{A076}.

\subsection{Complete Best and Bad Adoption Practices (RQ3.2)}
Tables~\ref{tab:app-best-practices} and~\ref{tab:app-bad-practices} list individually all 38 best practices and all 5 bad practices coded across 120 studies (64.9\%).

{\scriptsize
\setlength{\tabcolsep}{3pt}
\setlength{\LTcapwidth}{\textwidth}
\begin{longtable}{@{}C{0.45cm} L{2.95cm} L{5.35cm} L{3.15cm} C{0.75cm}@{}}
\caption{Complete List of Best Practices in Automated Compliance Verification (RQ3.2; All 38 Best Practices)}
\label{tab:app-best-practices} \\
\toprule
\textbf{No.} & \textbf{Best Practice} & \textbf{Description} & \textbf{Articles Referenced} & \textbf{Total} \\
\midrule
\endfirsthead
\multicolumn{5}{l}{\footnotesize\emph{Table~\ref{tab:app-best-practices} (continued): Best Practices in Automated Compliance Verification (RQ3.2)}} \\[2pt]
\midrule
No. & Best Practice & Description & Articles Referenced & Total \\
\midrule
\endhead
\toprule
\multicolumn{5}{r}{\footnotesize\emph{Continued on next page}} \\
\endfoot
\bottomrule
\endlastfoot
1 & Retain Human Oversight & Use compliance tools to support instead of replace human review, enabling analysts to refine and adjudicate verdicts. & \cite{A001,A006,A009,A014,A018,A021,A038,A049,A052,A054,A055,A062,A074,A078,A086,A093,A095,A098} (rep.) & 38 \\
\addlinespace[1.5pt]
2 & Involve Legal Experts & Engage qualified legal specialists to interpret regulations and validate formal compliance models and criteria. & \cite{A001,A002,A006,A009,A014,A015,A018,A034,A044,A051,A052,A053,A054,A055,A058,A061,A065,A067} (rep.) & 34 \\
\addlinespace[1.5pt]
3 & Calibrate Application Priorities & Calibrate thresholds, recall/precision priorities, and adaptation modes to application-specific error consequences. & \cite{A001,A006,A009,A015,A021,A049,A080,A082,A098,A102,A107,A114,A118,A126,A128,A131,A136,A141} (rep.) & 26 \\
\addlinespace[1.5pt]
4 & Reuse Established Resources & Ground compliance vocabularies in upper ontologies, standards taxonomies, and validated domain models instead of building anew. & \cite{A002,A005,A006,A007,A010,A018,A022,A045,A052,A053,A061,A091,A093,A095,A100,A118,A119,A125} (rep.) & 23 \\
\addlinespace[1.5pt]
5 & Review Compliance Mappings & Have independent reviewers inspect annotations and mappings and resolve discrepancies via structured adjudication. & \cite{A001,A006,A010,A014,A018,A034,A049,A055,A058,A070,A083,A090,A100,A103,A118,A129,A131,A148} (rep.) & 23 \\
\addlinespace[1.5pt]
6 & Establish Annotation Guidelines & Define explicit modeling and labeling conventions to ensure consistent rule authoring and dataset creation. & \cite{A001,A004,A006,A007,A013,A034,A049,A052,A055,A066,A072,A090,A100,A108,A133,A152,A158,A161} (rep.) & 19 \\
\addlinespace[1.5pt]
7 & Preserve Interdependent Rules & Link, reuse, and jointly validate interdependent legal clauses without duplicating or flattening their semantics. & \cite{A003,A014,A016,A028,A031,A042,A061,A066,A083,A091,A097,A100,A115,A119,A151,A158,A160,A182} & 18 \\
\addlinespace[1.5pt]
8 & Corroborate Complementary Checks & Corroborate partial automated signals with complementary verification methods or independent evidence before relying on verdicts. & \cite{A002,A004,A005,A049,A093,A098,A103,A118,A128,A131,A139,A141,A162,A173,A184} & 15 \\
\addlinespace[1.5pt]
9 & Preserve Interpretive Context & Choose sentence, passage, or document-chunk units that retain legal context instead of imposing arbitrary splits. & \cite{A010,A014,A015,A021,A057,A078,A107,A108,A134,A146,A149,A162,A179} & 13 \\
\addlinespace[1.5pt]
10 & Provide Interpretable Models & Present formal compliance models via natural-language glosses or configurable views comprehensible to stakeholders. & \cite{A002,A013,A034,A065,A067,A090,A097,A099,A100,A116,A119,A139,A160} & 13 \\
\addlinespace[1.5pt]
11 & Tune Structured LLM Prompts & Configure LLM prompts with explicit legal roles, rubrics, and domain terminology refined via task feedback. & \cite{A014,A055,A078,A086,A102,A128,A146,A153,A176,A179} & 10 \\
\addlinespace[1.5pt]
12 & Align with Existing Methods & Integrate automated compliance checks directly into existing organizational assessment and engineering workflows. & \cite{A002,A007,A020,A022,A024,A091,A099,A134,A160} & 9 \\
\addlinespace[1.5pt]
13 & Use Independent Annotators & Engage third-party annotators separate from tool authors to mitigate confirmation and labeling bias. & \cite{A001,A003,A006,A055,A102,A108,A118,A169,A179} & 9 \\
\addlinespace[1.5pt]
14 & Balance Training Classes & Address class imbalance in compliance training datasets so rare regulatory obligations are reliably detected. & \cite{A001,A018,A057,A072,A103,A108,A118,A161} & 8 \\
\addlinespace[1.5pt]
15 & Enrich Matching Text with Lexical Alternatives & Extend compliance-matching text with synonyms and related terms to recognize semantically equivalent legal phrasing. & \cite{A006,A018,A052,A144,A146} & 5 \\
\addlinespace[1.5pt]
16 & Prepare Model Features and Targets & Select input feature transformations suited to the model architecture and verify the source-stated learning target. & \cite{A009,A118,A129,A145,A169} & 5 \\
\addlinespace[1.5pt]
17 & Assign Accountable Governance Roles & Assign explicit ownership, execution responsibilities, and decision rights across compliance-automation stakeholders. & \cite{A122,A130,A160,A181} & 4 \\
\addlinespace[1.5pt]
18 & Train Teams on Compliance Toolchains & Invest in dedicated training on formal verification and compliance tool suites to overcome initial adoption learning curves. & \cite{A004,A051,A083,A100} & 4 \\
\addlinespace[1.5pt]
19 & Constrain Generated Representations & Restrict generated outputs to explicitly permitted constructs, schemas, or uncertainty conventions to prevent invalid syntax. & \cite{A003,A153,A179} & 3 \\
\addlinespace[1.5pt]
20 & Decompose Work into Focused Microtasks & Break compliance interpretation into small microtasks that reduce the specialist expertise required from each contributor. & \cite{A002,A063,A147} & 3 \\
\addlinespace[1.5pt]
21 & Label Processing Activities with Legal Basis & Associate controller or processor activity descriptions with their applicable legal basis to document processing lawfulness. & \cite{A061,A091,A099} & 3 \\
\addlinespace[1.5pt]
22 & Pilot Model Choices on Target Data & Run preliminary experiments on target compliance datasets to evaluate possible feature extractors and classifiers before adoption. & \cite{A018,A118,A129} & 3 \\
\addlinespace[1.5pt]
23 & Synchronize Constraints with Model Tailoring & Keep formal constraints aligned with process-model tailoring by resolving variability and updating rules affected by removed elements. & \cite{A002,A067,A100} & 3 \\
\addlinespace[1.5pt]
24 & Use Analysis Feedback to Improve Disclosures & Feed automated software data-processing findings back to developers to close omissions and inconsistencies in privacy disclosures. & \cite{A019,A041,A059} & 3 \\
\addlinespace[1.5pt]
25 & Permit Domain Values Within Fixed Schemas & Enforce fixed property names and types for compliance checking while permitting user-supplied domain values such as enumerations. & \cite{A013,A090} & 2 \\
\addlinespace[1.5pt]
26 & Precompute Stable Policy Reasoning Steps & Precompute normalization, vocabulary closure, or interval preprocessing for stable policies so online checks reuse precomputed structures. & \cite{A061,A077} & 2 \\
\addlinespace[1.5pt]
27 & Separate Independent Monitors from Target Logic & Decouple externally observable monitors from target logic for independent checking, reserving white-box hooks for internal properties. & \cite{A058,A082} & 2 \\
\addlinespace[1.5pt]
28 & Specify Quantifiable Requirements with Tolerances & Formulate compliance and safety requirements in measurable terms with explicit tolerances for unambiguous formal checking. & \cite{A004,A169} & 2 \\
\addlinespace[1.5pt]
29 & Translate Legal Rights into Operational Obligations & Interpret regulatory rights and powers as corresponding obligations or prohibitions before encoding verification rules. & \cite{A054,A144} & 2 \\
\addlinespace[1.5pt]
30 & Account for Execution-Environment Differences & Account for platform discrepancies (such as floating-point behavior) between target execution environments and verification testbeds. & \cite{A112} & 1 \\
\addlinespace[1.5pt]
31 & Augment Training Queries Without Changing Meaning & Expand compliance-query training data with semantically equivalent phrasings while preserving target formal-query intent. & \cite{A179} & 1 \\
\addlinespace[1.5pt]
32 & Calibrate Event Logging with Domain Experts & Set monitoring and event-logging frequencies with domain experts based on requirement semantics and stakeholder risk appetite. & \cite{A141} & 1 \\
\addlinespace[1.5pt]
33 & Derive Independent Expected Test Outcomes & Compute expected verification outcomes from an independent reference theory instead of the model or implementation under test. & \cite{A112} & 1 \\
\addlinespace[1.5pt]
34 & Disclose Compliance-Tool Coverage Limits & Explain supported standards, criteria, checking methods, and blind spots so users recognize unverified cases requiring manual review. & \cite{A093} & 1 \\
\addlinespace[1.5pt]
35 & Govern Auditable Time-Bound Exceptions & Require compliance exceptions or waivers to be authorized, risk-assessed, time-limited, and retained as traceable audit evidence. & \cite{A181} & 1 \\
\addlinespace[1.5pt]
36 & Segment Audit Logs to Bound Verification Time & Partition audit logs into bounded files or time windows so integrity verification remains within operational latency budgets. & \cite{A141} & 1 \\
\addlinespace[1.5pt]
37 & Separate Compliance Snapshots from Mutable Data & Keep recorded compliance snapshots distinct from mutable operational data so audit records survive subsequent dataset updates. & \cite{A047} & 1 \\
\addlinespace[1.5pt]
38 & Track Evolving Data-Collection Interfaces & Monitor platform permissions, APIs, and software interfaces continuously so compliance analyses track evolving data-collection paths. & \cite{A103} & 1 \\
\end{longtable}
}

\begin{table}[t]
\centering
\caption{Documented Bad Practices in Automated Compliance Verification (RQ3.2; All 5 Bad Practices)}
\label{tab:app-bad-practices}
\scriptsize
\setlength{\tabcolsep}{3.5pt}
\begin{tabularx}{\textwidth}{@{}C{0.5cm} L{3.3cm} Y L{2.8cm} C{0.85cm}@{}}
\toprule
\textbf{No.} & \textbf{Bad Practice} & \textbf{Description} & \textbf{Articles Referenced} & \textbf{Total} \\
\midrule
1 & Manual Compliance Synchronization & Manually creating or synchronizing compliance rules, facts, policies, and enforcement mechanisms without assured consistency, causing error-prone drift. & \cite{A004,A026,A064,A087,A096,A119,A130,A141,A151} & 9 \\
\addlinespace[1.5pt]
2 & Semantic Text Augmentation Distortion & Applying automated text augmentation to legal training datasets in ways that corrupt sensitive legal terminology, modal obligation phrasing, or word co-occurrences. & \cite{A001} & 1 \\
\addlinespace[1.5pt]
3 & Tacit Consent Reliance & Treating passive app usage as valid consent for cross-border personal-data transfers where explicit, informed affirmative consent is legally required. & \cite{A023} & 1 \\
\addlinespace[1.5pt]
4 & Unvalidated Internal Verification Signals & Specifying formal verification properties over unvalidated internal model signals, allowing defective triggers to satisfy properties vacuously and conceal faults. & \cite{A049} & 1 \\
\addlinespace[1.5pt]
5 & Unconstrained Process Tailoring & Selectively omitting activities or tailoring regulated reference processes without checking compliance constraints and project context, risking standards violations. & \cite{A154} & 1 \\
\bottomrule
\end{tabularx}
\end{table}

\subsection{Complete Preconditions, Limitations, and Maturity Indicators (RQ3.4--RQ3.6)}
Tables~\ref{tab:app-preconditions}--\ref{tab:app-maturity} list individually all 13 preconditions (153 studies), all 12 limitations (179 studies), and all 5 non-exclusive maturity indicators (161 studies).

\begin{table}[t]
\centering
\caption{Preconditions Required for Applying Compliance-Automation Mechanisms (RQ3.4; All 13 Preconditions, $N = 185$)}
\label{tab:app-preconditions}
\scriptsize
\setlength{\tabcolsep}{3.5pt}
\begin{tabularx}{\textwidth}{@{}L{2.6cm} Y L{2.6cm} C{1.3cm}@{}}
\toprule
\textbf{Precondition Category} & \textbf{Applicability Requirement} & \textbf{Representative Articles} & \textbf{Total (\%)} \\
\midrule
Prepared Input Evidence & Available artifacts or observations with required format, preprocessing, context, or runtime observability. & \cite{A002,A005,A006,A022,A033,A052,A059,A092} & 75 (40.5\%) \\
\addlinespace[1.5pt]
Grounded Compliance Specifications & Formalized rules, ontologies, vocabularies, or semantic mappings linking norms to target behavior. & \cite{A006,A013,A022,A031,A050,A061,A103} & 56 (30.3\%) \\
\addlinespace[1.5pt]
Domain Transfer Readiness & Compatible domain structure and adaptation resources (legal expertise, tuned features, or parameters). & \cite{A004,A006,A010,A022,A034,A052,A065} & 36 (19.5\%) \\
\addlinespace[1.5pt]
Admissible Formal Inputs & Formal models or rules satisfying consistency, logic-fragment, safety, or execution-bound restrictions. & \cite{A003,A011,A028,A031,A048,A077,A079,A092} & 33 (17.8\%) \\
\addlinespace[1.5pt]
Faithful System Models & Process or system models faithfully capturing required operational semantics in tool-compatible form. & \cite{A002,A016,A017,A042,A049,A061,A064,A092} & 30 (16.2\%) \\
\addlinespace[1.5pt]
Labeled Training Datasets & Adequate annotated datasets or ground-truth benchmarks for supervised learning or validation. & \cite{A001,A006,A009,A010,A018,A072,A106,A118} & 28 (15.1\%) \\
\addlinespace[1.5pt]
Distributed Exchange Protocols & Architecture-specific credentials, registration, and interoperable protocols across distributed actors. & \cite{A007,A025,A040,A053,A076,A113,A117,A121,A122,A172} & 10 (5.4\%) \\
\addlinespace[1.5pt]
Institutional Lifecycle Integration & Embedding checks within software lifecycle stages, multi-stream workflows, or institutional governance. & \cite{A007,A016,A022,A030,A118,A135,A157,A162,A184} & 9 (4.9\%) \\
\addlinespace[1.5pt]
Admissible Statistical Assumptions & Valid statistical and distributional assumptions required for probabilistic compliance estimation. & \cite{A175} & 1 (0.5\%) \\
\addlinespace[1.5pt]
Configured Policy-Automation Infrastructure & Operational policy-as-code and evidence-collection infrastructure configured across delivery workflows. & \cite{A181} & 1 (0.5\%) \\
\addlinespace[1.5pt]
External Commitment-to-Reality Binding & External attestation binding cryptographically committed private inputs to actual systems or events. & \cite{A182} & 1 (0.5\%) \\
\addlinespace[1.5pt]
Isolated Log-Key Custody & Protected, isolated custody of cryptographic keys used to authenticate and verify runtime audit logs. & \cite{A141} & 1 (0.5\%) \\
\addlinespace[1.5pt]
Tool Qualification for Certification Credit & Independent verification or formal tool qualification before automated outputs earn certification credit. & \cite{A049} & 1 (0.5\%) \\
\bottomrule
\end{tabularx}
\end{table}

\begin{table}[t]
\centering
\caption{Operational Limitations and Failure Conditions of Compliance-Automation Mechanisms (RQ3.5; All 12 Limitations, $N = 185$)}
\label{tab:app-limitations}
\scriptsize
\setlength{\tabcolsep}{3.5pt}
\begin{tabularx}{\textwidth}{@{}L{2.9cm} Y L{2.6cm} C{1.35cm}@{}}
\toprule
\textbf{Limitation Category} & \textbf{Reported Constraint or Failure Boundary} & \textbf{Representative Articles} & \textbf{Total (\%)} \\
\midrule
Restricted Analytical Coverage & Covers only selected regulations, clauses, artifact types, process perspectives, or domains. & \cite{A001,A004,A006,A022,A034,A079,A092,A122} & 131 (70.8\%) \\
\addlinespace[1.5pt]
Residual Human Burden & Leaves interpretation, formalization, modeling, review, or remediation dependent on human experts. & \cite{A001,A002,A003,A022,A034,A095,A141} & 92 (49.7\%) \\
\addlinespace[1.5pt]
Assurance Reliability Boundaries & Findings may be inaccurate, opaque, probabilistic, or insufficient to certify legal/safe operation. & \cite{A001,A006,A029,A059,A103,A131,A149,A161} & 90 (48.6\%) \\
\addlinespace[1.5pt]
Formal Representation Gaps & Lacks expressive constructs, loses semantics during translation, or degrades diagnostic fidelity. & \cite{A006,A011,A033,A042,A061,A077,A161} & 87 (47.0\%) \\
\addlinespace[1.5pt]
Input-Understanding Failures & Constrained by missing logs, unseen vocabulary, missed software links, or misparsed legal text. & \cite{A001,A005,A006,A010,A059,A094,A103,A161} & 69 (37.3\%) \\
\addlinespace[1.5pt]
Limited Comparative Validation & Preliminary, synthetic, narrow, or non-operational studies limit generalizability claims. & \cite{A002,A003,A034,A046,A107,A111} & 64 (34.6\%) \\
\addlinespace[1.5pt]
Computational Latency Limits & Bounded by state-space explosion, LLM/model latency, memory limits, or ledger confirmation delays. & \cite{A006,A029,A043,A077,A094,A141,A149} & 55 (29.7\%) \\
\addlinespace[1.5pt]
Lifecycle Adaptation Discontinuities & Fails to bridge static models to runtime execution or maintain validity across regulatory change. & \cite{A002,A003,A007,A050,A066,A149} & 43 (23.2\%) \\
\addlinespace[1.5pt]
Limited Domain Transfer & Context-bound training data, vocabularies, or rules fail or require re-engineering in new domains. & \cite{A009,A010,A022,A034,A052,A103,A106,A111} & 39 (21.1\%) \\
\addlinespace[1.5pt]
Infrastructure Constraints & Tied to specific frameworks, checkers, or storage backends (e.g., blockchain immutability vs.\ erasure). & \cite{A007,A049,A059,A122,A141,A166,A181} & 37 (20.0\%) \\
\addlinespace[1.5pt]
External Model Version Drift & External LLM/API or library updates alter compliance outputs over time, impairing repeatability. & \cite{A098,A153} & 2 (1.1\%) \\
\addlinespace[1.5pt]
Crash Audit-State Loss & System crashes drop unpersisted events and reset runtime monitor state, breaking evidential continuity. & \cite{A141} & 1 (0.5\%) \\
\bottomrule
\end{tabularx}
\end{table}

\begin{table}[t]
\centering
\caption{Non-Exclusive Maturity Indicators Identified in the Literature (RQ3.6; All 5 Indicators, $N = 185$)}
\label{tab:app-maturity}
\scriptsize
\setlength{\tabcolsep}{3.5pt}
\begin{tabularx}{\textwidth}{@{}L{3.0cm} Y L{2.6cm} C{1.35cm}@{}}
\toprule
\textbf{Maturity Indicator (Non-Exclusive)} & \textbf{Scope Description} & \textbf{Representative Articles} & \textbf{Total (\%)} \\
\midrule
Research Prototype & Working prototype, research tool, IDE plugin, or platform integration demonstrated at research scale. & \cite{A001,A003,A006,A022,A042,A052,A059,A092,A122,A131,A141} & 123 (66.5\%) \\
\addlinespace[1.5pt]
Scope-Limited Realization & Explicit unfinished features, unvalidated extensions, or bounded implementation/transfer scope. & \cite{A002,A005,A022,A029,A061,A089,A141,A149,A181} & 94 (50.8\%) \\
\addlinespace[1.5pt]
Experimental Test-Set Validation & Completed evaluation over controlled experiments, benchmark datasets, or independent test sets. & \cite{A001,A003,A006,A034,A052,A059,A103,A106,A107,A131} & 82 (44.3\%) \\
\addlinespace[1.5pt]
Industrial Case-Study Validation & Application and evaluation in a real industrial or organizational setting (distinct from sustained production). & \cite{A002,A013,A043,A049,A050,A061,A079,A089,A092,A115,A125} & 24 (13.0\%) \\
\addlinespace[1.5pt]
Claimed Operational Viability & Authors explicitly assert operational readiness or deployment viability at their reported scope. & \cite{A006,A053,A081,A110,A125,A133,A141,A145,A157,A179,A180} & 11 (5.9\%) \\
\bottomrule
\end{tabularx}
\end{table}

\subsection{Complete List of Inputs, Outputs, and Compliance Evidence (RQ3.7)}
Table~\ref{tab:app-evidence-io} provides the complete list of all 39 input, output, and evidence types coded across 177 studies (95.7\%), along with their descriptions: 16 inputs, 18 outputs, and 5 forms of compliance evidence.

{\scriptsize
\setlength{\tabcolsep}{3pt}
\setlength{\LTcapwidth}{\textwidth}
\begin{longtable}{@{}L{3.40cm} L{5.15cm} L{3.10cm} C{1.25cm}@{}}
\caption{Complete List of Inputs, Outputs, and Compliance Evidence Used by Compliance Mechanisms (RQ3.7; All 39 Types, $N = 185$): Inputs (16 Types, Top), Outputs (18 Types, Middle), and Forms of Compliance Evidence (5 Types, Bottom)}
\label{tab:app-evidence-io} \\
\toprule
\textbf{Category} & \textbf{Representative Realizations} & \textbf{Articles Referenced} & \textbf{Total (\%)} \\
\midrule
\endfirsthead
\multicolumn{4}{l}{\footnotesize\emph{Table~\ref{tab:app-evidence-io} (continued): Inputs (Top), Outputs (Middle), and Forms of Compliance Evidence (Bottom)}} \\[2pt]
\toprule
\textbf{Category} & \textbf{Representative Realizations} & \textbf{Articles Referenced} & \textbf{Total (\%)} \\
\midrule
\endhead
\midrule
\multicolumn{4}{r}{\footnotesize\emph{Continued on next page}} \\
\endfoot
\bottomrule
\endlastfoot
Policy Specifications & Formal rules, consent policies, regulatory clauses, and Rego/OWL rules. & \cite{A001,A006,A009,A012,A022,A034} (rep.) & 68 (36.8\%) \\
\addlinespace[1.5pt]
Textual Documents & Privacy policies, DPAs, contracts, legal articles, SRS, and issue descriptions. & \cite{A001,A006,A009,A010,A014,A018} (rep.) & 65 (35.1\%) \\
\addlinespace[1.5pt]
System Process Models & BPMN, Petri nets, UML/SPEM~2.0, architectural, and safety behavioral models. & \cite{A002,A003,A013,A016,A017,A031} (rep.) & 55 (29.7\%) \\
\addlinespace[1.5pt]
Structured Case Schemas & Case schemas, cloud/Terraform configs, feature tables, and ROPA records. & \cite{A005,A006,A013,A024,A044,A053} (rep.) & 43 (23.2\%) \\
\addlinespace[1.5pt]
Operational Event Traces & XES event logs, streaming tuples, audit trails, and drone/API telemetry. & \cite{A002,A020,A028,A033,A040,A061} (rep.) & 40 (21.6\%) \\
\addlinespace[1.5pt]
Descriptive Ontologies & OWL/DPV vocabularies, legal taxonomies, and semantic domain metadata. & \cite{A007,A009,A010,A022,A047,A052} (rep.) & 24 (13.0\%) \\
\addlinespace[1.5pt]
Software Implementation Artifacts & Source code, build manifests, compiled packages, and service interfaces. & \cite{A004,A005,A019,A041,A059,A094} (rep.) & 22 (11.9\%) \\
\addlinespace[1.5pt]
Labeled Learning Datasets & Expert-annotated DPA, privacy-policy, and contract training datasets. & \cite{A001,A009,A018,A059,A072,A118} (rep.) & 16 (8.6\%) \\
\addlinespace[1.5pt]
Database Query Predicates & Query and predicate definitions retrieving operational facts for analysis engines. & \cite{A022,A081,A111,A119,A122,A138,A150} & 7 (3.8\%) \\
\addlinespace[1.5pt]
Expert Review Feedback & Auditor corrections and comments supplied to refine rules or assessment logic. & \cite{A014,A055,A100,A120,A131,A154} & 6 (3.2\%) \\
\addlinespace[1.5pt]
Natural-Language Regulatory Questions & Free-text compliance questions directing legal retrieval or question answering. & \cite{A126,A144,A179} & 3 (1.6\%) \\
\addlinespace[1.5pt]
Trained Predictive Models & Pre-trained or fine-tuned classifiers supplied to an assessment pipeline stage. & \cite{A001,A118} & 2 (1.1\%) \\
\addlinespace[1.5pt]
Violation and Repair Cost Models & User-supplied severity weights or cost functions guiding diagnosis and repair. & \cite{A066,A140} & 2 (1.1\%) \\
\addlinespace[1.5pt]
Formal Proof Queries & Formal query or goal expressions evaluated by a reasoner against modeled norms. & \cite{A136} & 1 (0.5\%) \\
\addlinespace[1.5pt]
Linked Implementation-Policy Bundle & Coordinated audit bundle linking source code, process models, and privacy policy. & \cite{A073} & 1 (0.5\%) \\
\addlinespace[1.5pt]
Manually Authored Test Procedures & Human-authored test procedures supplied to a compliance test-execution harness. & \cite{A074} & 1 (0.5\%) \\
\midrule[\heavyrulewidth]
Compliance Verdicts & Pass/fail/violation verdicts, missing-provision flags, and defect lists. & \cite{A001,A002,A006,A009,A013,A017} (rep.) & 104 (56.2\%) \\
\addlinespace[1.5pt]
Compliance Audit Reports & Human-readable audit summaries, gap reports, and discrepancy rationales. & \cite{A001,A005,A006,A014,A022,A029} (rep.) & 51 (27.6\%) \\
\addlinespace[1.5pt]
Graded Compliance Scores & Compliance degrees, similarity/risk scores, and capability/readiness ratings. & \cite{A004,A006,A007,A014,A022,A031} (rep.) & 47 (25.4\%) \\
\addlinespace[1.5pt]
Intermediate Representations & Parsed ASTs, structured JSON/RDF graphs, and annotated clause models. & \cite{A003,A006,A009,A018,A034,A059} (rep.) & 37 (20.0\%) \\
\addlinespace[1.5pt]
Extracted Text Annotations & Data-practice annotations, answer spans, and labeled legal clauses. & \cite{A001,A005,A006,A009,A018,A052} (rep.) & 30 (16.2\%) \\
\addlinespace[1.5pt]
Generated Formal Rules & Compiled LTL/FCL/Rego rules, Alloy specs, and executable queries. & \cite{A003,A012,A016,A031,A034,A049} (rep.) & 28 (15.1\%) \\
\addlinespace[1.5pt]
Compliance Alerts & Runtime violation notifications, status events, and monitoring summaries. & \cite{A006,A012,A023,A028,A053,A070} (rep.) & 24 (13.0\%) \\
\addlinespace[1.5pt]
Visual Compliance Feedback & Highlighted process models, dashboards, and visual policy overlays. & \cite{A002,A013,A022,A029,A033,A080} (rep.) & 23 (12.4\%) \\
\addlinespace[1.5pt]
Verification Inspection Bundles & Certification evidence summaries, traceability views, and audit packages. & \cite{A004,A013,A022,A034,A049,A115} (rep.) & 22 (11.9\%) \\
\addlinespace[1.5pt]
Inferred Normative States & Reasoner-derived logical assertions, conditional permissions, and obligations. & \cite{A012,A024,A039,A054,A061,A069} (rep.) & 17 (9.2\%) \\
\addlinespace[1.5pt]
Knowledge Interaction Graphs & Generated legal-domain knowledge or resource-interaction graphs for querying. & \cite{A005,A010,A015,A022,A030,A047} (rep.) & 14 (7.6\%) \\
\addlinespace[1.5pt]
Compliance Counterexamples & Counterexample traces, violation mappings, and failed tests supporting diagnosis. & \cite{A016,A017,A027,A049,A058,A133} (rep.) & 12 (6.5\%) \\
\addlinespace[1.5pt]
Generated Compliance Code & Synthesized enforcement code or proposed source-code patches remedying defects. & \cite{A012,A064,A074,A107,A131,A141} & 6 (3.2\%) \\
\addlinespace[1.5pt]
Operational Transaction Records & Emitted data-transfer and processing records preserving timing and decisions. & \cite{A023,A025,A053,A076,A117,A172} & 6 (3.2\%) \\
\addlinespace[1.5pt]
Adapted Procedural Process Models & Synthesized or modified Petri/workflow nets enforcing declarative rules. & \cite{A062,A070,A080,A178} & 4 (2.2\%) \\
\addlinespace[1.5pt]
Compliance Action Plans & Proposed remediation work items and schedules for missing compliance activities. & \cite{A147,A154} & 2 (1.1\%) \\
\addlinespace[1.5pt]
Generated Policy Documents & Synthesized privacy policies from data-flow models or corrective policy revisions. & \cite{A073,A145} & 2 (1.1\%) \\
\addlinespace[1.5pt]
Populated Regulatory Submissions & Context-populated incident or case reports prepared for authority submission. & \cite{A081} & 1 (0.5\%) \\
\midrule[\heavyrulewidth]
Legal Structural Metadata & Regulations, legal articles, and published structural/semantic markup. & \cite{A007,A047,A052,A103,A107,A149} (rep.) & 35 (18.9\%) \\
\addlinespace[1.5pt]
Execution Descriptions & Observed logs, database records, and extracted data-flow/transfer records. & \cite{A023,A059,A061,A107,A141,A161} (rep.) & 29 (15.7\%) \\
\addlinespace[1.5pt]
Compliance Justifications & Formal proofs, inference traces, and clause-level justification arguments. & \cite{A014,A046,A049,A120,A122} (rep.) & 28 (15.1\%) \\
\addlinespace[1.5pt]
Verification Models & Metamodels, annotated process models, and prohibited-state formulas. & \cite{A002,A034,A049,A092,A140} (rep.) & 21 (11.4\%) \\
\addlinespace[1.5pt]
Process Work Products & Engineering work products evidencing regulated process execution. & \cite{A002,A022,A032,A089,A122} (rep.) & 9 (4.9\%) \\
\end{longtable}
}

\section{Cross-Cutting Corpus Theme Synthesis}
\label{app:themes}

Table~\ref{tab:app-themes-summary} summarizes all 22 published themes partitioning all 252 codes and 8,721 eligible evidence occurrences across all 185 studies.

\begin{table}[t]
\centering
\caption{Summary of the 22 Published Themes Synthesized Across All 185 Primary Studies}
\label{tab:app-themes-summary}
\scriptsize
\setlength{\tabcolsep}{3.5pt}
\begin{tabularx}{\textwidth}{@{}Y C{0.8cm} C{1.35cm} C{1.05cm} C{1.2cm} L{3.1cm}@{}}
\toprule
\textbf{Published Theme} & \textbf{Codes} & \textbf{Papers / 185} & \textbf{Share (\%)} & \textbf{Eligible Occ.} & \textbf{Primary Mapped RQs} \\
\midrule
Input Artifact Preparation & 15 & 174 & 94.05 & 877 & RQ1.2--1.4, RQ2, RQ3.2, 3.4--3.5, 3.7 \\
\addlinespace[1.5pt]
Empirical Readiness Evaluation & 12 & 173 & 93.51 & 1,007 & RQ3.3, RQ3.5, RQ3.6 \\
\addlinespace[1.5pt]
Compliance Finding Diagnosis & 19 & 171 & 92.43 & 948 & RQ1.1--1.4, RQ3.1--3.2, RQ3.7 \\
\addlinespace[1.5pt]
Normative Knowledge Formalization & 23 & 161 & 87.03 & 930 & RQ1.2--1.3, RQ3.1--3.2, RQ3.4, 3.7 \\
\addlinespace[1.5pt]
Human-Centered Oversight & 14 & 149 & 80.54 & 606 & RQ1.3--1.4, RQ2, RQ3.1--3.3, 3.5, 3.7 \\
\addlinespace[1.5pt]
Domain Method Applicability & 6 & 147 & 79.46 & 384 & RQ1.2, RQ1.4, RQ2, RQ3.4--3.5 \\
\addlinespace[1.5pt]
Model-Based Formal Verification & 15 & 145 & 78.38 & 834 & RQ1.2--1.4, RQ3.1, RQ3.4--3.5, 3.7 \\
\addlinespace[1.5pt]
Qualified Assurance Reliability & 13 & 135 & 72.97 & 372 & RQ1.4, RQ2, RQ3.1--3.5 \\
\addlinespace[1.5pt]
Audit Provenance Continuity & 13 & 127 & 68.65 & 325 & RQ1.2--1.4, RQ3.1--3.2, 3.4--3.5, 3.7 \\
\addlinespace[1.5pt]
Computational Tractability & 9 & 124 & 67.03 & 375 & RQ1.2, RQ1.4, RQ2, RQ3.1--3.3, 3.5 \\
\addlinespace[1.5pt]
Normative-to-System Traceability & 6 & 123 & 66.49 & 283 & RQ1.2--1.4, RQ2, RQ3.1--3.2 \\
\addlinespace[1.5pt]
Actionable Compliance Reporting & 8 & 123 & 66.49 & 271 & RQ1.2--1.4, RQ3.2, RQ3.7 \\
\addlinespace[1.5pt]
Toolchain Portability & 13 & 119 & 64.32 & 247 & RQ1.2--1.4, RQ2, RQ3.1--3.2, 3.4--3.5 \\
\addlinespace[1.5pt]
Change-Aware Asset Reuse & 14 & 116 & 62.70 & 276 & RQ1.2--1.4, RQ2, RQ3.1--3.2, 3.5 \\
\addlinespace[1.5pt]
Behavioral Conformance Checking & 7 & 74 & 40.00 & 199 & RQ1.2--1.3, RQ2, RQ3.1--3.2 \\
\addlinespace[1.5pt]
Constructive Compliance Enforcement & 13 & 69 & 37.30 & 164 & RQ1.2--1.4, RQ3.1--3.2, RQ3.7 \\
\addlinespace[1.5pt]
Learned Compliance Assistance & 7 & 63 & 34.05 & 219 & RQ3.1--3.2, RQ3.7 \\
\addlinespace[1.5pt]
Training Data Engineering & 12 & 57 & 30.81 & 132 & RQ1.3, RQ2, RQ3.2, RQ3.4, RQ3.7 \\
\addlinespace[1.5pt]
Policy-to-Behavior Consistency & 6 & 39 & 21.08 & 110 & RQ1.2--1.3, RQ3.1, RQ3.7 \\
\addlinespace[1.5pt]
Accountable Governance Discretion & 10 & 36 & 19.46 & 61 & RQ1.2--1.3, RQ2, RQ3.2 \\
\addlinespace[1.5pt]
Confidential Cross-Party Verification & 11 & 27 & 14.59 & 74 & RQ1.3--1.4, RQ2, RQ3.1, RQ3.4 \\
\addlinespace[1.5pt]
Compliance Test Generation & 6 & 20 & 10.81 & 27 & RQ1.2, RQ3.1--3.2, RQ3.7 \\
\bottomrule
\end{tabularx}
\end{table}

\bibliographystyle{ACM-Reference-Format}
\bibliography{references}